%% file: arxiv_preprint.tex
\documentclass[10pt]{article}
\usepackage[T1]{fontenc}
\usepackage{xcolor}
\usepackage{textcomp}
\usepackage[letterpaper,margin=20mm]{geometry}
\usepackage{graphicx}
\usepackage{rotating}
\usepackage{lmodern}
\usepackage{amsmath}
\usepackage{amsfonts}
\usepackage{threeparttable}
\usepackage{booktabs}
\usepackage{float}
\usepackage{subcaption}
\usepackage{amssymb}
\usepackage{caption}
\usepackage{multirow}
\usepackage{makecell}
\usepackage{array}
\renewcommand{\arraystretch}{1.35}
\usepackage{tikz}
\usetikzlibrary{positioning, arrows.meta, calc, matrix, fit, backgrounds}

\usepackage[colorlinks=true,
            linkcolor=black,
            citecolor=black,
            urlcolor=black]{hyperref}
\usepackage[
    style=nature,
    backend=biber,
    sorting=none
]{biblatex}
\usepackage{subfiles}
\newcommand{\siref}[1]{\ref*{#1}}

\renewcommand{\title}[1]{{\noindent\large\bfseries#1\medskip\\}}
\renewcommand{\author}[2]{{\noindent #1 \medskip\\ \noindent \small #2 \medskip\\}}

\usepackage{color}

\begin{document}

\title{Reconstructing firm-level production networks through cross-country transfer learning}
\author{
Thijs ter Horst,\textsuperscript{1,2}
Christian Diem,\textsuperscript{2,3,4,5}
Hiroyasu Inoue,\textsuperscript{6,7}
Pablo Astudillo-Estévez,\textsuperscript{2,5,8,9} 
Jim Hall,\textsuperscript{1}
François Lafond\textsuperscript{2,3}
}
{
1. Environmental Change Institute, University of Oxford, Oxford, UK \\
2. Institute for New Economic Thinking, University of Oxford, Oxford, UK \\
3. Smith School of Enterprise and the Environment, University of Oxford, Oxford, UK \\
4. KOF Swiss Economic Institute, ETH Zurich, Zurich, Switzerland \\
5. Complexity Science Hub Vienna, Vienna 1030, Austria \\
6. Graduate School of Information Science, University of Hyogo, Kobe 650-0047, Japan \\
7. Center for Computational Science, RIKEN, Kobe 650-0047, Japan \\
8. Department of Economics, SOAS University of London, London, UK \\
9. Colegio de Economia, Universidad San Francisco de Quito USFQ, Quito, Ecuador \vspace{-8pt} \\
}

\begin{abstract}
Our understanding of important economic questions, such as supply-chain resilience and shock propagation, is severely limited by a lack of firm-level production network (FPN) data, which exist for only a few countries.
Network reconstruction methods aim to fill this gap, but they have been evaluated on the same network that was used to train or calibrate them.
This makes it unclear whether existing methods can reliably reconstruct FPNs in countries where such data do not exist.
{ Here we show, for the first time, that a machine-learning model trained on one country's FPN can infer the FPN of another country, even when the two economies are very different.}
Our model only uses firms’ sectors, sales and location, and no specific information on the target country’s supply links.
We validate our approach by using a VAT network for Ecuador (3.4 million links, 87,000 firms) and a survey-based network for Japan (4.8 million links, 1.5 million firms).
The cross-country reconstructions reproduce the main features of degree distributions and sector-to-sector links, reasonably recover the geography of supply links and capture sector-level systemic risk.
By reconstructing a complete, VAT-like FPN for Japan from Ecuador's FPN with about 150 million links instead of the observed 4.8 million, we demonstrate that our approach scales to large national economies. Countries without FPN data could thus { reconstruct a representation of} their own network { in a way that reproduces important economic statistical properties}.
Trained on several national FPNs, the approach can pave the way for the first reconstructed global FPN.
\end{abstract}

\section*{Introduction}

Firm-level production networks (FPNs) consist of the supply-chain relationships through which firms exchange goods and services. High-quality data on these networks are essential to quantify systemic risks to the economy \parencite{diem2022quantifying, verschuur2022systemic}, assess the supply of critical goods \parencite{diem2025supply}, conduct realistic financial \parencite{tabachova2024estimating, fialkowski2026data} and climate stress tests \parencite{tabachova2025combined}, and evaluate the resilience of economies to shocks \parencite{henriet2012firm, inoue2019firm, koks2019understanding, inoue2020propagation, klimek2019quantifying, carvalho2021supply,verschuur2023multi}. These applications typically require comprehensive FPN data, as relying on aggregated sector-level data can strongly bias the modelling and prediction of economic dynamics \parencite{diem2024estimating}.

However, comprehensive datasets on firm-level supply links are available for only a handful of countries \parencite{bacilieri2026firm} and access is often highly restricted due to the sensitivity of the data. Data on international supply links are even scarcer. Commercial business intelligence databases, such as FactSet and S\&P Capital IQ, contain in the order of one million observed supplier–buyer links \parencite{chakraborty2020testing,culot2023using}. This is only a small fraction of the 13 billion links that \textcite{pichler2023building} estimate to exist worldwide. This has resulted in calls to make global FPN reconstruction an important goal for policy makers and scientists \parencite{pichler2023building,mungo2024reconstructing}.

The lack of granular supply-chain data has been widely recognised and has given rise to a growing literature on FPN reconstruction \parencite{mungo2024reconstructing}. One strand of this literature focuses on identifying whether a supply-chain relationship exists between two specific firms, a task particularly relevant for supply-chain management. Some studies use machine-learning (ML) methods to predict missing links in partially observed networks \parencite{brintrup2018predicting,kosasih2022machine,mungo2023reconstructing,kosasih2025towards,brockmann2022supply}, while other studies infer links directly from alternative sources such as news articles, web text, corporate disclosures and mobile-phone records \parencite{wichmann2020extracting,reisch2022monitoring,katafuchi2025construction,kose2026reconstructing}. A second strand of research focuses on reconstructing the overall structure of FPNs for meso- and macroeconomic modelling. Maximum-entropy and gravity-based models generate FPNs from firm-level financial information, incorporating additional constraints from sector-to-sector input--output flows \parencite{devetak2026industry}, firm-specific purchases by sector \parencite{ialongo2022reconstructing} or network information at different levels of aggregation \parencite{ialongo2024multi}. Such approaches can reproduce distributions of firm-level economic systemic risk \parencite{diem2022quantifying}, as shown for FPNs in Ecuador \parencite{fessina2026inferring} and Hungary \parencite{mancini2026evolution}. Other approaches use matching-based models to infer or simulate relationships between firms \parencite{hooijmaaijers2019methodology,bernard2022sparse}, generate synthetic FPNs from firm-size and sectoral information \parencite{bhattathiripad2025reconstructing,hurt2023supply,ng2026synthetic}, or model the formation and rewiring of supply relationships \parencite{atalay2011network, koenig2022aggregate, reisch2026supply}.

Existing reconstruction studies suffer from two problems that make them ill-suited to reconstruct the FPN of a country or region without FPN data.
First, the methods often require partially observed networks \parencite{brintrup2018predicting} or detailed information from the target economy's FPN that is not available in practical applications \parencite{ialongo2022reconstructing,fessina2026inferring,mancini2026evolution}, while other methods generate networks between artificial, non-existent firms \parencite{bhattathiripad2025reconstructing,hurt2023supply,ng2026synthetic}.
Second, and even more importantly, apart from the small-scale example of \textcite{mungo2023reconstructing}, FPN reconstructions are evaluated on the same network data that were used to train or calibrate them. 
Hence, whether reconstruction methods generalise across countries remains an open question.
Yet recent evidence shows that FPNs from different countries exhibit remarkable similarities in network topology, such as degree distributions, link-weight distributions, strength--degree correlations and influence-vector distributions \parencite{bacilieri2026firm}. 
At the same time, data on firm characteristics, such as sales, geographic location and sector affiliation, are becoming increasingly available across countries and for a growing (though still incomplete) share of firms, e.g., through databases such as Orbis and national statistical offices.
These developments raise a fundamental question: can we use the FPN and firm characteristics of one country to reconstruct the FPN of another country that has data on firm characteristics but not the network?

Here we show for the first time that we can learn structural relationships from one country's FPN and use them to realistically reconstruct another country's FPN, even when their economies differ substantially.
We do this by developing a new reconstruction framework that uses a machine-learning model, and validating it using a unique combination of two independently collected, typically inaccessible FPNs: a fully observed administrative value-added tax (VAT) network from Ecuador (2015; approximately 87,000 firms and 3.4 million links) and a survey-derived network from Japan (2021; approximately 1.5 million firms and 4.8 million links). 
We use only three firm characteristics -- sales, sector affiliation and geographic location -- that are available for a large number of firms in many countries. We perform the most comprehensive validation of reconstruction quality to date. In particular, we demonstrate good cross-country reconstruction quality for network topology measures, firms' sector-to-sector inter-linkages, distance distributions of supply links and aggregate systemic risk. Additionally, we evaluate link-prediction quality without the precision-inflating subsampling of test sets that is common in the literature. 
By comparing within-country and cross-country reconstruction, our results also help to clarify which limitations stem from our ML framework itself and which stem from systematic differences between economies.

Finally, we demonstrate the practical potential of our framework by reconstructing a full-scale, VAT-like FPN for Japan using only information on firm characteristics and a model trained exclusively on Ecuadorian data. We score a total of $2\times10^{12}$ firm pairs and obtain an FPN with 150 million links that reproduces some of the key structural properties of empirical VAT-based FPNs. This shows that our cross-country framework works even for reconstructing one of the largest economies at national scale. Therefore, our scalable framework unlocks a route towards reconstructing national and ultimately global FPNs from widely available firm-level information. 
This enables geographically explicit analyses of how economic disruptions propagate within and across regions, even in economies where comprehensive FPN data are unavailable.

\begin{figure}[htbp]
    \centering
    \includegraphics[width=0.9\textwidth]{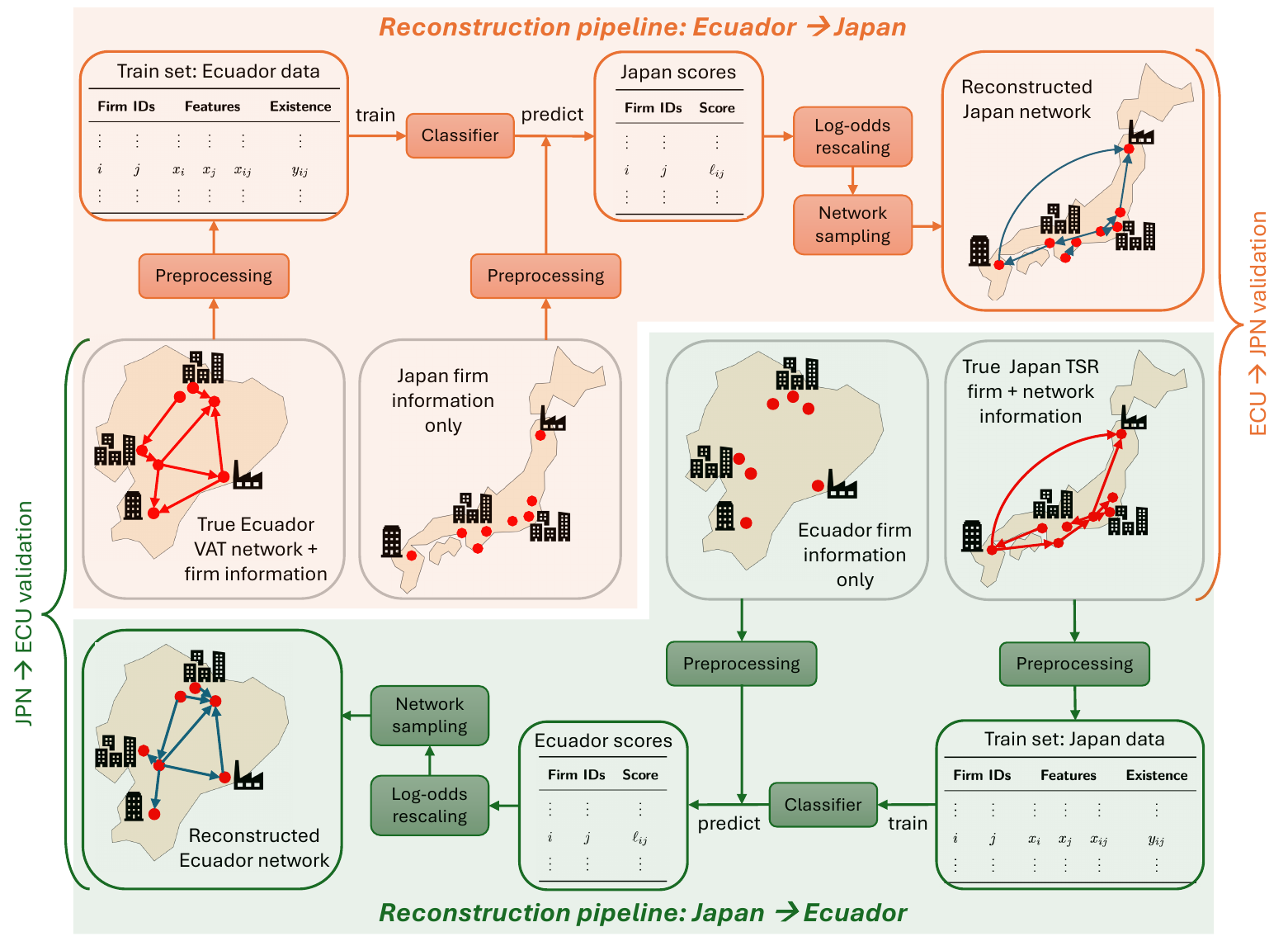}
    \caption{
    Schematic overview of the bi-directional cross-country (CC) production network reconstruction framework.
    In the Ecuador (ECU) $\rightarrow$ Japan (JPN) experiment (orange), we train a LightGBM classifier on observed supplier--buyer links from the truncated Ecuadorian network and undersample Ecuadorian firm pairs without links. For each directed firm pair $(i,j)$, the model uses supplier features ($x_i$), buyer features ($x_j$), and pairwise features ($x_{ij}$) to classify the existence of a link ($y_{ij}=1$).
    During inference, we use only the Japanese firm information and apply the trained model to all $N_{\mathrm{JPN}}(N_{\mathrm{JPN}}-1)$ possible directed pairs of Japanese firms, i.e., excluding self-links. We adjust the resulting scores ($\ell_{ij}$) to match a target number of Japanese links in expectation, after which we generate the reconstructed network through independent Bernoulli draws. 
    If empirical data are available, we can validate the reconstructed network against them.
    The Japan $\rightarrow$ Ecuador experiment (green) follows the same procedure in the opposite direction. 
    We also run in-sample (IS) and within-country out-of-sample (OOS) experiments, which we do not show here.
    }
    \label{fig:method}
\end{figure}

\section*{Results}

Our framework builds on \textcite{mungo2023reconstructing}, who demonstrate that a LightGBM classifier can predict directed supply-chain links using firm sales, geographic distance and sector information. 
To enable national-level cross-country (CC) FPN reconstruction (Fig.~\ref{fig:method}), we extend their approach in the following ways.
First, to account for differences between economies, we transform continuous features (buyer sales, supplier sales and geographic distance) into relative, within-country ranks using empirical cumulative distribution functions (ECDFs). We additionally include buyer and supplier sectors as separate categorical features at the four-digit International Standard Industrial Classification (ISIC) level, together with a binary indicator of whether they belong to the same sector.
Second, during inference, we score \textit{all} possible directed firm pairs in the target economy, up to approximately $2\times10^{12}$ candidate links for full-scale Japanese reconstruction. 
Third, we calibrate the LightGBM scores and do Monte Carlo sampling of the links according to their calibrated probabilities to generate a reconstructed network, instead of taking deterministic top-K scores (see Methods). Finally, we test our framework using two \textit{national} FPN datasets.

These FPNs have different reporting mechanisms. The Ecuadorian VAT network covers all reported supplier--buyer transactions between firms in the formal economy. The Japanese Tokyo Shoko Research (TSR) survey asks firms to report up to 24 of their most important suppliers and customers each, which likely biases the set of observed links to economically more important relationships.
To make the coverage of the two networks comparable, we remove the smallest Ecuadorian transactions until the mean degree matches that of the Japanese network (hereafter Ecuador trunc.; see Methods). We use the truncated Ecuadorian and observed Japanese TSR networks for our validation experiments and finally train on the full Ecuadorian VAT network, i.e. without truncation, to reconstruct a full-scale, unobserved Japanese network.

We perform the CC reconstruction in both directions, from Japan TSR to Ecuador trunc., and vice versa. {Even though VAT-based FPNs from different countries have remarkably similar topology \parencite{bacilieri2026firm}, we find differences in sectoral composition and geography between Ecuador and Japan (see Supplementary Sections~\siref{sec:distance_distribution} and~\siref{sec:sector_features}).} We therefore benchmark our CC results against in-sample (IS) reconstructions, where we train and evaluate the model on the same set of firms and links within one country, and within-country out-of-sample (OOS) reconstructions, where we train on firms' links in one geographic half of the country and reconstruct the network among firms in the other half of the same country (see Supplementary Sections~\siref{sec:ecu_split} and~\siref{sec:oos_results}). 
These comparisons allow us to distinguish the limitations of the ML framework itself from those that arise from differences between the economies.
Our approach outperforms gravity-based and logistic regression benchmark models (see Supplementary Section~\siref{sec:benchmark_results}).

\begin{figure}[htbp]
    \centering
    \includegraphics[width=\textwidth]{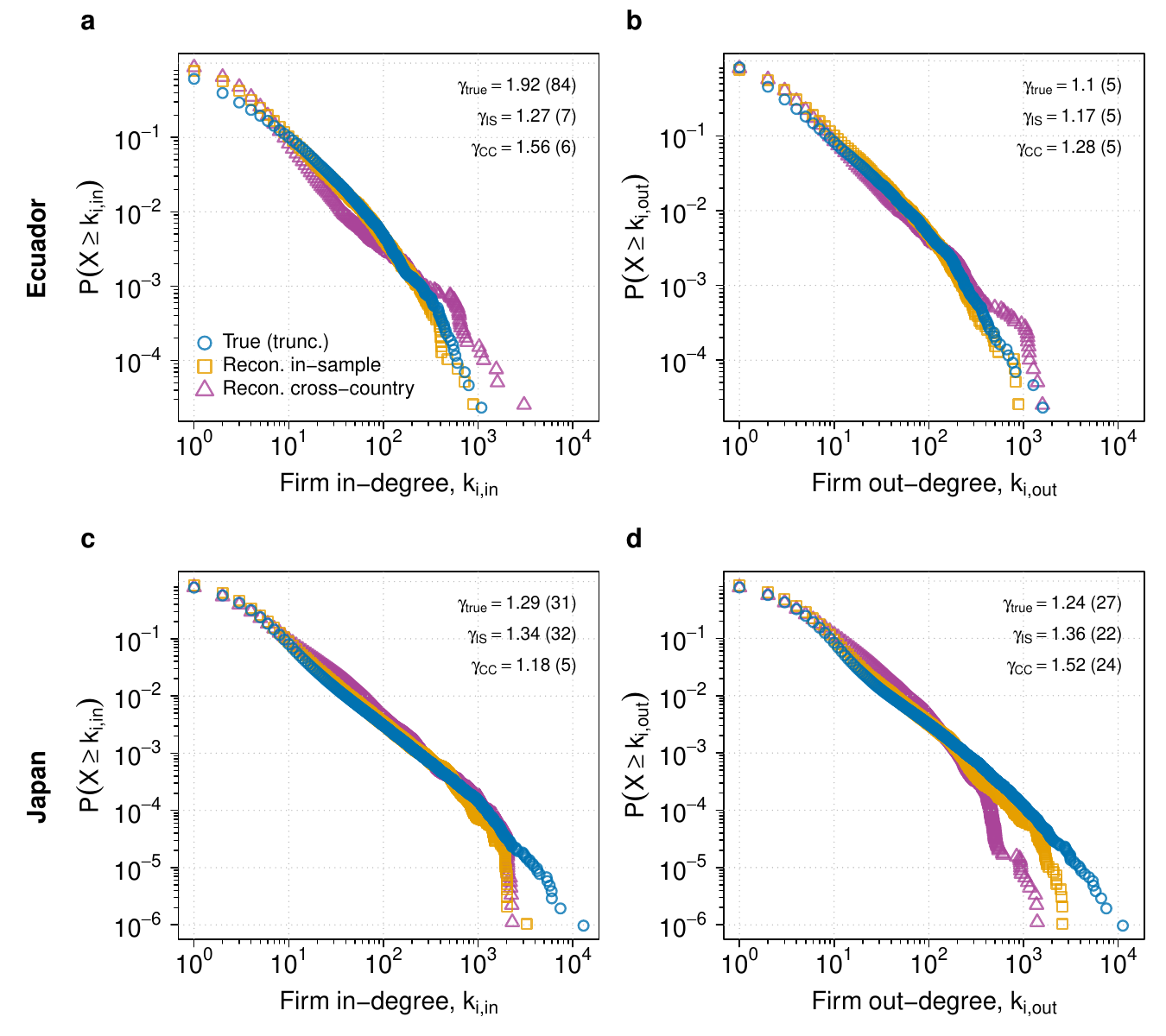}
    \caption{Complementary cumulative distribution function (CCDF) 
    of the in-degree distribution (left column) and out-degree distribution 
    (right column) for the true and reconstructed (recon.) FPNs, for Ecuador trunc. (top row) and Japan (bottom row). 
    The CCDF, $P(X \geq k_d),d\in\{\text{in},\text{out}\}$, gives the fraction of firms with at least $k_\text{in}$ suppliers (in-degree) or $k_\text{out}$ buyers (out-degree). For example, a value of $10^{-2}$ at $k_\text{in} = 50$ means that 1\% of firms have at least 50 suppliers.
    Markers distinguish the true network (circles) from the in-sample (squares) and cross-country (triangles) FPN reconstructions.
    The $\gamma$ values denote the estimated power-law CCDF tail exponents, obtained using the method of \textcite{clauset2009power}; values in parentheses indicate the estimated lower cutoff $k_{\min}$. 
    Note that we standardise the x-axes across the subfigures for comparison.
    Overall, all reconstructions capture the broad heterogeneity in firms' in- and out-degrees, although the CC reconstructions deviate more than the IS reconstructions, particularly in the tails.}
    \label{fig:ccdf_jpn_ec}
\end{figure}

\subsection*{Degree distributions and aggregate topology are well reproduced}

Empirical FPNs exhibit heavy-tailed degree distributions, where most firms have few trading partners and a small number of hubs connect to a large share of firms in the FPN \parencite{bacilieri2026firm}. Because degree distributions are an important determinant of how economic shocks propagate \parencite{acemoglu2012network}, reproducing their general features is important for any reconstruction method. Figure~\ref{fig:ccdf_jpn_ec} shows the complementary cumulative distribution functions (CCDFs) of firms' in-degrees (number of suppliers) and out-degrees (number of buyers) in the empirical and reconstructed networks of Ecuador and Japan.

For both countries, the CC reconstructions capture the heavy-tailed shape of the in- and out-degree distributions well and closely track the empirical distributions over most of their range (Fig.~\ref{fig:ccdf_jpn_ec}a--d). Kolmogorov--Smirnov (KS; see Methods) distances -- measuring the largest gap between the empirical and reconstructed distributions, ranging from 0 (identical) to 1 (completely different) -- confirm this. For Ecuador, the CC reconstruction yields KS distances of 0.20 and 0.09 for the in- and out-degree distributions, compared to the 0.12 and 0.13 obtained in-sample. For out-degrees, the model trained on Japanese data even outperforms the one trained on Ecuador itself. For Japan, where the IS reconstruction is very accurate (0.02 and 0.03), CC reconstruction increases the distances to only 0.09 and 0.10. For context, these values are all well below the KS distances of around 0.3 or higher that \textcite{ialongo2022reconstructing} report for a reconstruction calibrated within the same economy using detailed firm-level production constraints, although these values are not directly comparable due to differences in the underlying data.

The remaining deviations occur in the upper tails. For Ecuador, the CC reconstruction underpredicts firms with an intermediate-to-high number of suppliers and overrepresents firms with the most suppliers or buyers. For in-degrees, this may partly reflect the heavier-tailed in-degree distribution of the Japanese training data. For Japan, the CC reconstruction underestimates the frequency of the highest-degree firms. The IS reconstructions show similar but generally smaller tail deviations.
Thus, while CC reconstruction introduces additional deviations, particularly for Japan, degree distributions remain close to the empirical and IS ones.

\begin{table}[b]
\centering
\caption{Summary statistics of the true and reconstructed firm-level production networks (FPNs) for truncated Ecuador and Japanese TSR data, including in-sample (IS) and cross-country (CC) reconstruction experiments. For Japan, we perform a CC reconstruction of a national-scale, VAT-like FPN, which we compare against empirical reference ranges from the literature (final two columns). All statistics are computed on the largest weakly connected components (LWCCs) of the networks.}
\label{tab:networks_summary}

\small
\setlength{\tabcolsep}{5pt}
\renewcommand{\arraystretch}{1.15}

\begin{threeparttable}
\begin{tabular}{@{}lrrrrrrrr@{}}
\toprule
&
\multicolumn{3}{c}{Ecuador trunc.} &
\multicolumn{3}{c}{Japan TSR} &
\multicolumn{2}{c}{Japan full}
\\
\cmidrule(lr){2-4}
\cmidrule(lr){5-7}
\cmidrule(lr){8-9}
Network statistic
& True
& Recon IS
& Recon CC
& True
& Recon IS
& Recon CC
& Recon CC
& Literature \\
\midrule


Nr. of firms
& 43,127 & 38,863 & 39,520
& 1,033,348 & 964,217 & 898,040
& 1,469,188 & -- \\

Nr. of directed links
& 199,462 & 200,013 & 199,176
& 4,775,985 & 4,779,705 & 4,775,912
& 146,905,214 & -- \\

Mean degree (directed)
& 4.6 & 5.1 & 5.0
& 4.6 & 5.0 & 5.3
& 100 & -- \\

\midrule


Maximum in-degree
& 1,085 & 883 & 3,060
& 13,000 & 3,253 & 2,297
& 70,831 & -- \\

Tail exponent, $\gamma_{\mathrm{in}}$
& 1.92 & 1.27 & 1.56
& 1.29 & 1.34 & 1.18
& 2.38 & $[2,\,3]$ \\

In-degree ratio $p_{99}/p_{90}$
& 5.87 & 6.08 & 4.44
& 4.70 & 4.80 & 6.36
& 2.9 & $[3.1,\,6.5]^{\dagger}$ \\

Zero in-degree (\%)
& 39 & 22 (30) & 12 (19)
& 22 & 14 (20) & 21 (31)
& 0 & $[15.3,\,19.4]$ \\

\midrule


Maximum out-degree
& 1,599 & 889 & 1,587
& 11,219 & 2,578 & 1,398
& 80,982 & -- \\

Tail exponent, $\gamma_{\mathrm{out}}$
& 1.10 & 1.17 & 1.28
& 1.24 & 1.36 & 1.52
& 1.03 & $[1.4,\,1.6]$ \\

Out-degree ratio $p_{99}/p_{90}$
& 7.00 & 6.10 & 6.30
& 4.70 & 4.80 & 4.95
& 9.5 & $[7.1,\,9.8]^{\dagger}$ \\

Zero out-degree (\%)
& 18 & 23 (31) & 20 (27)
& 23 & 16 (22) & 22 (32)
& 2 & $[13.7,\,20.0]$ \\

OLS slope ($s_\text{out}\mid\,k_\text{out}$)
& 1.13 & 1.17 & 1.24
& 0.98 & 1.03 & 1.13
& 0.82 & $[0.71,\,1.05]$ \\

OLS slope ($k_\text{out}\mid\,s_\text{out}$)
& 0.51 & 0.51 & 0.32
& 0.28 & 0.30 & 0.54
& 0.49 & $[0.31,\,0.36]$ \\

\midrule


TLS slope ($k_\text{in}$,\,$k_\text{out}$)
& 1.07 & 1.02 & 0.91
& 1.00 & 1.01 & 1.02
& 0.63 & $[0.6,\,0.8]$ \\

\midrule


Assortativity (undirected)
& -7.7 & -8.1 & -17.2
& -6.8 & -10.4 & -5.3
& -12.6 & $[-20,\,-1]$ \\

Reciprocity
& 6.0 & 1.3 & 2.5
& 5.1 & 0.1 & 0.1
& 0.3 & $[3.0,\,5.0]$ \\

Average local clustering
& 10.3 & 2.9 & 8.8
& 5.6 & 0.3 & 0.2
& 4.2 & $[19,\,28]$ \\

Global clustering
& 2.8 & 1.5 & 0.7
& 0.3 & 0.0 & 0.1
& 0.3 & $[0.5,\,2.5]$ \\

\bottomrule
\end{tabular}

\begin{tablenotes}[flushleft]
\footnotesize

\item \textit{Notes:}
Power-law tail exponents and their lower cutoffs are estimated using the method of \textcite{clauset2009power}.

For the zero in- and out-degree statistics of the IS and CC reconstructed networks, the first value gives the percentage relative to the number of firms in the LWCC of the reconstructed network. The value in parentheses gives the corresponding percentage relative to the node universe of the LWCC of the true network.

OLS and TLS denote ordinary and total least squares,
respectively, and we compute the regressions on log-transformed values. For OLS,
($k_\text{out}\mid\,s_\text{out}$)
denotes a regression of log degree on log sales. We derive sales from balance sheet data for Japan and the FPN for Ecuador.

We multiply assortativity, reciprocity and clustering coefficients by 100.

The 'Literature' column reports empirical reference ranges based on fully observed FPNs from \textcite{bacilieri2026firm}, which includes the full Ecuadorian VAT that we use for training in the Japan full experiment. Ranges marked with $\dagger$ are taken from \textcite{magerman2026beyond}.

\end{tablenotes}
\end{threeparttable}
\end{table}

Our permutation feature importance (PFI) analysis (see Supplementary Section~\siref{sec:pfi}) identifies buyer and supplier sales as the most important features for reconstructing the in- and out-degree distributions, respectively. Buyer and supplier sector affiliations rank next and become increasingly important in the tails of the respective distributions. The reconstructions inherit the sales--degree relationship of the training country (OLS slope ($k_\text{out}\mid\,s_\text{out}$) in Table~\ref{tab:networks_summary}). The CC slope is 0.32 for Ecuador, which is closer to the 0.28 of the empirical Japanese network than to the 0.51 of the empirical Ecuadorian network. For Japan, it is 0.54, closer to the Ecuadorian 0.51 than to the Japanese 0.28.

Beyond the degree distributions, the CC reconstructions preserve most structural properties of the empirical FPNs (Table~\ref{tab:networks_summary}). They reproduce the negative degree assortativity in both countries, i.e. the tendency of high-degree firms to trade with low-degree ones, although they overestimate its magnitude for Ecuador and underestimate it for Japan. They also reproduce the relationship between firm in- and out-degrees, which is evident from the total least squares (TLS) slope estimates in the reconstructed networks being close to the empirical values in both countries. In addition, the Japanese CC reconstruction closely matches the fractions of firms without suppliers or customers. The Ecuadorian reconstruction matches the fraction without customers, although it underestimates the fraction without suppliers. As in the IS reconstructions, the largest weakly connected components (LWCCs) contain somewhat fewer firms than in the empirical networks, particularly in Japan (13\% fewer, versus 7\% fewer in-sample).

The main deviations between the reconstructed and empirical FPNs are in reciprocity, which measures how often firms trade bilaterally, and clustering, which measures how often a firm's trading partners also trade with each other. In Japan, reciprocity falls from 5.1\% in the empirical network to 0.1\% in the CC reconstruction, and average local clustering falls from 5.6\% to 0.2\%. The IS reconstruction shows nearly identical deviations. In Ecuador, the CC reconstruction outperforms IS on both measures, with average local clustering of 8.8\% compared with 10.3\% in the empirical network. 
Similarly, we reproduce individual firms' degrees less accurately than the degree distributions, particularly for low-degree firms (Supplementary Sections~\siref{sec:network_topology} and~\siref{sec:firm_sales_links}). The OOS reconstructions show the same pattern (Supplementary Section~\siref{sec:oos_results}). 

Overall, our framework successfully recovers important aggregate topological properties of FPNs across countries. Its main limitation lies in reconstructing local network properties, which affects IS and CC reconstructions similarly. Capturing these properties accurately with limited information on the target network remains a challenge in network reconstruction \parencite{bhattathiripad2025reconstructing,fessina2026inferring,mungo2024reconstructing,ng2026synthetic}.

\subsection*{Sector-to-sector link structure is mostly reconstructed}

\begin{figure*}[htbp]
    \centering

    \begin{subfigure}[t]{0.49\textwidth}
        \centering
        \textbf{Ecuador (observed)}
        \par\vspace{0.4em}
        \begin{tikzpicture}
            \node[anchor=north west, inner sep=0] (panel) at (0,0)
            {\includegraphics[width=\linewidth]{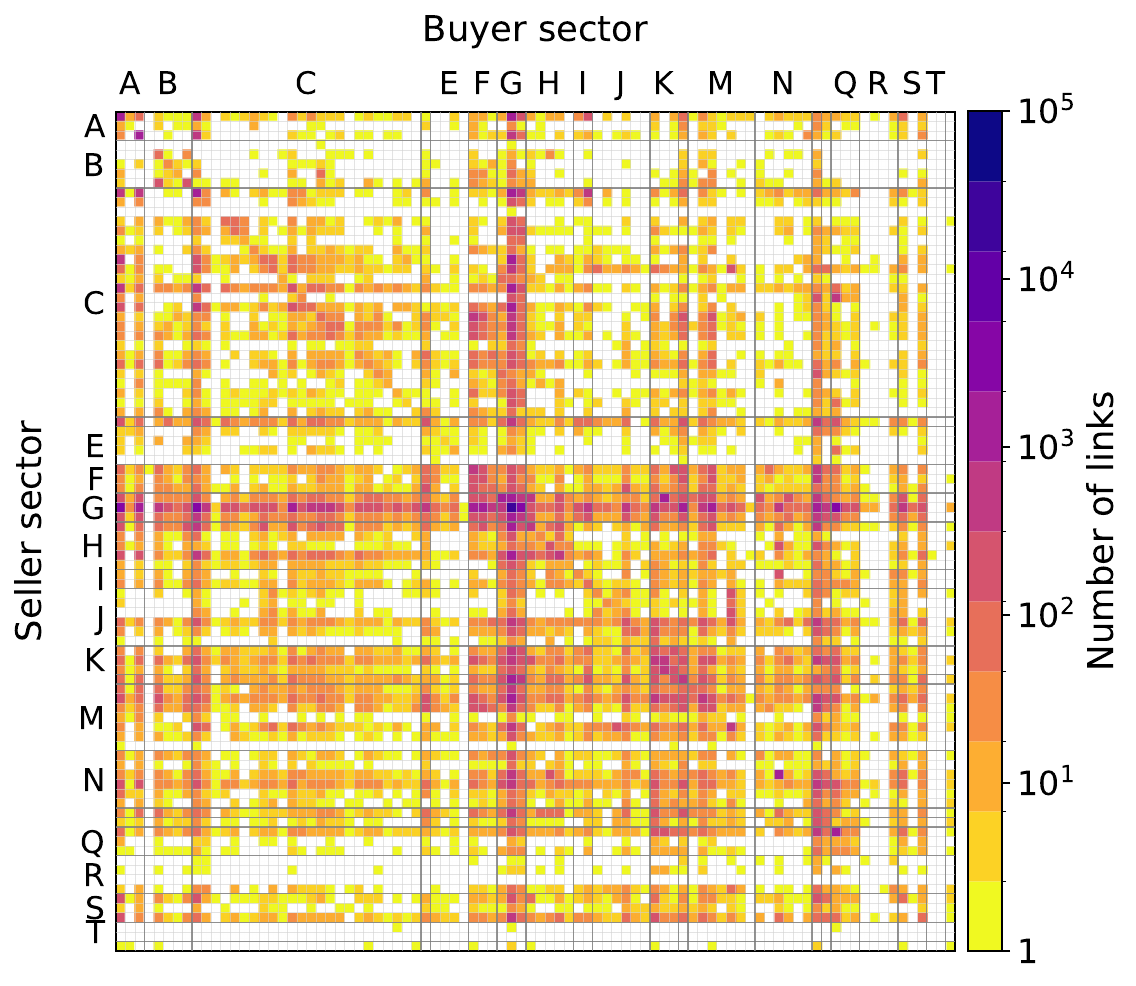}};

            \node[
                anchor=north west,
                inner sep=0,
                xshift=2pt,
                yshift=-2pt,
                font=\bfseries\large
            ] at (panel.north west) {a};
        \end{tikzpicture}
    \end{subfigure}
    \hfill
    \begin{subfigure}[t]{0.49\textwidth}
        \centering
        \textbf{Japan $\rightarrow$ Ecuador (reconstructed)}
        \par\vspace{0.4em}
        \begin{tikzpicture}
            \node[anchor=north west, inner sep=0] (panel) at (0,0)
            {\includegraphics[width=\linewidth]{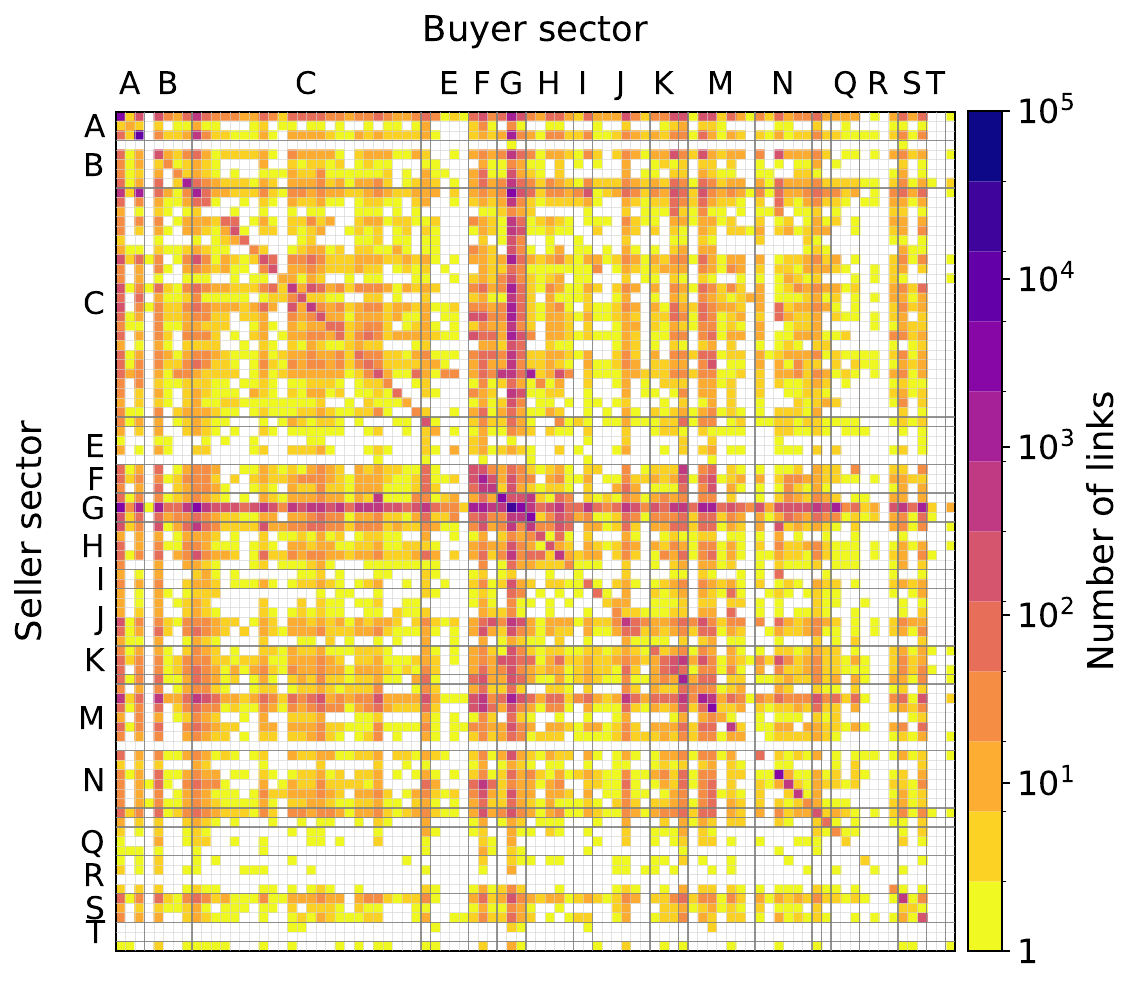}};

            \node[
                anchor=north west,
                inner sep=0,
                xshift=2pt,
                yshift=-2pt,
                font=\bfseries\large
            ] at (panel.north west) {b};
        \end{tikzpicture}
    \end{subfigure}

    \par\vspace{0.8em}

    \begin{subfigure}[t]{0.49\textwidth}
        \centering
        \textbf{Japan (observed)}
        \par\vspace{0.4em}
        \begin{tikzpicture}
            \node[anchor=north west, inner sep=0] (panel) at (0,0)
            {\includegraphics[width=\linewidth]{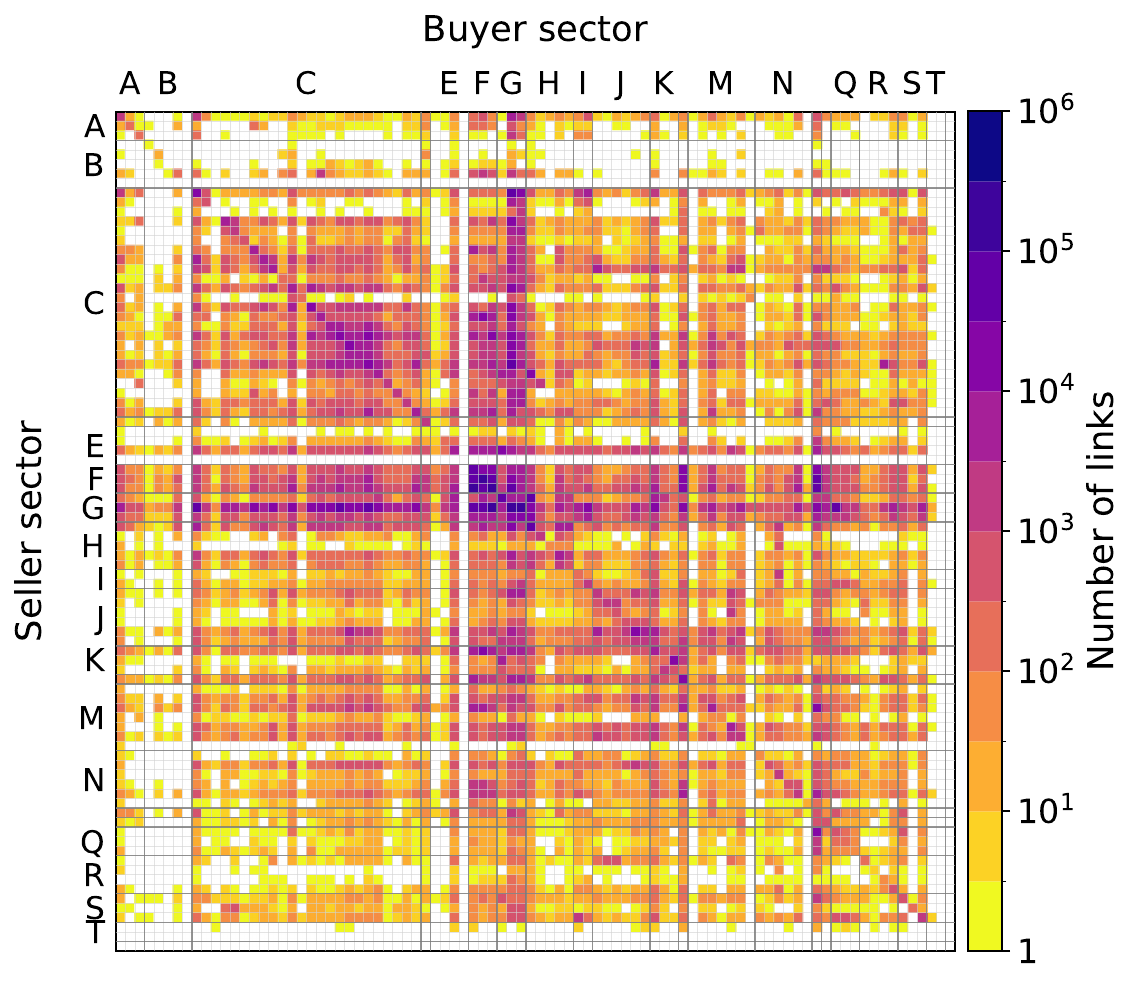}};

            \node[
                anchor=north west,
                inner sep=0,
                xshift=2pt,
                yshift=-2pt,
                font=\bfseries\large
            ] at (panel.north west) {c};
        \end{tikzpicture}
    \end{subfigure}
    \hfill
    \begin{subfigure}[t]{0.49\textwidth}
        \centering
        \textbf{Ecuador $\rightarrow$ Japan (reconstructed)}
        \par\vspace{0.4em}
        \begin{tikzpicture}
            \node[anchor=north west, inner sep=0] (panel) at (0,0)
            {\includegraphics[width=\linewidth]{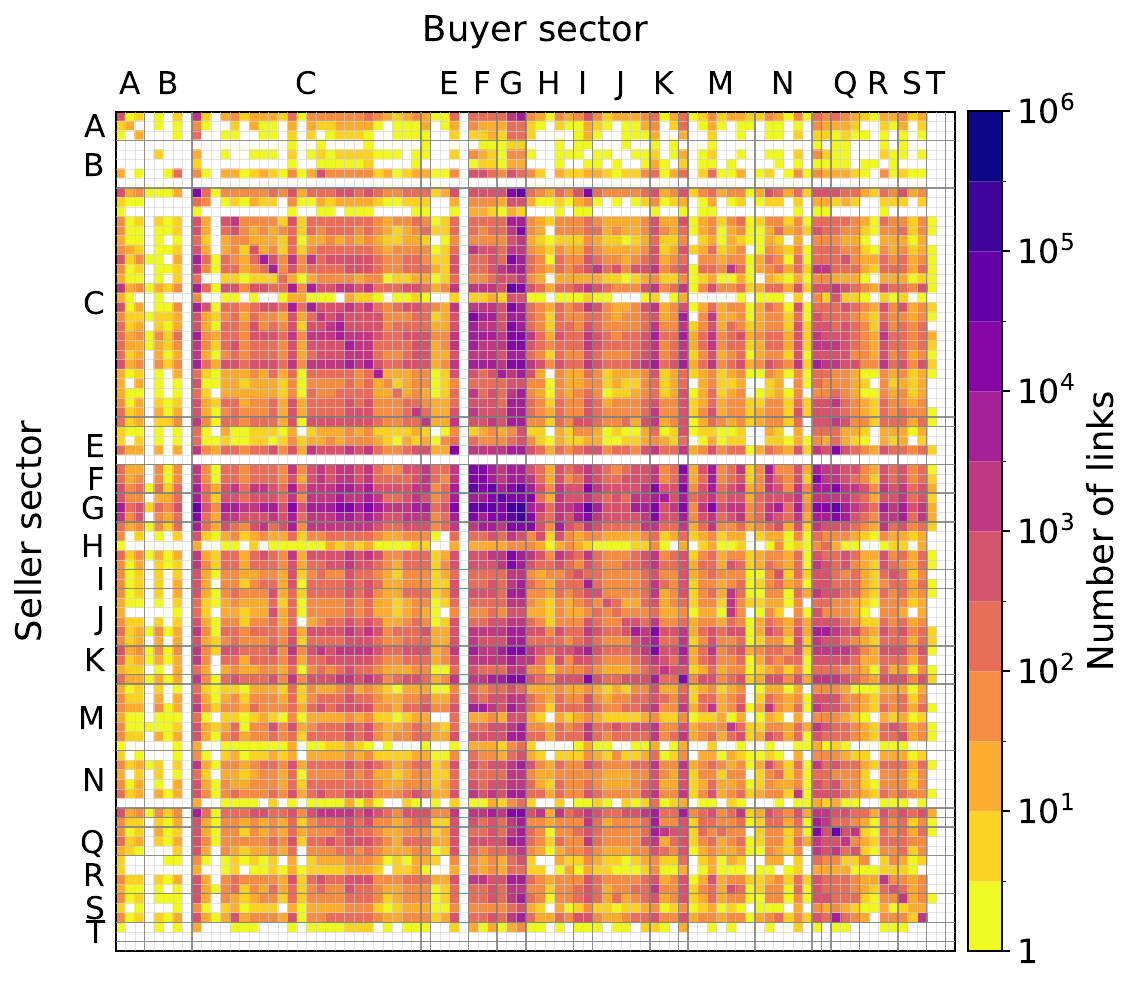}};

            \node[
                anchor=north west,
                inner sep=0,
                xshift=2pt,
                yshift=-2pt,
                font=\bfseries\large
            ] at (panel.north west) {d};
        \end{tikzpicture}
    \end{subfigure}

    \caption{Sector-to-sector link-count matrix heatmaps at the two-digit ISIC level for the empirical (left column) and CC reconstructed (right column) networks for Ecuador trunc. (top row) and Japan (bottom row). Matrix values represent the number of directed firm-level supplier–buyer relationships going from the firms in the seller sector (vertical axes) to firms in the buyer sector (horizontal axes), at the two-digit ISIC level. Axes are grouped by ISIC sections. The CC reconstructions preserve the broad sector-to-sector connectivity patterns in both countries, including the diagonal, and show how systematic biases can transfer across countries, e.g., overestimating links between manufacturing firms in Ecuador and underestimating them in Japan.
    }
    \label{fig:four_panel}
\end{figure*}

The industry affiliations of a supplier and its buyer constitute important economic information. For example, they proxy what type of product a supply link represents and how important the relationship is for both firms, and hence how much a disruption of that link matters \parencite{pichler2022forecasting,diem2022quantifying}. 

Figure~\ref{fig:four_panel} shows the sector-to-sector matrices of the empirical and CC reconstructed networks at the two-digit ISIC level, in which each pair of sectors ($s$,$t$) represents the number of links from firms in the seller sector $s$ to firms in the buyer sector $t$. The CC reconstructions reproduce the main sector-linkage patterns, including the dominant sector blocks and the concentration of links along the block diagonal, which reflects the tendency of firms to trade within their own sector.
PFI shows that the \texttt{sector\_match} feature, which indicates whether the supplier and buyer firms have the same four-digit ISIC sector code, is important to reproduce this diagonal (Supplementary Section~\siref{sec:pfi}). We also find the commonly known feature that retail and wholesale firms buy from and sell to firms belonging to a wide range of sectors, represented by the vertical and horizontal dark coloured strips around G. Note that this is not present in standard input--output tables \parencite{colon2026supply}. 

The remaining deviations mirror the fundamental differences between the two FPNs. Links between manufacturing firms are denser in the Japanese TSR network and links between service firms are denser in the Ecuadorian network, possibly because of the different data collection. For Ecuador, the CC reconstruction underestimates links involving \emph{service} sectors (G--U) and overestimates those involving \emph{goods-producing} sectors (A--F). For Japan, we see the opposite: the CC reconstruction overestimates links involving several service sectors (O--S) and between sectors K (`Financial and insurance activities') and C (`Manufacturing'), and underestimates links between manufacturing firms in sector C. Thus, in both cases, the reconstruction partly carries over the sectoral linkage pattern of the training country, analogous to the sales--degree relationship above.

To quantify these differences, we use the total variation distance (TVD; see Methods), which measures how differently links are distributed across two-digit sector pairs in the empirical and reconstructed networks. TVD ranges from 0 (identical) to 1 (completely different). We compute it from normalised, log-transformed link counts (see Methods) to reduce the dominance of very large sector pairs. In-sample, the framework closely recovers the sectoral distribution of links, with TVDs of 0.12 for Ecuador and 0.10 for Japan. Under CC reconstruction, the TVDs are 0.28 (Japan$\rightarrow$Ecuador) and 0.17 (Ecuador$\rightarrow$Japan). Remarkably, both are lower than the TVD of 0.33 that exists between the TSR and Ecuador trunc. sector matrices, so the reconstructions do not simply copy the sector structure of the training country. As expected, we find that both CC reconstructions recover the total number of links going into and out of each sector (the column and row sums of the sector matrices) more accurately than individual sector-pair counts. Accuracy decreases when we aggregate the FPN into sector networks at the finer four-digit ISIC level, particularly under CC reconstruction (Supplementary Section~\siref{sec:sector_results}), partly because 29\% of observed Japanese links connect four-digit industry pairs that are absent from the Ecuadorian training network, and 20\% of Ecuadorian links connect pairs that are not linked in the Japanese network (Supplementary Section~\siref{sec:sector_features}).

Together, these results show that our ML framework can successfully reproduce the sectoral organisation of trade, as shown by in-sample reconstructions. CC reconstruction preserves salient sectoral properties (i.e., the dominant sector blocks, the prevalence of within-sector trade, importance of sectors around G, and sector-level in- and out-link totals) despite the large differences in economic composition between Japan and Ecuador (Supplementary Section~\siref{sec:sector_features}). CC reconstruction is less accurate for the link counts of individual sector pairs, because these reflect production structures that differ between Ecuador and Japan.

\subsection*{Supply-link distances are well recovered for Ecuador and partly for Japan}

\begin{figure}[tbp]
    \centering

    \begin{subfigure}[b]{0.49\textwidth}
        \centering
        \begin{tikzpicture}
            \node[
                anchor=north west,
                inner sep=0
            ] (panel) at (0,0)
            {\includegraphics[width=\linewidth]{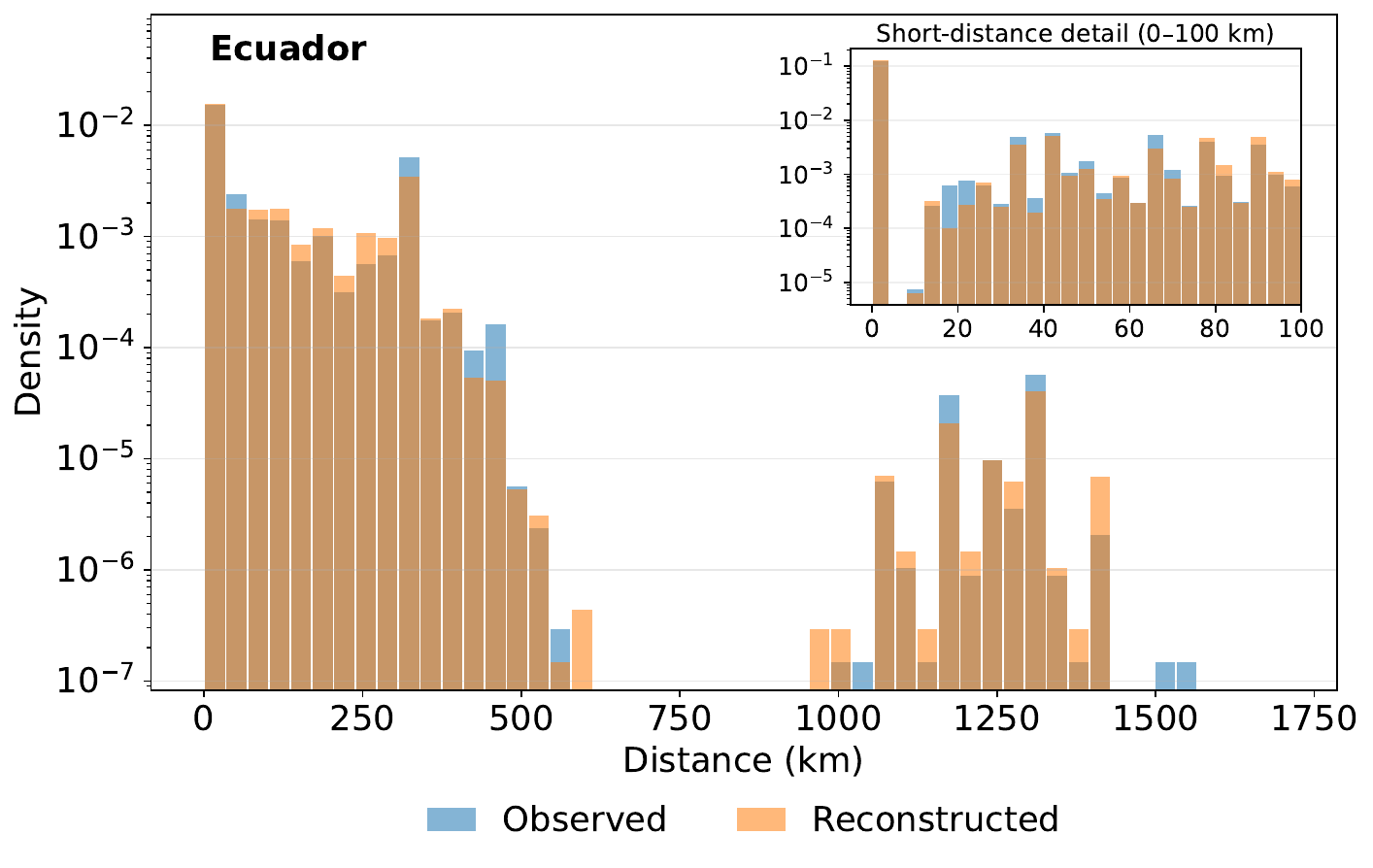}};

            \node[
                anchor=north west,
                inner sep=0,
                xshift=2pt,
                yshift=-2pt,
                font=\bfseries\large
            ] at (panel.north west) {a};
        \end{tikzpicture}
        \label{fig:distance_hist_ecu}
    \end{subfigure}
    \hfill
    \begin{subfigure}[b]{0.49\textwidth}
        \centering
        \begin{tikzpicture}
            \node[
                anchor=north west,
                inner sep=0
            ] (panel) at (0,0)
            {\includegraphics[width=\linewidth]{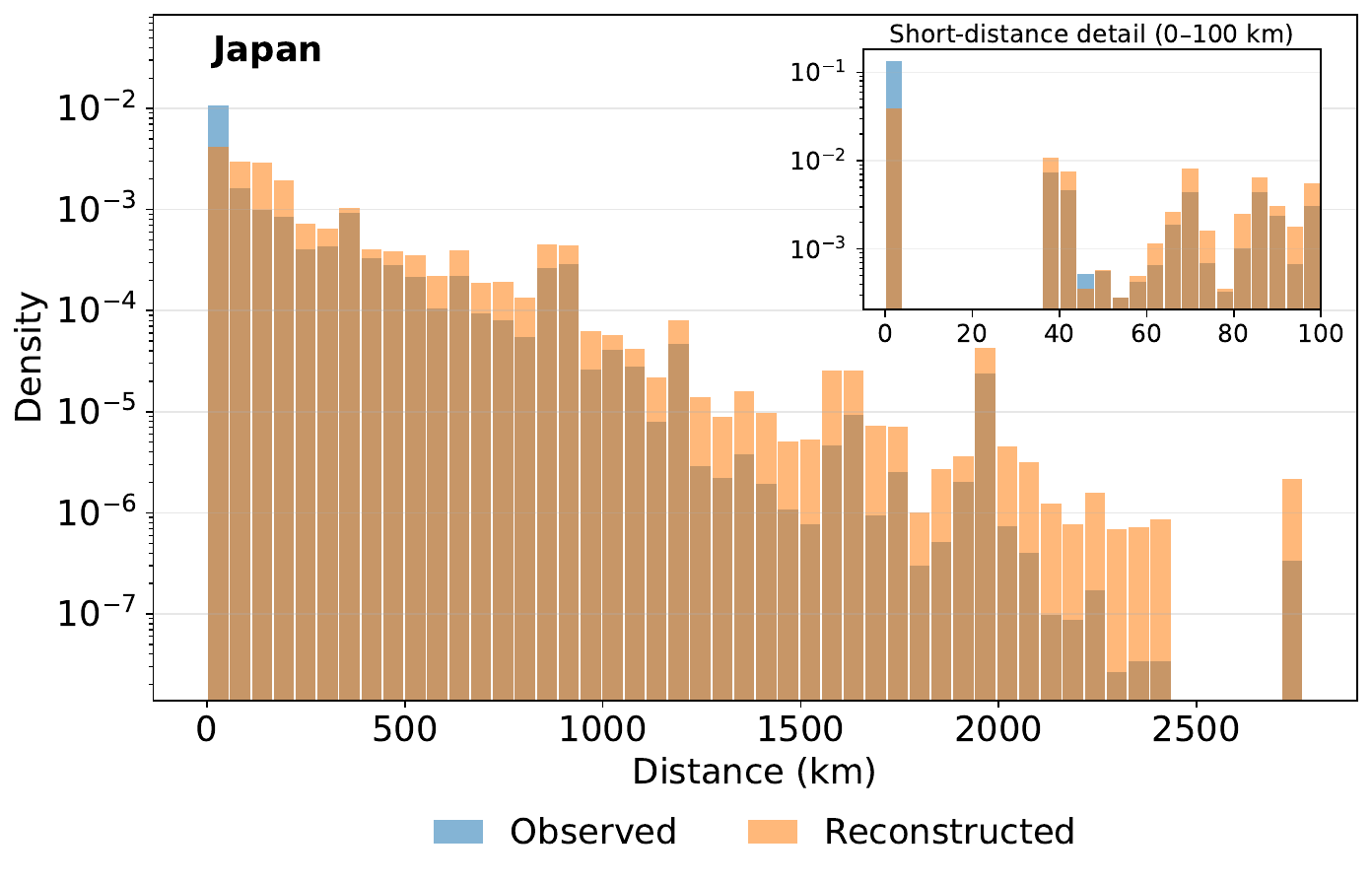}};

            \node[
                anchor=north west,
                inner sep=0,
                xshift=2pt,
                yshift=-2pt,
                font=\bfseries\large
            ] at (panel.north west) {b};
        \end{tikzpicture}
        \label{fig:distance_hist_jpn}
    \end{subfigure}
    \caption{
    Comparison of the distributions of the geographic distance between suppliers and buyers between the observed (blue) and CC reconstructed (orange)  networks for \textbf{(a)} Ecuador trunc. and \textbf{(b)} Japan, shown as normalised histograms on a log scale. Firms are located at the centroid of their canton (Ecuador) or prefecture (Japan), so links within the same unit have a distance of zero. Insets show distances up to 100~km. Bars are semi-transparent, so overlapping bars appear brown. For Ecuador, the reconstructed network closely reproduces the observed distance distribution. For Japan, the reconstruction shows an underestimation of zero-distance links and, consequently, an overestimation of the remaining distance distribution.}
    \label{fig:distance_plots}
\end{figure}

Despite distance playing an important role in trade \parencite{tinbergen1962shaping} and the formation of supplier--buyer relationships \parencite{bernard2019production,juhasz2026co,mungo2023reconstructing}, the spatial structure of reconstructed FPNs has to date not been evaluated in the literature.
We therefore test whether models trained on one country can recover the geographic structure of supply links in another, by comparing the distributions of link distances in the observed (blue) and CC reconstructed (orange) networks (Fig.~\ref{fig:distance_plots}).
For Ecuador, the reconstruction closely reproduces the observed distribution, including distinctive geographic features. While the possible distances are constrained by the known locations of firms in the target country, the model also captures how trading links are distributed across these distances. In particular, it recovers the secondary peak around 300 km (corresponding approximately to the distance between Ecuador's two largest cities) and the long-distance links between the Galápagos Islands and mainland Ecuador. For Japan, the reconstruction is less accurate. It substantially underestimates the share of zero-distance links between firms in the same administrative unit and overestimates link density across the remaining distance distribution.

By contrast, our in-sample (IS) reconstructions recover the respective distance distributions accurately for both countries (Supplementary Section~\siref{sec:distance_results}), which shows that our ML reconstruction framework can capture the distance distribution. 
The Japanese CC performance may hence reflect differences in the geographic resolution of the administrative units that we use to locate firms in Ecuador and Japan. The Japanese distance distribution has no links in the range from 1 to 35 km, whereas Ecuador has many links in this range. Although our country-specific ECDF transformations harmonise distance scales, they cannot correct such differences. Thus, differences in geographic resolution remain a challenge for CC reconstruction, especially when the geographies of the economies differ substantially.

\subsection*{Systemic risk values are well estimated for sectors and regions}

A key use of FPNs is to quantify how shocks, e.g., business interruptions due to natural disasters, propagate through the economy. Reproducing structural properties alone, however, does not yet guarantee that a reconstruction captures these dynamics. Hence, existing reconstruction studies \cite{mancini2026evolution, fessina2026inferring} evaluate how well reconstructed networks reproduce shock-propagation dynamics by computing the Economic Systemic Risk Index (ESRI) \parencite{diem2022quantifying} of every firm in the FPN. 
{The ESRI of firm $i$ corresponds to the share of the total output of all firms in the FPN that is lost due to firm $i$'s hypothetical failure propagating through the network (see Methods).   
As we do not reconstruct transaction values, we compute ESRI on the binary networks, giving all supply links equal weight (see Methods), as in \textcite{reisch2026supply}.
Following \textcite{fessina2026inferring}, we use sector-level systemic importance calculated by summing the ESRI values of firms within each sector as an evaluation metric. We extend this approach to regions and sector--region combinations (Supplementary Section~\siref{sec:esri_results}).

\begin{figure*}[tbp]
    \centering
    \begin{subfigure}[t]{\textwidth}
        \centering
        \includegraphics[width=\linewidth]{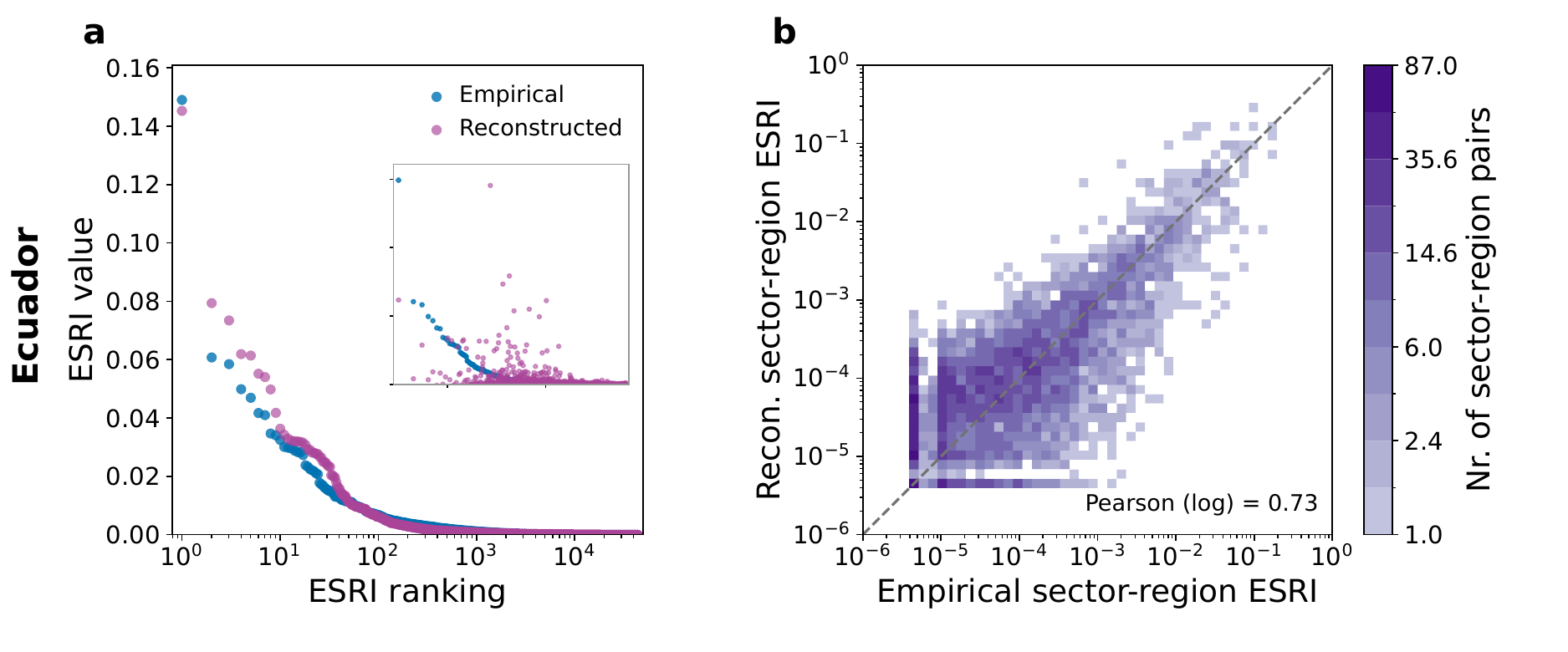}
    \end{subfigure}
    \par\vspace{0.1em}
    \begin{subfigure}[t]{\textwidth}
        \centering
        \includegraphics[width=\linewidth]{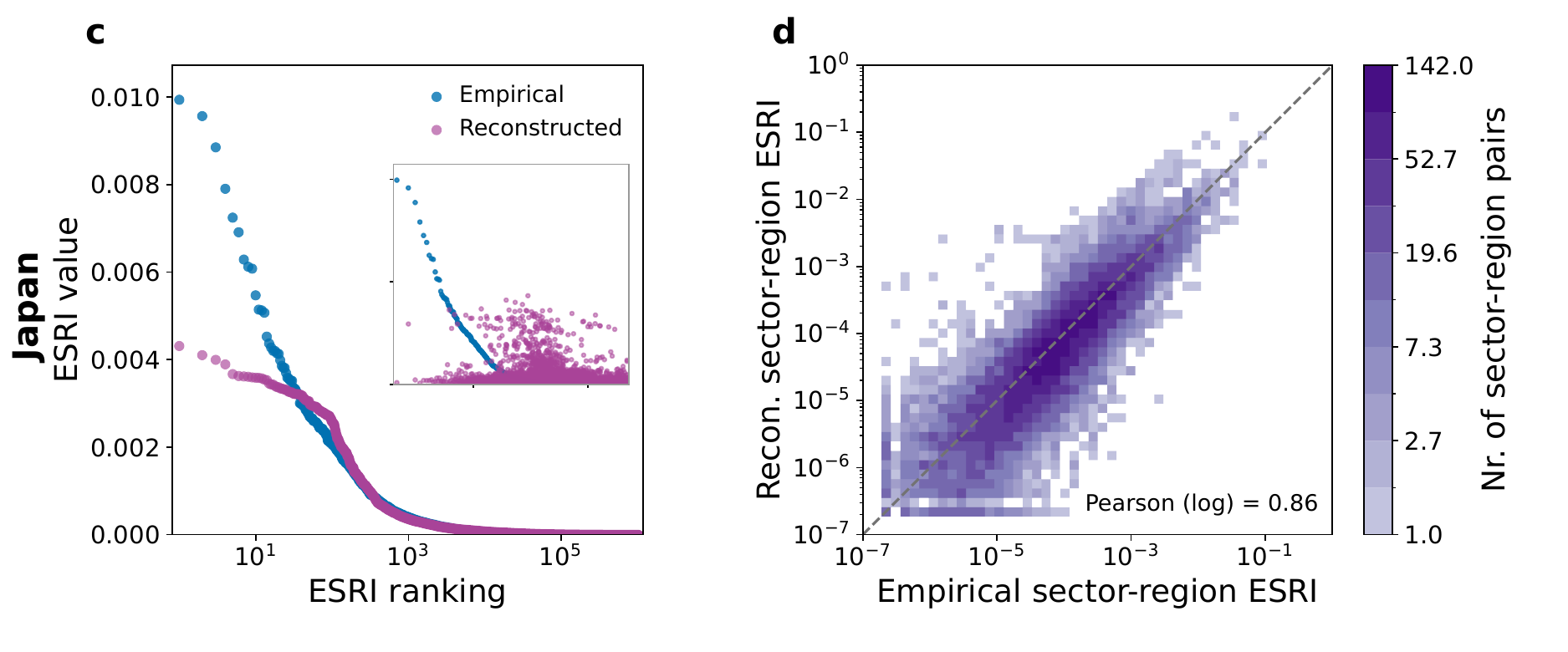}
    \end{subfigure}
    \caption{Economic Systemic Risk Index distributions for the empirical and CC reconstructed networks of Ecuador trunc. (a,b) and Japan (c,d). \textbf{(a,c)}, Rank distribution of firm-level ESRI values. The insets show the reconstructed ESRI of each firm, ordered by its empirical ESRI rank. \textbf{(b,d)}, Heatmaps of the empirical versus the reconstructed cumulative ESRI in each four-digit sector--region pair, computed as the sum of firm-level ESRI values. Colours indicate the number of sector--region pairs per bin, and the dashed line marks equality. The Pearson correlation is computed on log-transformed values.}
    \label{fig:esri_four_panel}
\end{figure*}

Figure~\ref{fig:esri_four_panel} shows the empirical and CC reconstructed ESRI distributions for the Ecuadorian and Japanese networks. 
Results here are for one realisation of the reconstructed networks (see Supplementary Section~\siref{sec:esri_results} for ESRI error bars in the CC reconstruction for Ecuador).
The reconstructed ESRI rank distribution closely follows the empirical one for both Ecuador and Japan, although for Japan the reconstruction underestimates the ESRI of the 20 riskiest firms. The insets show that the reconstructions do not reliably identify which firms are systemically important. The firm-level correlations between reconstructed and empirical log ESRI values are 0.43 for Ecuador and 0.42 for Japan. 
When we sum the ESRI of all firms belonging to the same sector and region, the correlations increase to 0.73 for Ecuador and 0.86 for Japan (Fig.~\ref{fig:esri_four_panel}b,d), and for sectors and regions separately, they exceed 0.9 in both countries (Supplementary Section~\siref{sec:esri_results}). At the sector level, correlations across all our experiments (above 0.90) exceed those reported in-sample by \textcite{fessina2026inferring} for all their models (0.37--0.87), including those that use more detailed information on the target network. Note that their networks are weighted and ours binary.
Moving from CC to OOS to IS, firm-level correlations rise considerably to 0.64 for Ecuador and stay similar at 0.46 for Japan, whereas sector-, region- and sector--region-level correlations remain comparatively stable across all experiments (Supplementary Section~\siref{sec:esri_results}). For Ecuador, our IS correlation is comparable to the in-sample correlation of the density-corrected gravity model (DCGM) of \textcite{fessina2026inferring}  (0.66), which uses both in-strengths (i.e., network-inferred expenses) and out-strengths (i.e., network-inferred sales) from the target network as well as its link density.

CC reconstruction thus preserves aggregate systemic risk patterns better than the systemic importance of individual firms.
This lower firm-level accuracy is expected. A firm's systemic importance depends on its exact links: reversing one link can turn the only critical supplier of a firm with high market share into its buyer \parencite{diem2022quantifying}, and resampling the same network can change which firms are systemically important \parencite{reisch2022monitoring}. Our reconstructions are therefore suited to assessing systemic risk at the sector and regional level, but not to identifying individual systemically important firms.}

\subsection*{Link prediction ranks firm pairs well at full network scale}

Finally, we report standard binary link prediction evaluation metrics to ensure comparability with the existing reconstruction literature.
Table~\ref{tab:link_prediction_performance} shows the individual-link prediction performance across experiments. 

Precision -- the fraction of predicted links that are actually true links -- is 1.20\% for Ecuador and 0.06\% for Japan in the CC reconstructions, compared with 3.64\% and 0.46\% in-sample (Table~\ref{tab:link_prediction_performance}). These values appear low, but, given the extreme sparsity of national FPNs, a naive classifier selecting links at random would achieve a precision equal to the network density, i.e., only one in every 9,000 predicted links would be correct for Ecuador and one in every 220,000 for Japan. Relative to this baseline, CC precision is approximately 110 times higher for Ecuador and 130 times higher for Japan. Moreover, for Ecuador CC, precision is 3 to 12 times higher than our regression-based baselines (Supplementary Section~\siref{sec:benchmark_results}). 
Unlike previous studies \parencite{mungo2023reconstructing,kosasih2022machine,kosasih2025towards}, we do not undersample non-links in the test set, as this substantially inflates reported precision and area under the precision--recall curve (AU-PR) values. AU-PR summarises the trade-off between precision and recall across prediction thresholds. The mean degree of FPNs grows roughly as $N^{1/3}$ with the number of firms, $N$ \parencite{bacilieri2026firm}, so the number of links grows approximately as $N^{4/3}$, whereas the number of potential links grows as $N^2$. Consequently, link prediction becomes increasingly challenging as network size increases, which is concealed by undersampling non-links. We therefore evaluate reconstruction at the full network scale to assess its performance under realistic application conditions.

\begin{table}[ht]
\centering
\caption{Link prediction performance across networks and reconstruction methods.}
\label{tab:link_prediction_performance}

\small
\setlength{\tabcolsep}{7pt}
\renewcommand{\arraystretch}{1.15}

\begin{threeparttable}
\begin{tabular}{llcccc}
\toprule
Network & Method & AU-ROC$^{\dagger}$ & AU-PR
& Precision (\%)$^{\ddagger}$ & Density (\%) \\
\midrule
\multirow{2}{*}{Ecuador trunc.}
& CC & 0.89 & 0.01 & 1.20 & $1.1\times10^{-2}$ \\
& IS & 0.99 & 0.06 & 3.64 & $1.1\times10^{-2}$ \\
\midrule
\multirow{2}{*}{Japan}
& CC & 0.88 & -- & 0.06 & $4.5\times10^{-4}$ \\
& IS & 0.98 & -- & 0.46 & $4.5\times10^{-4}$ \\
\bottomrule
\end{tabular}

\begin{tablenotes}[flushleft]
\footnotesize
\item[$\dagger$] We compute AU-ROC over the full candidate
universe for Ecuador and over a representative sample for Japan
due to computational constraints. For Ecuador, sample-based and full estimates differ only slightly (CC: 0.91 versus 0.89; IS: 0.98 versus 0.99).
We do not report AU-PR for Japan because the sampled candidate
universe inflates its value, as shown in \textcite{mungo2023reconstructing}.
\item[$\ddagger$] When the reconstructed network contains the
same number of links as the true network, precision, recall,
and F1 are equal. As this condition holds in expectation,
precision $\approx$ recall $\approx$ F1.

\end{tablenotes}

\end{threeparttable}
\end{table}

Our CC predictions rank firm pairs well, as shown by the area under the receiver operating characteristic curve (AU-ROC). AU-ROC measures the probability that a randomly chosen true link receives a higher score than a randomly chosen non-link, ranging from 0.5 (random guessing) to 1 (perfect ranking). For the CC reconstructions, the AU-ROC equals 0.89 for Ecuador and 0.88 for Japan.\footnote{Low precision and high AU-ROC are compatible because AU-ROC depends on the \emph{share} of non-links ranked above true links, whereas precision depends on their \emph{number}. Since non-links outnumber links by a factor of about 9,000 in Ecuador and 220,000 in Japan, even 0.1\% of non-links ranked above the true links would outnumber them 9 to 1 and 220 to 1, respectively.} 
Our cross-country AU-ROC statistics are comparable to those reported for \emph{substantially smaller} within-dataset prediction tasks \parencite{mungo2023reconstructing,lee2022business,kosasih2022machine}. Notably, \textcite{mungo2023reconstructing} obtained AU-ROC values of 0.80--0.87 when predicting links across countries within the same FactSet dataset, covering approximately 6,700 predominantly listed firms, but only 0.65 when predicting between FactSet and the 10,000 largest firms in Ecuador's VAT network. This demonstrates that high discriminative performance is maintained when making cross-country predictions between substantially different national FPNs at a much larger scale. 
This discriminative ability is also evident across different firm characteristics: in both cross-country experiments, observed links consistently receive higher model scores than non-links when conditioning on firm sales, geographic distance and sector affiliation (Supplementary Section~\siref{sec:raw_scores}).

\subsection*{A full-scale, cross-country reconstruction of Japan reproduces key features of VAT networks}

\begin{figure}[bp]
    \centering
    \includegraphics[width=\textwidth]{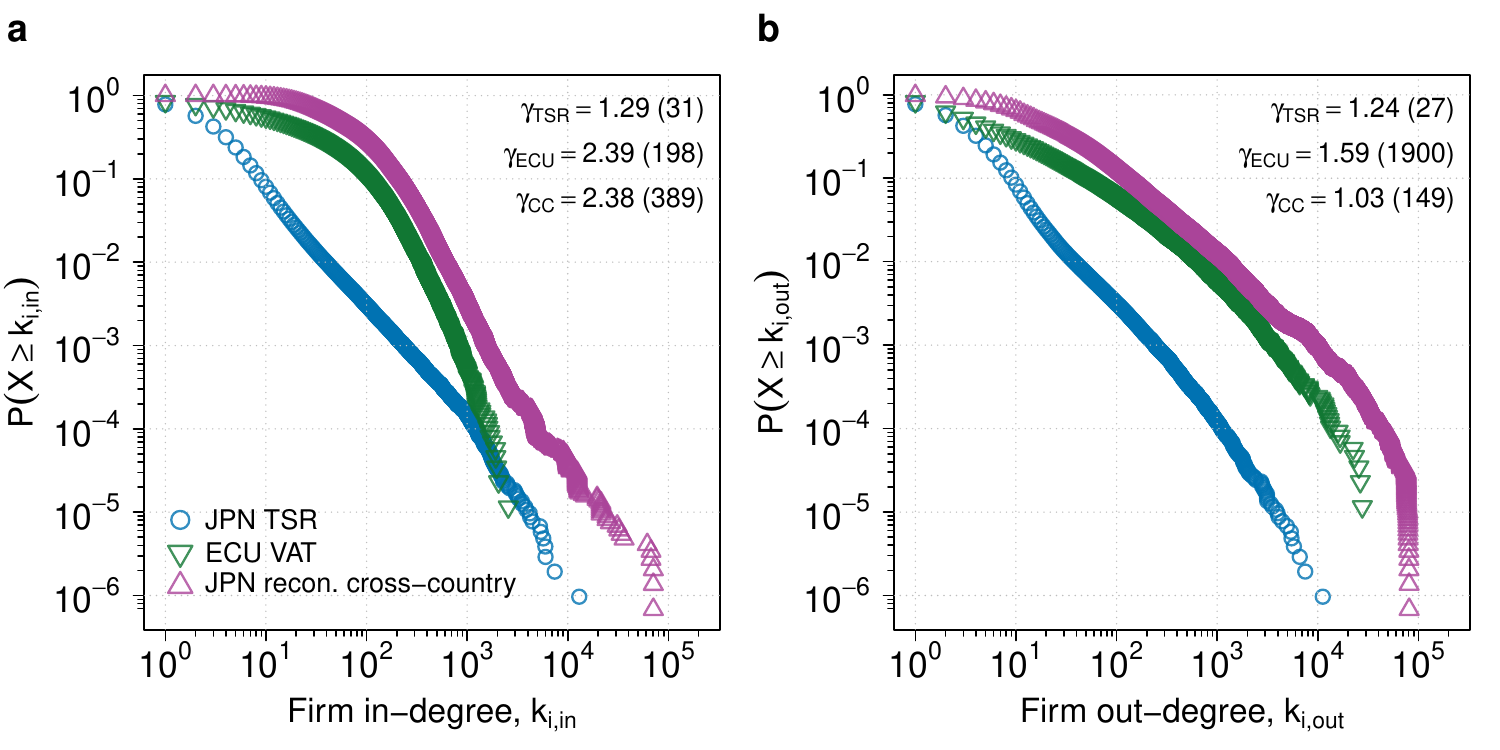}
    \caption{CCDFs of the degree distributions for the cross-country, VAT-like FPN reconstruction for Japan with mean directed degree targeted at 100 (JPN recon. cross-country). We train the model on the full Ecuadorian VAT network (ECU VAT). For comparison, we include the incomplete Japanese TSR network (JPN TSR) that is available to us. The reconstructed network exhibits heavy-tailed in- and out-degree distributions, consistent with empirical FPNs, but does not fully reproduce their characteristic asymmetry.
    We estimate power-law CCDF tail exponents $\gamma$ and their lower
    cutoffs $k_{\min}$ using the method of
    \textcite{clauset2009power}.}
    \label{fig:jpn_full_ccdfs}
\end{figure}

We now apply our framework to its intended use case -- a country where VAT FPN data are unavailable -- by reconstructing a VAT-like FPN for Japan.  Unlike the survey-based TSR network, which captures only a subset of links, VAT-based FPNs provide the most complete coverage available. Our objective is therefore to approximate the more complete structure of Japanese production relationships that would be observed in VAT data. The empirical scaling relationship between the number of firms and average degree reported for empirical VAT-based FPNs by \textcite{bacilieri2026firm} suggests that the approximately 1.47 million firms in the Japanese TSR network should be connected by a network with about 150 million links, while the survey-based TSR Japan network contains about 4.8 million links. We reconstruct such a VAT-like network using our ML model trained on the complete Ecuadorian VAT network. As we cannot compare our reconstruction against a ground truth national Japanese FPN, we compare its properties with empirical values reported for fully observed \parencite{bacilieri2026firm} and high-coverage \parencite{magerman2026beyond} FPNs (Table~\ref{tab:networks_summary}). Because these studies only consider networks with 800,000 to 60 million links, these values serve as reference ranges.

We find that, also for the full-scale VAT-like reconstruction, our framework recovers important network features corresponding to reported VAT-based FPNs.
Figure~\ref{fig:jpn_full_ccdfs} shows that the reconstructed network exhibits heavy-tailed in- and out-degree distributions. The estimated tail exponents (2.38 for the in-degree and 1.03 for the out-degree) also indicate a heavier out-degree than in-degree tail, which is characteristic of empirical FPNs (albeit 1.03$<$1.4), whereas the TSR network has two similar exponents, suggesting that transfer learning makes the reconstructed Japanese network more VAT-like than the existing TSR network. Additionally, the reconstruction has realistic values for several topological properties. These include the out-degree ratio between the 99th and 90th percentiles, the corresponding in-degree ratio, negative assortativity, the total least squares (TLS) slope between firms' in-degrees and out-degrees and the ordinary least squares (OLS) slope of log sales on log out-degree, where we obtain sales from firm-level financial data. 

Other properties are captured less well. 
The upper tail of the reconstructed out-degree distribution is truncated. The 44 largest suppliers all have close to 80,000 buyers, about 5\% of all firms, whereas the largest supplier in the Ecuadorian VAT network sells to roughly a third of all firms (Fig.~\ref{fig:jpn_full_ccdfs}b). The reconstruction therefore likely underestimates the number of buyers of the largest suppliers.
Table~\ref{tab:networks_summary} shows that the reconstruction overestimates the OLS slope of log out-degree on log sales compared to empirical networks. This indicates that firm out-degree relies more heavily on firm sales than in empirical FPNs, which is consistent with supplier sales being the most important feature for out-degrees (Supplementary Section~\siref{sec:pfi}). Conversely, we underestimate the fractions of firms with zero in-degree and zero out-degree, reciprocity and the local and global clustering coefficients. The underestimation of reciprocity and clustering is consistent with our validation experiments. The reconstructed sector-to-sector matrices replicate the important sector patterns that are also present in empirical FPNs (see Supplementary Section~\siref{sec:jpn_nationwide_res}).
To sum up, this experiment shows that our methodology scales to the actual application task at hand and creates a synthetic network between real firms that reproduces several characteristic properties of empirical VAT-based FPNs more closely than the currently available TSR network.

\section*{Discussion}

Our results show that a machine-learning model trained on the FPN of one country can reproduce key structural properties of another country's FPN. We validate this cross-country transfer learning framework between Ecuador and Japan in both directions along five dimensions that matter for economic applications. We then apply our model trained on Ecuadorian data at full scale to reconstruct an unobserved VAT-like Japanese FPN with approximately 150 million links. The results of this experiment show that we can reproduce important properties of national VAT FPNs, including heavy-tailed degree distributions, size--degree relationships and negative assortativity, at national scale for one of the largest domestic economies.

Here, we establish, for the first time, that national-scale cross-country FPN reconstruction is practically feasible and reproduces important FPN characteristics. Existing work reconstructs links or networks within one economy, where FPN data are already available. The only earlier attempt is \textcite{mungo2023reconstructing}, which was a small-scale application, only partly successful, used undersampled test sets and did not evaluate the network properties of the reconstructions. 
By comparison, we apply transfer learning between two large national FPNs with up to 1.5 million firms, score \textit{all} candidate firm pairs (up to $2\times10^{12}$ for Japan), express continuous features in relative terms through domain adaptation and harmonise the data coverage of the networks. 
Although we only test one pair of countries, Ecuador and Japan differ substantially in economic and geographic scale, industrial composition and data collection. This makes the success in cross-country reconstruction particularly striking and is encouraging evidence that our findings generalise to other country pairs.

Importantly, we recover structural properties of national FPNs without imposing detailed constraints derived from the target network.
Methods that have thus far demonstrated strong performance in recovering sector-to-sector link-count distributions require detailed information about the target network. For instance, the stripe-corrected gravity model of \textcite{ialongo2022reconstructing} requires firm-level purchases disaggregated by supplier sector. Similarly, methods that perform well in recovering the economic systemic risk index (ESRI,\parencite{diem2022quantifying}), such as some evaluated by \textcite{fessina2026inferring}, rely on additional information, e.g., sector-level link densities, which are generally unavailable in countries without accessible firm-level production network (FPN) data.
Our approach achieves better performance than the models compared in \textcite{fessina2026inferring}  in terms of sector-level ESRI while relying on only three firm-level characteristics and the target link density during validation. For practical applications, we have also shown that we can estimate the total number of links from the scaling relationship reported by \textcite{bacilieri2026firm}. At the firm level, our Ecuadorian in-sample reconstruction finds a correlation of empirical and reconstructed ESRI values comparable to the DCGM model that uses in- and out-strengths and target network link density \parencite{fessina2026inferring}. This shows that our approach is applicable for the many countries where only information on firm characteristics is available.

Realistic geospatial patterns of supply links are important for many FPN applications. For instance, they are needed to model how localised disruptions, such as floods or earthquakes, can propagate through the economy and cause losses outside of the directly affected regions \parencite{inoue2019firm,koks2019understanding,verschuur2022systemic,verschuur2023systemic,colon2021criticality,colon2026modeling}. However, the reconstruction literature has not yet tested whether such patterns are recovered. Here, we evaluate the distance distributions of reconstructed supply links and find that CC reconstruction recovers them well for Ecuador but less well for Japan. We emphasise the importance of making the geographic distribution of supply links a standard dimension for validating FPN reconstructions.

The successful reconstruction of important network statistics across economies as different as Ecuador and Japan suggests that the way firms' sales, sectors and locations relate to their supply links is surprisingly similar and learnable across countries.
Yet, the differences between IS and CC performance reveal that other relationships are less transferable. In our experiments, three challenges limited cross-country reconstruction, all of which could likely be reduced with better-matching train and test countries.
First, differences in network sizes affect the recovery of the degree distributions, particularly their tails, which our country-specific ECDF transformations cannot fully account for. Second, differences in sector structure affect the reconstruction in two ways. The model partly carries over the sectoral linkage pattern of the training country, such as the higher density of links between manufacturing firms in the Japanese network. Moreover, 29\% of observed Japanese links connect pairs of four-digit industries that do not occur in the Ecuadorian training network, so the model cannot make splits on these sector pairs (Supplementary Section~\siref{sec:sector_features}). Third, differences in geographic resolution due to a lack of precise geolocations contribute to the underestimation of within-region links in Japan.
These findings suggest that biases in the cross-country reconstruction could be substantially reduced by choosing, where possible, a pair of train-test economies with similar characteristics.
In this respect, training on multiple national FPNs could further improve transferability.

{Beyond these cross-country challenges, the IS performance shows that the ML framework presented here has limitations itself. In particular, we underestimate reciprocity and clustering, which comes from the challenge of reproducing dependencies between links when the space of potential trading partners remains unconstrained \parencite{ng2026synthetic,bhattathiripad2025reconstructing,fessina2026inferring}. Modelling these dependencies explicitly during the network sampling step could improve reconstruction quality, although this must be balanced against computational scalability and the availability of detailed target-network information. 
As we sample links according to their estimated probabilities, our reconstructions are volatile at the individual-link level (Supplementary Section~\siref{sec:realisations}), which causes sensitivity in reconstructions for individual firms: changes in supplier and buyer connectivity are accompanied by large differences in firm-level ESRI (Supplementary Section~\siref{sec:esri_results}).
Our reconstructions are therefore better suited to statistical, sector- and region-level analyses than to identifying individual trading relationships.
In our context, this is relevant given that for the Hungarian VAT FPN, approximately 55\% of observed supply-chain relationships disappear from one year to the next \parencite{reisch2026supply}, while structural properties of FPNs remain stable over time \parencite{bacilieri2026firm}. A possible extension would be to first estimate firms' expected degrees from firm characteristics and use these estimates to apply conditional link sampling using the pairwise link probabilities from our model.}

We have established a holistic validation benchmark for future FPN reconstruction studies by evaluating five key dimensions of FPNs that matter for economic applications: network topology, sector-to-sector connectivity, the geography of supply links, systemic risk (as a proxy for the behaviour of dynamic processes on networks) and link prediction metrics without artificially undersampling non-links in the test set. Our results demonstrate why comprehensive evaluation is important: 
even though precision is low, we successfully reconstruct many important topological and economic properties of the empirical networks, and as we know from experiments, optimising link prediction for precision is not improving reconstruction quality along these five dimensions (Supplementary Section~\siref{sec:temperature_experiment}).
Reporting this set of measures across studies allows for transparency and easy identification of where gaps and future challenges remain.

Finally, this study brings the much-needed \parencite{pichler2023building,mungo2024reconstructing} reconstruction of a global FPN substantially closer. Three well-defined modelling steps remain. 
First, we need to reconstruct weighted networks, i.e., with transaction values. Future work could combine existing methods for transaction weight estimation with our predicted binary links and be validated against aggregate economic information, such as supply-chain input--output data \parencite{colon2026supply}. 
Second, we need to improve the scalability and transferability of domestic FPN reconstructions. More efficient identification of plausible trading partners and integration of partial information from external data could reduce the computational cost of inference and simultaneously improve individual-link recovery. 
Third, we need to reconstruct cross-border supplier--buyer relationships to connect the domestic networks into a global FPN, for which we can use commercial or national firm-level customs datasets with international links.

To conclude, our study finds that we can use data from countries where the FPN is observed to reconstruct FPNs in economies where FPN data remain inaccessible but firm characteristics are known, for instance through databases such as Orbis. 
This unlocks the use of FPNs for large-scale, geospatial analyses beyond the handful of countries where comprehensive FPN data are available. The results also open up a clear, feasible path towards reconstructing the global FPN.

\section*{Methods}

\paragraph{Datasets and network preparation.}

We use FPNs from Ecuador and Japan. We construct the Ecuadorian network from 2015 administrative VAT transaction records, which contain about 87 thousand firms and 3.39 million directed and weighted supplier--buyer links. The Japanese network is based on 2021 survey data from Tokyo Shoko Research (TSR) and contains approximately 1.47 million firms and 4.78 million observed unweighted links. For the experiments, we restrict both networks to their largest weakly connected components (LWCCs), leaving 86,345 firms in Ecuador and 1,033,348 firms in Japan. Supplementary Sections~\siref{sec:raw_data_preprocessing} and~\siref{sec:data_network_statistics} provide further details on the datasets, input data and pipeline structure.

The two datasets differ substantially in their coverage. While the Ecuadorian VAT data record transactions between registered firms, the Japanese survey captures only a fraction of the underlying relationships, estimated at approximately 150 million links. Such differences in coverage can affect observed network structure more strongly than differences between countries \parencite{bacilieri2026firm}, potentially confounding cross-country comparisons (Supplementary Section~\siref{sec:trunc_to_full}).\footnote{For example, applying a reporting threshold of 25,000 euros to the Hungarian FPN in 2022 retains only 7\% of links but 91\% of total sales volume, showing that the majority of links do not carry large monetary weight \parencite{tabachova2025combined}.} To make the networks more comparable, we construct a truncated Ecuadorian network by retaining transactions above USD 24,257.87, such that the truncated network matches the mean degree of the TSR network (Supplementary Section~\siref{sec:ecu_truncation}). After restricting it to its LWCC, this yields 43,127 firms and 199,462 links, with approximately the same mean degree as the observed Japanese network. For the full-scale, VAT-like Japanese reconstruction, we instead use the full set of approximately 1.47 million Japanese firms and train on the full Ecuadorian network.

\paragraph{Feature construction.}

{Following \textcite{brintrup2018predicting}, we treat network reconstruction as a directed link-prediction problem. For each potential supplier--buyer pair $(i,j)$, we construct six features from supplier and buyer sales, their sector affiliations, and the geographic distance between them.

The source of firm sales differs between the two datasets. For Japan, sales come from companies' balance-sheet data, also collected by TSR. For Ecuador, we have no access to financial statements, so we use network-inferred sales, i.e., the total value a firm sells to other firms in the full VAT network (Supplementary Section~\siref{sec:ecu_vat_data}). Consequently, Ecuadorian firms without customers in the full network have zero sales. When Ecuador is the target network, the sales feature therefore carries some information about firms' out-degrees that would not be available in a typical application. In the truncated network, this information is partial: zero sales implies zero out-degree, but firms with positive sales can still lose all their outgoing links through truncation. The cross-country reconstruction of Japan and the national Japanese reconstruction use balance-sheet sales and are not affected.

To ensure consistent geographic information across countries, we assign firms to the centroids of their respective administrative regions (cantons in Ecuador and prefectures in Japan) and calculate pairwise distances using the haversine formula (Supplementary Section~\siref{sec:distance_distribution}).

Since firm sales and geographic distances differ substantially across economies, we transform these variables into within-country empirical cumulative distribution function (ECDF) ranks on $[0,1]$ (Supplementary Section~\siref{sec:feature_scaling}). This allows the model to learn from firms' relative positions within each economy rather than their absolute sales or distances, making the features more comparable across countries.

We harmonise sector classifications to ISIC Rev. 4 using official concordance tables. We include four-digit categorical sector affiliation for each firm and an indicator for whether the supplier and buyer belong to the same four-digit sector (Supplementary Sections~\siref{sec:sector_features} and~\siref{sec:sector_granularity}).}

\paragraph{Model training and prediction.}

We train a gradient-boosted decision-tree classifier (LightGBM; \parencite{ke2017lightgbm}; Supplementary Section~\siref{sec:lightgbm_model}) on observed supplier--buyer links and a subsampled number of firm pairs without an observed link. Since FPNs are extremely sparse, the training data would otherwise be dominated by non-links, which makes it difficult for the model to identify actual supplier--buyer relationships. We therefore undersample 50 non-links for each link during training to reduce this imbalance (Supplementary Sections~\siref{sec:subsampling_ratio} and~\siref{sec:ssr_sensitivity}).

For prediction, we apply the trained model to the full space of possible directed supplier--buyer pairs in the target country. Unlike approaches that evaluate link prediction on artificially undersampled test sets (thereby artificially boosting evaluation metrics), we retain all non-existing candidate links, allowing us to assess predictive performance under the extreme sparsity of national FPNs. The trained model assigns each candidate pair $(i,j)$ a score $\ell_{ij}$ representing the predicted log-odds of a supplier--buyer relationship (Supplementary Section~\siref{sec:lightgbm_model}). Supplementary Section~\siref{sec:benchmark_models} details the gravity-based and logistic-regression benchmarks.

\paragraph{Network sampling.}

The trained classifier returns, for each candidate pair $(i,j)$, a raw score $\ell_{ij}$ that estimates the log-odds of a link, $\ell_{ij}=\log\!\left[\hat p_{ij}/(1-\hat p_{ij})\right]$, because LightGBM minimises the logistic loss (Supplementary Section~\siref{sec:lightgbm_model}). The logistic (sigmoid) function converts this log-odds score into a raw link probability,
\[
\hat p_{ij}\equiv\sigma(\ell_{ij})=\frac{1}{1+e^{-\ell_{ij}}}.
\]
These raw probabilities are not link probabilities in the target network, for two reasons. First, we keep only $\kappa=50$ non-links per link during training (Supplementary Section~\siref{sec:subsampling_ratio}), so the training data contain far more links relative to non-links than any real FPN. Second, the link density of the target network generally differs from that of the training network \parencite{bacilieri2026firm}. Both differences mainly change the overall level of the log-odds rather than how pairs are ranked. If we subsample non-links uniformly at random, the log-odds of every pair shift by the same constant. We therefore correct the scores with a single global shift $\delta$ on the log-odds scale and an optional temperature $\tau>0$:
\[
\ell^{*}_{ij}=\frac{\ell_{ij}}{\tau}+\delta,
\qquad
\hat p^{*}_{ij}=\sigma\!\left(\ell^{*}_{ij}\right),
\]
where the star denotes calibrated quantities. The shift parameter $\delta$ determines the overall level of the probabilities, while the temperature parameter $\tau$ controls how strongly links concentrate among high-scoring pairs. At $\tau=1$ the transformation is a pure shift, which preserves the model's ranking \emph{and} relative odds of all pairs. Values of $\tau<1$ move the sampling towards selecting the top-scoring pairs, and $\tau>1$ spreads links more evenly. This rescaling has the form of Platt scaling and, at $\tau=1$, of the fitness model (Supplementary Section~\siref{sec:network_realisation}). We use $\tau=1$ throughout and show the effect of other values in Supplementary Section~\siref{sec:temperature_experiment}.

We choose $\delta$ such that the expected number of links in the reconstructed network equals a target number of links, $\sum_{(i,j)}\hat p^{*}_{ij}=E_{\mathrm{target}}$, where the sum runs over all $N(N-1)$ ordered pairs of distinct firms. The left-hand side increases monotonically in $\delta$, so the solution is unique, and we find it by bisection search. Because evaluating the sum over more than $2\times10^{12}$ pairs at each step is computationally expensive, we approximate the distribution of $\ell_{ij}$ with a histogram of $B=10^{6}$ bins, recorded during inference, and (under the assumption of  $\tau=1$) solve 
\[
\sum_{b=1}^{B} n_b\,\sigma\!\left(\ell_b+\delta\right)
= E_{\mathrm{target}},
\]
where $\ell_b$ is the representative score of bin $b=1,\ldots,B$ and $n_b$ is the number of firm pairs in that bin (Supplementary Section~\siref{sec:network_realisation}).

After calibrating $\delta$, we generate the reconstructed network by independently drawing each link from a Bernoulli distribution, $A_{ij}\sim\mathrm{Bernoulli}(\hat p^*_{ij})$. 
This differs from approaches that select a fixed number of highest-scoring links to maximise precision \parencite{garciaperez2020precision,mungo2023reconstructing}. 
Because each reconstruction is a random draw, our stochastic approach would allow us to run shock-propagation scenarios across multiple network realisations and report uncertainty bands for the resulting economic outcomes.
Aggregate network statistics remain highly stable across independent network realisations, though there is substantial variation in which individual links end up in the reconstructed networks across such runs (see Supplementary Section~\siref{sec:realisations}). In addition, Supplementary Section~\siref{sec:network_realisation} provides further details on the network sampling step.

For the validation experiments, we set $E_{\mathrm{target}}$ equal to the observed number of links in the target network. For the national Japanese reconstruction, where the complete network is unobserved, we estimate the number of links using the empirical relationship between network size and link counts reported by \textcite{bacilieri2026firm}. We assess the sensitivity of our results to misspecification of the target average degree in Supplementary Section~\siref{sec:avg_degree_sensitivity} and find that results become sensitive to only large relative deviations of around 25\% or more.

\paragraph{Evaluation of reconstruction quality.} 
We evaluate reconstruction quality at two levels. First, we assess the ability of the model to identify individual supplier–buyer relationships using standard classification metrics, including precision and the areas under the receiver operating characteristic (AU-ROC) and precision–recall (AU-PR) curves. Second, we evaluate how well the reconstructed networks reproduce the structural properties of the observed FPNs. We compare degree distributions, reciprocity, assortativity and clustering, as well as the distribution of links across sectors, firm sizes and geographic distances. 

To quantify differences between observed and reconstructed distributions, we use two measures. We use the Kolmogorov--Smirnov (KS) distance, which measures the largest absolute difference between their cumulative distribution functions:
\[
D_{\mathrm{KS}}(P,Q)=\max_{k\geq 0}\left|F_P(k)-F_Q(k)\right|,
\]
where $F_P$ and $F_Q$ are the cumulative distribution functions of the (discrete) observed and reconstructed distributions, respectively. KS statistics range from zero (identical distributions) to one (distributions without overlap).
We use the KS distance to assess agreement between degree distributions.

The total variation distance (TVD) measures differences in probability mass between categories as
\[
D_{\mathrm{TV}}(P,Q)=\frac{1}{2}\sum_b |P_b-Q_b|,
\]
where \(P_b\) and \(Q_b\) denote the normalised link-count distributions over sector pairs \(b\) in the observed and reconstructed networks, respectively. To reduce the influence of sector pairs with exceptionally large link counts and match the visual representation of the sector-to-sector matrices, we apply a \(\log(1+x)\) transformation to the counts before normalisation, i.e., \(P_b=\log(1+C_b)/\sum_j\log(1+C_j)\), where \(C_b\) is the observed number of links in sector pair \(b\). We define \(Q_b\) analogously for the reconstructed network. TVD ranges from zero for identical distributions to one for distributions with no overlapping probability mass. 
Supplementary Section~\siref{network_defs} defines the other evaluation metrics.

We compute the Economic Systemic Risk Index (ESRI; \parencite{diem2022quantifying}) using the Julia implementation of \textcite{devetak2026esricascade}. Since our networks are binary, we assign equal weight to all links (as in \cite{reisch2026supply}) and simulate the failure of each firm, measuring the resulting aggregate disruption through upstream and downstream shock propagation. We treat both critical and important inputs as essential. Results are robust to alternative essentiality specifications. Cascades are iterated with a tolerance of $10^{-3}$ and a maximum of 40 iterations (default settings), applying the same procedure to empirical and reconstructed networks.

\section*{Data and code availability}

We do not have permission to share the two firm-level datasets because of the sensitive nature of the data. The Ecuadorian dataset is a confidential, administrative dataset with restricted access. The data for the Japanese FPN are based on a survey done by Tokyo Shoko Research (TSR), one of the leading credit research agencies in Tokyo, supplied to us through the Research Institute of Economy, Trade and Industry (RIETI). The data are not in the public domain but are commercially available from Tokyo Shoko Research, Ltd., http://www.tsr-net.co.jp/, webmaster@tsr-net.co.jp. The authors had no special access privileges to the data.

\section*{Acknowledgments}

T.T.H. was supported by the Engineering and Physical Sciences Research Council [grant number EP/W524311/1].
C.D. was supported by the UK Research and Innovation MSCA Postdoctoral Fellow guarantee under EP/Z003199/1.
F.L. would like to thank Baillie Gifford and the Institute for New Economic Thinking at the Oxford Martin School for funding.
H.I. acknowledges financial support from the Japan Society for the Promotion of Science (JSPS; https://www.jsps.go.jp/english/) through JSPS KAKENHI grants JP23K25520, JP24K00247, JP24K01108, JP25K01454, JP26K00349 and JP26K22092.
The authors thank Ecuador’s Servicio de Rentas Internas (SRI), which provided the data for research purposes.
 The authors would also like to thank members of the Complexity Economics group at the Oxford Institute for New Economic Thinking, the Oxford Programme for Sustainable Infrastructure Systems and the Eurostat AIML4OS project for useful comments and discussions.

\section*{Author contributions}

T.T.H., C.D. and F.L. conceived the work and developed the methodology. T.T.H. analysed the data and wrote the code. P.A.E. prepared and cleaned the Ecuadorian data. H.I. prepared and cleaned the Japanese data. T.T.H. and H.I. performed the numerical experiments. T.T.H., C.D. and F.L. analysed and interpreted the results. C.D., F.L. and J.H. provided scientific guidance and supervision. T.T.H. and C.D. wrote the initial manuscript. All authors read, commented on and approved the manuscript.

\section*{Competing interests}

F.L. is a scientific advisor to Macrocosm Inc. The other authors declare no competing interests.

\printbibliography

\subfile{si_public}

\end{document}

%% file: si_public.tex
\clearpage
\setlength{\parindent}{0pt}
\setcounter{tocdepth}{2}

\setcounter{section}{0}
\setcounter{figure}{0}
\setcounter{table}{0}
\setcounter{equation}{0}

\renewcommand{\thesection}{S\arabic{section}}
\renewcommand{\thesubsection}{\thesection.\arabic{subsection}}
\renewcommand{\thesubsubsection}{\thesubsection.\arabic{subsubsection}}
\renewcommand{\thefigure}{S\arabic{figure}}
\renewcommand{\thetable}{S\arabic{table}}
\renewcommand{\theequation}{S\arabic{equation}}

\renewcommand{\theHsection}{S\arabic{section}}
\renewcommand{\theHsubsection}{\theHsection.\arabic{subsection}}
\renewcommand{\theHsubsubsection}{\theHsubsection.\arabic{subsubsection}}
\renewcommand{\theHfigure}{S\arabic{figure}}
\renewcommand{\theHtable}{S\arabic{table}}
\renewcommand{\theHequation}{S\arabic{equation}}

\renewcommand{\thepage}{S\roman{page}}

\begin{refsection}

\begin{titlepage}
\centering

\vspace*{2cm}

{\Large\bfseries Supplementary Information\par}

\vspace{1.2cm}

{\LARGE\bfseries
Reconstructing firm-level production \\
networks through cross-country transfer learning
\par}

\vspace{1.5cm}

{\large
Thijs ter Horst\textsuperscript{1,2},
Christian Diem\textsuperscript{2,3,4,5},
Hiroyasu Inoue\textsuperscript{6,7}, \\
Pablo Astudillo-Estévez\textsuperscript{2,5,8,9}, 
Jim Hall\textsuperscript{1},
François Lafond\textsuperscript{2,3}
\par}

\vspace{1.5cm}

\begin{minipage}{0.9\textwidth}
\small
\begin{flushleft}
\textsuperscript{1} Environmental Change Institute,
University of Oxford, Oxford, UK

\textsuperscript{2} Institute for New Economic Thinking,
University of Oxford, Oxford, UK

\textsuperscript{3} Smith School of Enterprise and
the Environment, University of Oxford, Oxford, UK 

\textsuperscript{4} KOF Swiss Economic Institute, 
ETH Zurich, Zurich, Switzerland

\textsuperscript{5} Complexity Science Hub Vienna,
Vienna 1030, Austria

\textsuperscript{6} Graduate School of Information Science,
University of Hyogo, Kobe 650-0047, Japan

\textsuperscript{7} Center for Computational Science,
RIKEN, Kobe 650-0047, Japan

\textsuperscript{8} Department of Economics, SOAS University of London, London, UK

\textsuperscript{9} Colegio de Economia,
Universidad San Francisco de Quito USFQ,
Quito, Ecuador

\vspace{0.5cm}

\end{flushleft}
\end{minipage}
\vfill
\end{titlepage}

\pagestyle{empty}
\tableofcontents
\clearpage

\pagestyle{plain}
\pagenumbering{arabic}


\section{Data and feature construction} \label{sec:data_preprocessing}

This section describes the data and how they are turned into the firm-pair
dataset used for training and inference.
Section~\ref{sec:raw_data_preprocessing} discusses the input format and the
structure of the training and inference data.
Section~\ref{sec:data_network_statistics} describes the Japanese and
Ecuadorian networks and the three networks we derive from the
Ecuadorian data: a truncated network for the cross-country validation experiments, and a
geographic split for out-of-sample, within-country validation.
Sections~\ref{sec:distance_distribution}--\ref{sec:sector_features} describe
the preprocessing of the distance, sales and sector features so that they are comparable
across countries.

\subsection{Input data and pipeline structure}
\label{sec:raw_data_preprocessing}

Earlier work shows that geographic distance, sector and firm size are important predictors of a link \parencite{mungo2023reconstructing}. We therefore use three firm attributes in the reconstruction: sales, sector classification and geographic location. Depending on the data source, location is available as coordinates, as an administrative region, or both. We use sales but not expenses, as firm-level financial data report expenses less frequently than sales and, to ensure wide applicability of our framework, we do not want to depend on the availability of expense information.

The reconstruction pipeline takes as input a firm-level node list and a directed supplier--buyer edge list for the training network, and a firm-level node list for the target network. Each firm has a unique identifier, and each directed edge runs from a supplier to a buyer. The target network is reconstructed from firm-level information alone. Table~\ref{tab:input_structure} summarises the structure of the input data.

For training, the data are represented as directed firm pairs $(i,j)$, where $i$ is the supplier and $j$ the buyer. Each pair is associated with a feature vector consisting of the supplier's characteristics $\boldsymbol{x}_i$, the buyer's characteristics $\boldsymbol{x}_j$ and pair-specific characteristics $\boldsymbol{x}_{ij}$. Table~\ref{tab:feature_overview} provides an overview of these features, with details on their preprocessing presented in Sections~\ref{sec:distance_distribution}--\ref{sec:sector_features}. Each pair also has a binary label $y_{ij}$, which indicates whether the relationship is observed in the training edge list ($y_{ij}=1$) or not ($y_{ij}=0$). Because production networks are sparse, we take all observed links and add a subsampled set of non-links to the training data (Section~\ref{sec:subsampling_ratio}).

\begin{table}[htbp]
\centering
\small
\caption{Input data structure for the reconstruction pipeline.
The node list (a) contains firm-level attributes and the directed edge list (b)
contains the observed supplier--buyer relationships.}
\label{tab:input_structure}

\begin{minipage}{\textwidth}
\centering
(a) Firm-level node list

\vspace{0.4em}

\small
\setlength{\tabcolsep}{9pt}
\renewcommand{\arraystretch}{1.15}

\begin{tabular}{lll}
\toprule
Field & Data type & Description \\
\midrule
\texttt{firm\_id} & Integer & Unique firm identifier \\
\texttt{sales}    & Numeric & Firm sales \\
\texttt{sector}   & String  & Industry classification code \\
\texttt{lat}      & Numeric & Latitude \\
\texttt{lon}      & Numeric & Longitude \\
\texttt{region}   & String  & Administrative region (canton in Ecuador,
                              prefecture in Japan) \\
\bottomrule
\end{tabular}
\end{minipage}

\vspace{1.5em}

\begin{minipage}{\textwidth}
\centering
(b) Directed supplier--buyer edge list

\vspace{0.4em}

\small
\setlength{\tabcolsep}{9pt}
\renewcommand{\arraystretch}{1.15}

\begin{tabular}{lll}
\toprule
Field & Data type & Description \\
\midrule
\texttt{supplier\_id} & Integer & Supplier firm identifier, taken from \texttt{firm\_id} in the node list \\
\texttt{buyer\_id}    & Integer & Buyer firm identifier, taken from \texttt{firm\_id} in the node list \\
\texttt{weight}       & Numeric & Transaction value, or 1 for binary networks \\
\bottomrule
\end{tabular}
\end{minipage}
\end{table}

\begin{table}[htbp]
\centering

\small
\setlength{\tabcolsep}{9pt}
\renewcommand{\arraystretch}{1.15}

\caption{Features used in the model.}
\label{tab:feature_overview}
\begin{tabular}{llll}
\toprule
Feature & Level & Type & Construction \\
\midrule
Supplier sales  & Supplier & Continuous  & ECDF of sales, $[0,1]$ \\
Buyer sales     & Buyer    & Continuous  & ECDF of sales, $[0,1]$ \\
Supplier sector & Supplier & Categorical & 4-digit ISIC Rev.~4 code \\
Buyer sector    & Buyer    & Categorical & 4-digit ISIC Rev.~4 code \\
Sector match    & Pair     & Binary      & 1 if supplier and buyer share a
                                           4-digit ISIC code \\
Distance        & Pair     & Continuous  & ECDF of distance between region
                                           centroids, $[0,1]$ \\
\bottomrule
\end{tabular}
\end{table}

\subsection{Data description and network statistics}
\label{sec:data_network_statistics}

We use five networks: the Japanese TSR network (JPN TSR), the Ecuadorian VAT network (ECU VAT), a truncated version of the Ecuadorian network (ECU trunc), and two networks that consist of disjoint parts of Ecuador (ECU1 and ECU2). We construct the truncated network from the Ecuadorian VAT dataset to account for differences in data coverage between countries and construct the disjoint partitions to evaluate the pipeline out of sample without a change of country or data source. We discuss the details of each dataset in the subsequent subsections.

\begin{figure}[htbp]
    \centering
    \includegraphics[width=\textwidth]{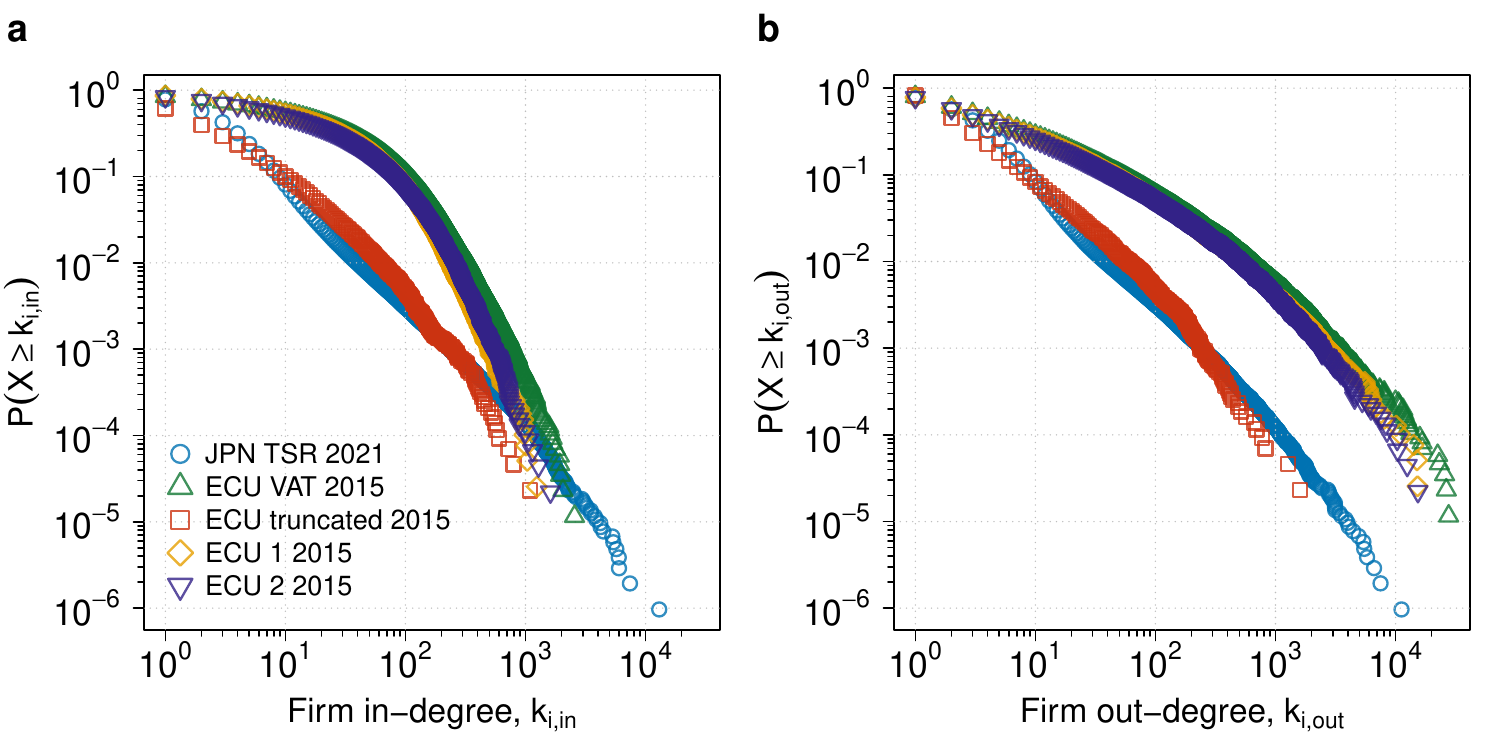}
    \caption{Empirical CCDFs of in-degree (a; number of suppliers) and out-degree (b; number of customers) for the Japanese TSR network (JPN TSR 2021), the Ecuadorian VAT network (ECU VAT 2015), the truncated Ecuadorian network (ECU truncated 2015), and the two geographically split partitions of Ecuador (ECU 1 and ECU 2). The CCDF gives the share of firms with degree at least $k$,
    $\bar{F}_n(k)=\frac{1}{n}\sum_{i=1}^{n}\mathbf{1}\{k_i\geq k\}$.}
    \label{fig:all_ccdfs}
\end{figure}

Figure~\ref{fig:all_ccdfs} shows the in- and out-degree distributions of the five networks and Table~\ref{tab:combined_network_summary} reports their summary statistics. For each network, we consider its largest weakly connected component (LWCC).

\begin{table}[htbp]
\centering
\caption{Summary statistics of the Japanese TSR network (JPN TSR), the Ecuadorian
VAT network (ECU VAT), the truncated Ecuadorian network (ECU trunc; transaction
threshold of USD 24,260) and the two parts of Ecuador (ECU1 and ECU2).
We compute all statistics on each network's LWCC.}
\label{tab:combined_network_summary}

\small
\setlength{\tabcolsep}{7pt}
\renewcommand{\arraystretch}{1.15}

\begin{tabular}{@{\hspace{3pt}}c@{\hspace{5pt}}lrrrrr@{}}
\toprule
& Network statistic
& JPN TSR
& ECU VAT
& ECU trunc
& ECU1
& ECU2 \\
\midrule

& Firms ($N$)
& 1,033,348
& 86,345
& 43,127
& 39,256
& 44,981 \\

& Directed links ($E$)
& 4,775,985
& 3,372,929
& 199,462
& 1,228,902
& 1,312,003 \\

& Link density ($E/(N(N-1))$)
& $4.5\times10^{-6}$
& $4.5\times10^{-4}$
& $1.1\times10^{-4}$
& $8.0\times10^{-4}$
& $6.5\times10^{-4}$ \\

& Mean degree ($E/N$)
& 4.62
& 39.1
& 4.62
& 31.3
& 29.2 \\

\midrule


\multirow{4}{*}{\rotatebox[origin=c]{90}{\textit{In-degree}}}
& Maximum in-degree
& 13,000
& 2,564
& 1,085
& 1,245
& 1,614 \\

& Tail exponent, $\gamma_{\mathrm{in}}$
& 1.29
& 2.39
& 1.92
& 3.24
& 3.02 \\

& Lower cutoff, $k_{\min,\mathrm{in}}$
& 31
& 198
& 84
& 298
& 243 \\

& Zero in-degree (\%)
& 22
& 17
& 39
& 13
& 16 \\

\midrule


\multirow{4}{*}{\rotatebox[origin=c]{90}{\textit{Out-degree}}}
& Maximum out-degree
& 11,219
& 27,703
& 1,599
& 15,239
& 15,368 \\

& Tail exponent, $\gamma_{\mathrm{out}}$
& 1.24
& 1.59
& 1.10
& 1.07
& 1.56 \\

& Lower cutoff, $k_{\min,\mathrm{out}}$
& 27
& 1,900
& 5
& 106
& 714 \\

& Zero out-degree (\%)
& 23
& 15
& 18
& 22
& 22 \\

\midrule


\multirow{4}{*}{\rotatebox[origin=c]{90}{\textit{Structure}}}
& Undirected assortativity ($\times$ 100)
& -6.8
& -12.2
& -7.7
& -13.3
& -12.2 \\

& Reciprocity ($\times$ 100)
& 5.1
& 5.0
& 6.0
& 4.7
& 4.7 \\

& Average local clustering ($\times$ 100)
& 5.6
& 28.0
& 10.3
& 25.3
& 23.2 \\

& Global clustering ($\times$ 100)
& 0.3
& 2.5
& 2.8
& 2.9
& 3.4 \\

\bottomrule
\end{tabular}

\begin{flushleft}
\footnotesize
\textit{Notes:}
Power-law tail exponents and their lower cutoffs are estimated using
the method of \textcite{clauset2009power}.
All statistics in the \textit{Structure} part of the table are multiplied by 100.
\end{flushleft}

\end{table}

The degree distributions for the Ecuadorian VAT network display the characteristic asymmetry between the in- and out-degree distributions, where the tail of the out-degree distribution extends an order of magnitude further than that of the in-degree \parencite{bacilieri2026firm}. By contrast, the Japanese TSR network, which is incomplete, shows a symmetry between the in- and out-degree distributions. This is consistent with results from \textcite{bacilieri2026firm}, who find that the asymmetry between the in- and out-degree distributions disappears once a network is truncated. The estimated tail exponents reported in Table~\ref{tab:combined_network_summary} further confirm this: they are approximately equal (1.29 vs 1.24) for the in- and out-degree distributions of the Japanese network.

These observations suggest that differences in data coverage and network completeness are important when comparing the two national production networks. This is one of the main motivations for constructing a truncated version of the Ecuadorian network (Section~\ref{sec:ecu_truncation}), which, as Figure~\ref{fig:all_ccdfs} shows, also has more symmetric in- and out-degree distributions. The truncation makes the two networks more comparable in terms of their coverage and observed degree distributions, which is useful for validating whether our framework works well.

The degree distributions of ECU1 and ECU2 remain close to those of the full Ecuadorian VAT network, preserving their characteristic shapes and the asymmetry between in- and out-degree. This suggests that splitting Ecuador into two geographical regions preserves important structural properties of the original network. The two resulting subnetworks therefore resemble smaller, self-contained, realistic production networks, which allows us to treat them as distinct regions for our within-country out-of-sample experiments.

Table~\ref{tab:combined_network_summary} shows that applying a transaction threshold of USD 24,260 to the Ecuadorian network reduces the number of observed links by approximately 94\% and the number of firms by 50\%. The two Ecuadorian regional subnetworks (ECU1 and ECU2) exhibit broadly similar structural characteristics. Across all five networks, reciprocity is low (4.7--6.0\%), while degree assortativity is negative, which means that low-degree firms tend to connect to high-degree firms. Clustering, however, varies considerably, with the Japanese network exhibiting substantially lower average local clustering (5.6\%) than the full Ecuadorian network (28.0\%). Section~\ref{network_defs} gives definitions of the network statistics presented here.

\subsubsection{Japan: TSR data}
\label{sec:jpn_network_data}

The Japanese network is built from the Company Information Database and the Company Linkage Database of Tokyo Shoko Research (TSR), one of the largest credit research agencies in Japan. TSR collects annual firm and relationship information through financial statement investigations, corporate document reviews and nationwide surveys \parencite{fujiwara2010large}. The data cover about 70\% of incorporated firms in Japan \parencite{kawakubo2022theory} and have been used in research on Japanese production networks \parencite{bernard2019production,inoue2024disruption}. The firm information includes balance sheet data, headquarter locations and industry codes in the Japan Standard Industrial Classification (JSIC).

Each firm reports up to 24 suppliers and up to 24 customers, selecting those trading partners that it considers ``most important for its business''. A link is also recorded when the trading partner reports it, which is why observed degrees can be much larger than 24. We use the annual TSR data for 2021, the most recent year available to us. The node list contains 1,543,236 firms and the edge list 5,268,480 binary, directed supplier--customer links. After dropping firms without valid sales, location or sector information, 1,469,188 firms and 4,780,077 links remain. Of these firms, 428,393 firms are isolates in the network. This means that they have an active status in the data but neither report nor are reported by any partner. These firms almost certainly trade with other firms, so the isolates reflect gaps in survey coverage rather than an absence of relationships. The LWCC contains 1,033,348 firms and 4,775,985 links.

Because firms report only their most important partners, the TSR network is a truncated view of the underlying network. The truncation is not random: it favours large and economically important partners. The observed mean degree of 4.62 is far below our estimate of 100 for the underlying Japanese node universe. We derive this estimate from the relationship between the numbers of firms and links reported for fully observed domestic production networks by \textcite{bacilieri2026firm}.

\subsubsection{Ecuador: VAT data}
\label{sec:ecu_vat_data}

The Ecuadorian network comes from the value-added tax (VAT) records collected by the Servicio de Rentas Internas (SRI). The data contain the value of the sum of all transactions between registered firms for a given year, documented in US dollars. We call this network ``fully observed'' because it includes all supplier--buyer transactions in the VAT records without any reporting threshold. We use 2015, the most recent year available to us. The data contain 86,619 firms and 3,389,426 links, and the LWCC contains 86,345 firms and 3,372,929 links.

For each firm, we have information on the ``canton'' (administrative region) in which it is located and its 4-digit CIIU Rev.~4 code, i.e., the national version of ISIC Rev.~4. There are a total of 221 cantons. We do not have access to financial statements, so we instead use network-inferred sales, i.e., the out-strength of a firm:
\[
s_i=\sum_{j} w_{ij},
\]
where $w_{ij}$ is the value of the transactions from firm $i$ to firm $j$. 
Consequently, firms without customers in the full VAT network have zero network-inferred sales, and firms with zero network-inferred sales have no observed customers.

\subsubsection{Truncated Ecuadorian network}
\label{sec:ecu_truncation}

The Ecuadorian production network is fully observed, whereas the Japanese network is truncated. \textcite{bacilieri2026firm} show that differences in how production networks are truncated can have a greater effect on their observed structural properties than differences between countries. Training on one network and testing on the other would therefore make it difficult to distinguish between the effects of cross-country differences and differences in data coverage. To address this, we construct a truncated version of the Ecuadorian network that resembles the Japanese TSR network in how firms and links are observed. We use this network for training in our validation experiments, making the train and test data more comparable. This does not eliminate all differences between the two datasets, but reduces the extent to which differences in network coverage affect our evaluation. In Section~\ref{sec:trunc_to_full}, we also show that training on a truncated network and reconstructing its fully observed counterpart, even within the same country, leads to substantial biases in the properties of the reconstructed network compared to the true network. This experiment highlights the limitations of reconstructing complete production networks from incomplete domestic data, which motivates our use of fully observed networks from other countries. It also highlights the importance of accounting for differences in data coverage when evaluating cross-country reconstruction and motivates our use of a truncated Ecuadorian network for validation against the partially observed Japanese TSR network.

Our truncation method is as follows. We remove all links with a value below a 
transaction threshold $T$, which mimics the reporting thresholds of real-world 
production network datasets \parencite{bacilieri2026firm}. We choose $T$ such that the mean degree of the LWCC of the truncated network matches a target value. Raising $T$ removes links but can also remove firms from the LWCC, such that the mean degree is not necessarily monotonic in $T$. We choose the smallest value of $T$ that matches the target mean degree, which is equivalent to the largest network under the constraint. Here, we set the target to the mean degree of the TSR network, 4.62, which gives $T\approx\text{USD}\,24{,}260$. This produces a network that is similar to the one studied in \textcite{fessina2026inferring}, who use a similar threshold of $\text{USD}\,22{,}300$ for the 2008 version of the same Ecuadorian dataset. 

As discussed above, the truncation removes much of the asymmetry between the degree distributions, bringing them closer to those observed in the Japanese TSR network (Figure~\ref{fig:all_ccdfs}). Some differences remain, however. The estimated tail exponents for in- and out-degree differ (1.92 and 1.10), and 39\% of firms have no suppliers, against 22\% in the TSR network. These structural differences present a remaining challenge for cross-country reconstruction.

In the truncated network, we retain the network-inferred firm sales that we computed over the full network before the truncation. This matches the Japanese data, where sales are reported in balance sheet data and hence cover all sales rather than only sales to partners that are visible in the truncated network.

To avoid the introduction of bias through different truncation methods, we have also considered reproducing the truncation procedure induced by the TSR survey design to the Ecuadorian data. However, since it is unclear how firms choose which partners to report, i.e., which trading partners a firm considers as their ''most important'', we opt for a more parsimonious truncation procedure.

\subsubsection{Splitting Ecuador into two sets}
\label{sec:ecu_split}

To test the pipeline out of sample without a change of country or data source, we split Ecuador into two disjoint sets of provinces. We do this instead of using standard cross-validation or a random train-test split, as it allows us to create two regions that resemble smaller countries in themselves. We can therefore study the properties of the empirical and reconstructed regional networks, which retain structural characteristics similar to those observed at the country level. This is a lot harder to guarantee when we construct a random train and test sample from the network.

We refer to these datasets as ECU1 and ECU2. Each set includes one of the country's two main economic hubs, Quito and Guayaquil, and the provinces around them. Each resulting induced subgraph contains only links between firms in the same set. We drop 832,872 (24.6\%) of links between firms across these sets. The LWCC for ECU1 contains 39,256 firms and 1,228,902 links, and ECU2 contains 44,981 firms and 1,312,003 links. We exclude the Galápagos Islands from both sets.

We mostly use this experiment for tuning LightGBM hyperparameters and other aspects of the pipeline, to minimise the influence of these optimisation decisions on the cross-country experiments and preserve the validity of the cross-country assessment.

\subsubsection{Definitions and estimation of network statistics} \label{network_defs}

We represent each production network as a directed graph $G=(\mathcal{N},\mathcal{E})$, with $N=|\mathcal{N}|$ firms and $E=|\mathcal{E}|$ directed supplier--buyer links.
Let $A_{ij}=1$ if firm $i$ supplies firm $j$, and zero otherwise.
The out-degree (number of customers) and in-degree (number of suppliers) of firm $i$ are
\[
k_i^{\mathrm{out}}=\sum_j A_{ij},
\qquad
k_i^{\mathrm{in}}=\sum_j A_{ji}.
\]

The mean in-degree and out-degree equal $E/N$. Network density, or link density, is defined as
\[
\rho=\frac{E}{N(N-1)},
\]
i.e., we exclude self-loops.

Reciprocity measures the fraction of directed links
for which the reverse link also exists:
\[
r=\frac{1}{E}\sum_{i,j}A_{ij}A_{ji}.
\]

We compute degree assortativity on the undirected
version of the network as the Pearson correlation
between the degrees of firms that are connected by a link.
Negative assortativity indicates that highly connected
firms tend to be linked to less connected firms.

We also measure local and global clustering on the
undirected network. The local clustering coefficient
of firm $i$ is
\[
C_i=\frac{2t_i}{k_i(k_i-1)},
\]
where $t_i$ is the number of links between the neighbours
of firm $i$, and $k_i$ is its degree in the undirected
network. We set $C_i=0$ for firms with fewer than two
neighbours. Average local clustering is the mean of
$C_i$ across firms, whereas global clustering measures
the fraction of connected triples that form triangles:
\[
C_{\mathrm{global}}=
\frac{\sum_i k_i(k_i-1)C_i}
{\sum_i k_i(k_i-1)}.
\]

Following \textcite{bacilieri2026firm}, we treat degree
distributions as regularly varying (``power-law'')
distributions, i.e., the share of firms with degree
$X$ greater than $k$ follows
\[
\Pr(X\geq k)=\psi(k)\,k^{-\gamma},
\]
where $\psi(k)$ is a slowly varying function and
$\gamma$ is the tail exponent of the complementary
cumulative distribution function (CCDF).
Following \textcite{bacilieri2026firm}, we classify a distribution regularly varying if $\xi=1/\gamma>1/4$.

We estimate the power-law tail exponents and the lower
cutoffs $k_{\min}$ using the method of
\textcite{clauset2009power}, as implemented in the
\texttt{igraph} package in R (\texttt{fit\_power\_law},
with \texttt{implementation = "plfit"}).
The procedure estimates the lower cutoff and fits
the power-law exponent to the observations in the tail.
We report the exponent in the CCDF convention,
$\gamma=\alpha-1$, where $\alpha$ denotes the fitted
power-law probability-distribution exponent.
The supplementary material to
\textcite{bacilieri2026firm} discusses the
estimation of tail exponents for production networks
in detail.

\subsection{Location and distance} \label{sec:distance_distribution}

\begin{figure}[htbp]
    \centering
    \includegraphics[width=\textwidth,
    trim=12mm 0 0 0,
    clip]{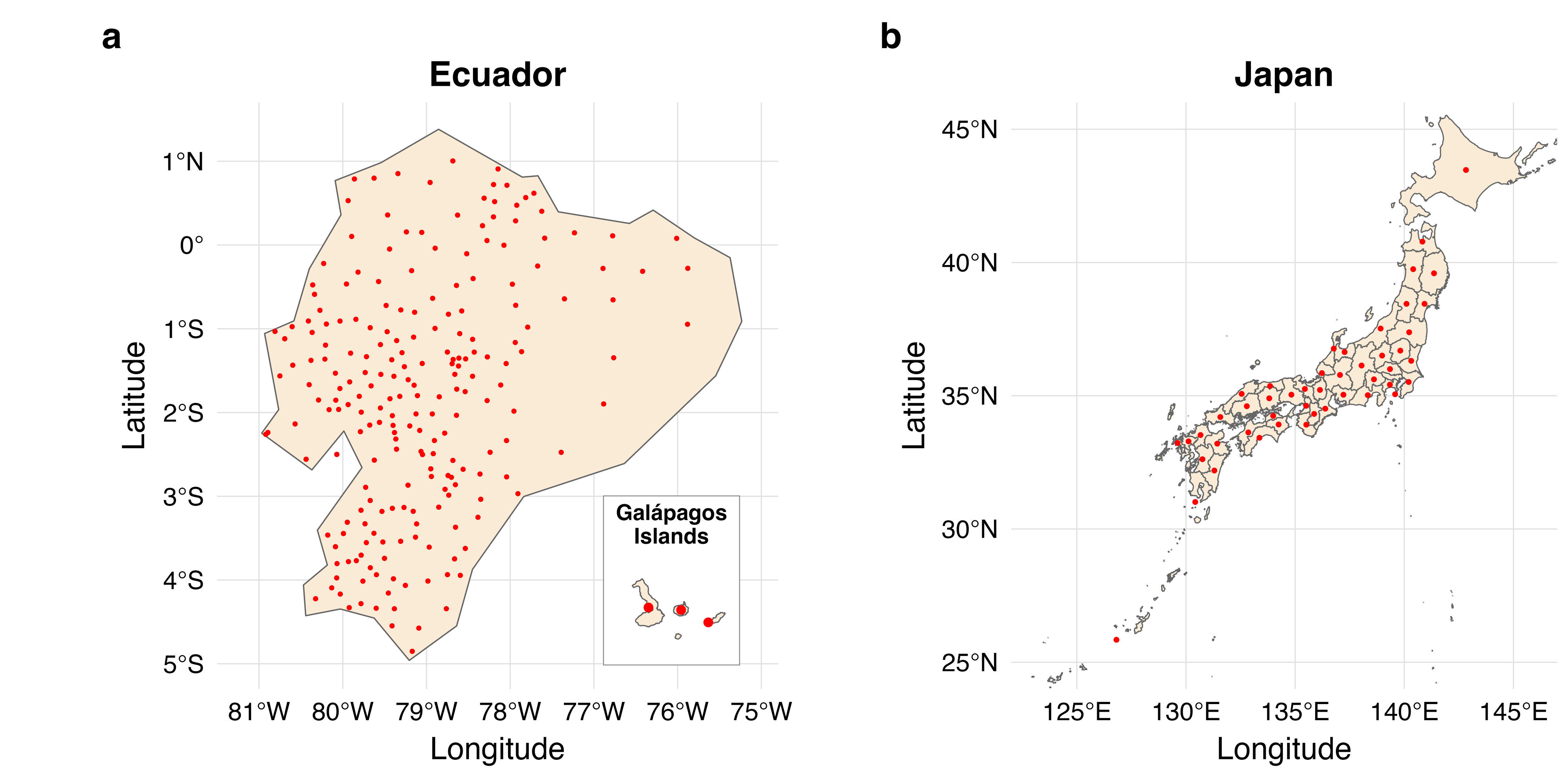}
    \caption{Canton centroids for Ecuador (a) and prefecture centroids for Japan (b). Red points indicate the geographic locations assigned to firms, based on the centroids of their respective administrative units. Firms within the same unit share identical coordinates.}
    \label{fig:ec_loc_canton}
\end{figure}

Location is recorded at different levels of precision in the two datasets.
TSR records headquarter coordinates, whereas for Ecuador the most granular
information is the canton. To treat both countries in the same way, reduce noise from inconsistent geocoding and keep computational complexity low, we place every firm at the centroid of its administrative region: the canton in Ecuador (221 regions) and the
prefecture in Japan (47 regions). We compute the distances between firms as haversine distances between these centroids.
Figure~\ref{fig:ec_loc_canton} shows the centroids of the administrative units for Ecuador and Japan.

\subsection{Scaling of continuous features} \label{sec:feature_scaling}

Firm sales and geographic distances differ substantially across countries due to differences in economic scale, currency, industrial structure, geography and data sources. For example, median firm sales are JPY 92.9 million in Japan and USD 22,950 in Ecuador. A model trained on raw values may therefore learn country-specific thresholds that do not generalise to another economy.

To mitigate these differences, we transform continuous features using their empirical cumulative distribution functions (ECDFs), mapping each observation to its relative position within the corresponding network:
\[
\tilde{x}=\hat{F}_n(x)=\frac{1}{n}\sum_{k=1}^{n}\mathbf{1}\{x_k\leq x\}.
\]
Here, the ECDF is estimated separately for each network, over firms for sales and over all candidate firm pairs for geographic distance. Thus, a transformed value of 0.9 represents the 90th percentile of the corresponding distribution, regardless of whether the network is used for training or inference. This preserves the ordering of observations while reducing cross-country differences in feature scales and distributional shapes. Importantly, we perform ECDF transformations for the train and test distribution separately, such that no data on the target country is needed during training.

By using country-specific percentiles, the model learns how link formation depends on a firm's relative size and the relative distance between firms. This makes the features comparable across countries, but assumes that the relative positions have similar implications for firm relationships in different economies. Importantly, the transformation discards differences in absolute firm size. If the relationship between relative firm size and connectivity differs across countries, this could contribute to bias in the reconstruction.

\subsection{Sector} \label{sec:sector_features}

Japan and Ecuador use different industry classifications: Ecuadorian firms are classified under CIIU Rev.~4 and Japanese firms under JSIC. All sector codes are converted to ISIC Rev.~4 using official correspondence tables before training the model. 

ISIC Rev.~4 has four levels, including 21 sections (letters A to U), 88 divisions (2-digit), and 419 classes (4-digit). The sections range from agriculture and mining (A, B) through manufacturing, utilities and construction (C to F) to services (G to U).

\paragraph{Sector coverage}

Differences in sector coverage between the training and target networks can create problems during inference. If a sector is absent from the training network but present in the target economy, links involving firms in that sector may be assigned to a pooled category containing economically unrelated sectors, which can harm prediction accuracy of these observations. We therefore study the sector overlap between the two countries.

Table~\ref{tab:sector_counts} reports the number of distinct sectors represented in the Ecuadorian and Japanese networks. At the 2-digit ISIC level, all three networks cover most of the 88 possible sectors, with 88 in the full Ecuadorian network, 86 in the truncated Ecuadorian network and 84 in Japan. Differences are larger at the 4-digit level, where Ecuador covers 397 of the 419 possible sectors, compared with 380 in the truncated network and 343 in Japan. Thus, although the networks differ considerably in size and coverage, most sectors are represented in both countries, particularly at the 2-digit level.

\begin{table}[htbp]
\centering
\caption{Number of distinct ISIC Rev.~4 codes at the 2-digit and 4-digit levels in each network.}
\label{tab:sector_counts}

\begin{threeparttable}
\small
\setlength{\tabcolsep}{12pt}
\renewcommand{\arraystretch}{1.2}

\begin{tabular}{lcc}
\toprule
Network & 2-digit & 4-digit \\
\midrule
ECU VAT   & 88 & 397 \\
ECU trunc & 86 & 380 \\
JPN TSR   & 84 & 343 \\
\bottomrule
\end{tabular}

\begin{tablenotes}[flushleft]
\footnotesize
\item \textit{Notes:} ISIC Rev.~4 contains 88 divisions
(2-digit) and 419 classes (4-digit).
\end{tablenotes}

\end{threeparttable}
\end{table}

\paragraph{Sector-pair overlap}

However, the presence of the same sectors does not necessarily mean that they trade with one another in the same way. Table~\ref{tab:exclusive_sector_pairs} compares the directed supplier--buyer sector pairs observed in the Japanese and truncated Ecuadorian networks. At the 2-digit level, 4,179 sector pairs are shared between the two networks, while 1,534 are observed only in Japan and 530 only in Ecuador. Despite these differences, country-exclusive sector pairs account for only 2.0\% of Japanese links and 2.3\% of Ecuadorian links. At the more detailed 4-digit level, the overlap is substantially smaller: 14,126 sector pairs are shared, while 40,575 occur only in Japan and 9,215 only in Ecuador. Links belonging to country-exclusive sector pairs account for 29.0\% of Japanese links and 19.7\% of Ecuadorian links.

\begin{table}[htbp]
\centering
\begin{threeparttable}
\caption{Overlap of sector pairs in the truncated Ecuadorian (ECU trunc) and
Japanese (JPN) production networks.}
\label{tab:exclusive_sector_pairs}

\small
\setlength{\tabcolsep}{7pt}
\renewcommand{\arraystretch}{1.15}

\begin{tabular}{lrrrrrr}
\toprule
&
\multicolumn{4}{c}{Number of sector pairs} &
\multicolumn{2}{c}{Links in exclusive sector pairs} \\
\cmidrule(lr){2-5}
\cmidrule(lr){6-7}
Level &
Shared &
Neither &
JPN only &
ECU only &
JPN &
ECU \\
\midrule
2-digit &
4,179 &
1,501 &
1,534 &
530 &
97,329 (2.0\%) &
4,579 (2.3\%) \\
4-digit &
14,126 &
111,645 &
40,575 &
9,215 &
1,383,069 (29.0\%) &
39,230 (19.7\%) \\
\bottomrule
\end{tabular}

\vspace{0.3em}

\begin{tablenotes}[flushleft]
\footnotesize
\item \textit{Notes:}
Sector pairs are directed combinations of supplier and buyer sectors.
``Shared'' denotes sector pairs with at least one link in both networks and
``Neither'' pairs with no link in either. ``JPN only'' and ``ECU only'' denote
pairs with links in only one network. The last two columns give the number of
links in country-exclusive sector pairs and, in parentheses, their share of all
links in that network. The JPN and ECU trunc networks contain 4,775,985 and
199,462 links.
\end{tablenotes}

\end{threeparttable}
\end{table}

These results show that the two networks have broadly similar sector coverage, but that the overlap in observed supplier--buyer sector pairs decreases considerably at finer levels of sector classification. This presents an additional challenge for cross-country reconstruction, particularly when using more detailed sector information.

\paragraph{Sector shifts and reweighting}
\label{sec:sector_shifts}

\begin{figure}[htbp]
    \centering
    \includegraphics[width=\textwidth]{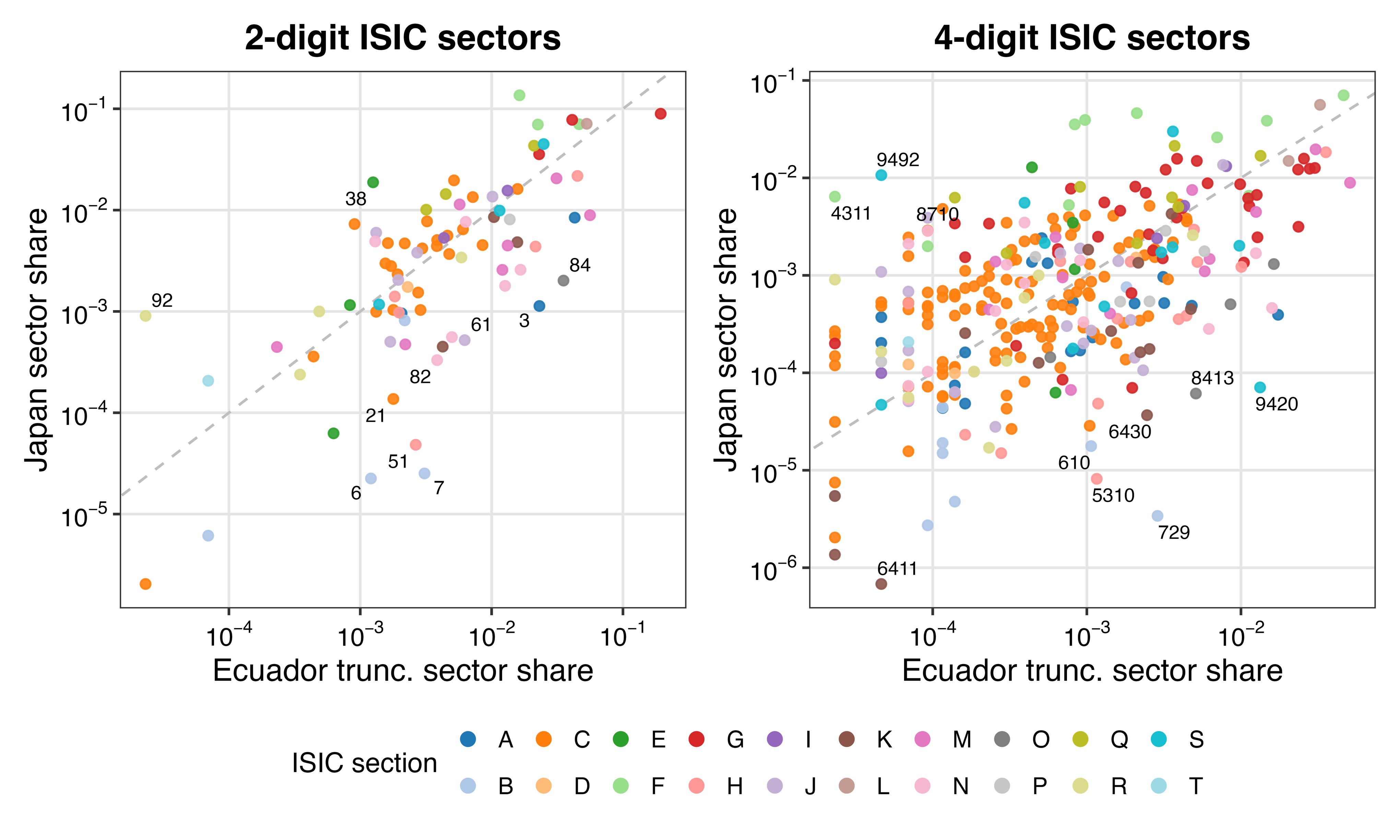}
    \caption{Distribution of firms across sectors in truncated Ecuador (Ecuador trunc.) and Japan, at the 2- and 4-digit ISIC levels. Each point represents a sector, coloured by its corresponding ISIC section. The dashed lines indicate equal sector shares in the two networks. Sector shares differ substantially between countries, with particularly pronounced discrepancies at the more disaggregated 4-digit level.}
    \label{fig:counts_sec_ecu_jpn}
\end{figure}

Beyond differences in sector coverage, the distribution of firms across sectors also differs between countries. Figure~\ref{fig:counts_sec_ecu_jpn} compares the sector composition of the Japanese and truncated Ecuadorian networks at the 2- and 4-digit ISIC levels, where the sector distribution is normalised for each country. While sector shares are positively associated across countries, substantial differences in the distributions remain, particularly at the more disaggregated 4-digit level.

Differences between countries' sector-to-sector distributions can be distinguished by considering the number of potential supplier--buyer links between two sectors and the probability that any given pair of firms is connected. Changes in the former reflect differences in the distribution of firms across sectors, whereas changes in the latter reflect differences in sector-to-sector link-formation probabilities.

In machine learning, these differences relate to the distinction between covariate shift, where the distribution of input features changes while their relationship with the outcome remains stable, and concept shift, where this relationship itself changes \parencite{quionero2009dataset,moreno2012unifying}. Under covariate shift, a model can generalise to a different distribution, provided that the underlying link-formation probabilities remain unchanged \parencite{sugiyama2007covariate}. In practice, however, sector pairs that are relatively uncommon in the training economy may be insufficiently represented in the learned model, with their scores effectively pooled together with those of other sector pairs. Differences in link-formation probabilities present another challenge, as the relationships learned from the training data may no longer accurately describe those in the target economy.

One approach to addressing differences in sector composition is to weight training observations according to the relative number of potential links in each sector pair in the training and test networks. This draws on importance weighting under covariate shift \parencite{shimodaira2000improving,sugiyama2007covariate}. By giving greater weight to sector pairs that are more prevalent in the target economy, reweighting may encourage the model to distinguish relationships that would otherwise receive less attention during training, while reducing the weight of less prevalent sector pairs.

However, this does not necessarily improve reconstruction. Reweighting cannot compensate for differences in sector coverage, such as sector pairs absent from the training network (see above), or account for changes in the underlying link-formation probabilities. Moreover, when sector pairs are not fully distinguished by the model, their predictions may reflect a combination of relationships learned from different sectors. Such pooling can, in some cases, produce predictions closer to the target-country probabilities than those learned for individual sector pairs. Reweighting may therefore worsen reconstruction if it encourages the model to fit sector-specific relationships to the source country that differ substantially from those observed in the target country.

Assessing whether reweighting is beneficial would require more detailed information on sector-to-sector link densities in each country. Such information is typically derived from production network data itself, which are not widely available. We therefore do not pursue sector reweighting strategies.

\paragraph{Sector features in the framework.}

We consider sector information at different levels of granularity to assess how this affects reconstruction performance. Section~\ref{sec:sector_granularity} compares models with sectors encoded at different levels. Based on these findings, our main model uses 4-digit sector codes. Supplier and buyer sectors enter as categorical features, and we also include a \texttt{sector\_match} feature that equals one when the supplier and buyer have the same 4-digit code.

\clearpage

\section{Reconstruction methodology} \label{sec:methods}

For each ordered pair of firms $(i,j)$ we predict whether firm $i$ supplies
firm $j$. A classifier $f$ maps the supplier, buyer and pair features
(Section~\ref{sec:raw_data_preprocessing}, Table~\ref{tab:feature_overview}) to a
real-valued score,
\[
\ell_{ij}=f(x_i,x_j,x_{ij}),
\]
which is the log-odds of a link from $i$ to $j$ under the loss function here (see Section~\ref{sec:lightgbm_model}). Our binary classifier is
a gradient-boosted decision tree ensemble implemented in LightGBM (Section~\ref{sec:lightgbm_model}). As benchmarks we
estimate a gravity-type logistic regression (GravDist) and a logistic
regression with sector-pair fixed effects (LogReg FE;
Section~\ref{sec:benchmark_models}). Section~\ref{sec:subsampling_ratio}
describes how non-links are subsampled during training and how this affects
the scores. Section~\ref{sec:network_realisation} describes how the scores are
turned into a binary network.

\subsection{LightGBM model} \label{sec:lightgbm_model}

LightGBM fits an additive ensemble of gradient-boosted regression trees
\parencite{friedman2001greedy}. Each tree partitions the feature space by binary
rules of the form $x_k\le t$ and assigns a constant value to each leaf. Unlike
implementations that grow trees level by level, LightGBM grows them leaf-wise,
each time splitting the leaf with the largest loss reduction \parencite{ke2017lightgbm}.

\paragraph{Objective.}
We show that minimising the expected logistic loss corresponds to estimating the conditional log-odds of link formation under the specified training distribution.
Let $\mathcal{D}$ be the training sample of ordered firm pairs $(i,j)$: all
observed links plus the subsampled non-links
(Section~\ref{sec:subsampling_ratio}). Let $y_{ij}\in\{0,1\}$ indicate whether
firm $i$ supplies firm $j$ and let \(p_{ij,\text{train}}=\mathbb{P}_\text{train}(y_{ij}=1\mid X_{ij})\) denote the true conditional probability of a link between firms \(i\) and \(j\) in the training data, where $X_{ij}$ denotes the set of features for that pair. In addition, let $\ell_{ij}\in\mathbb{R}$ be the raw LightGBM score of
pair $(i,j)$. For binary classification, LightGBM
minimises
\[
\mathcal{L}=\sum_{(i,j)\in\mathcal{D}}L(y_{ij},\ell_{ij})+\sum_{m=1}^{M}\Omega(f_m),
\]
where $L$ is the logistic loss that is defined below and the second term is the regularisation, with $M$ representing the number of trees, $f_m$
being the $m$-th tree and $\Omega(f_m)$ the complexity penalty:
\[
\Omega(f_m)=\varphi\,Q_m+\tfrac12\lambda\sum_{q=1}^{Q_m}w_{m,q}^{2},
\]
where $Q_m$ is the number of leaves of tree $m$, indexed by $q$, and $w_{m,q}$
is the value of leaf $q$. $\varphi\ge0$ is a cost per leaf and $\lambda\ge0$ an L2 penalty on leaf values. LightGBM has no cost per leaf. Instead, it rejects splits whose gain is below \texttt{min\_gain\_to\_split}, which we keep at its default of 0, so $\varphi=0$. We set $\lambda=1$ (\texttt{lambda\_l2}; the default is 0).

The logistic loss $L_{ij}$ is the negative Bernoulli log-likelihood,
\begin{equation} \label{eq:loss}
L(y_{ij},\ell_{ij})=-y_{ij}\log\hat p_{ij}-(1-y_{ij})\log(1-\hat p_{ij})
=\log\!\left(1+e^{\ell_{ij}}\right)-y_{ij}\ell_{ij},
\end{equation}
where \(\hat p_{ij}\) is the model-implied link probability under the subsampled training distribution, obtained by applying the logistic function \(\sigma\) to the raw score:
\[
\hat p_{ij}=\sigma(\ell_{ij})\equiv\frac{1}{1+\exp(-\ell_{ij})}.
\]
This can be shown as follows. Taking conditional expectations on both sides of Eq.~\eqref{eq:loss} and using the definition of the true conditional probability, the expected binary loss for a given feature vector is
\[
\mathbb{E}[L_{ij}\mid X_{ij}]
=-p_{ij,\text{train}}\log\hat p_{ij}
-(1-p_{ij,\text{train}})\log(1-\hat p_{ij}).
\]
To derive the population optimum of the logistic loss, we temporarily disregard regularisation and assume that predictions can be chosen independently for each feature vector. Under these assumptions and because \(L\) is a negative Bernoulli log-likelihood, minimising the expected loss $L$ amounts to minimising the conditional expected loss for each feature vector separately. Differentiating the expected loss with respect to the raw score $\ell_{ij}$ and setting the derivative equal to zero gives
\[
\frac{\partial\mathbb{E}[L_{ij}\mid X_{ij}]}
{\partial\ell_{ij}}
=\hat p_{ij}-p_{ij,\text{train}}=0,
\]
which implies \(\hat p_{ij}=p_{ij,\text{train}}\). Since the logistic function is invertible, the optimal raw score equals
\[
\boxed{
\ell_{ij,\text{opt}}
=\log\left(\frac{p_{ij,\text{train}}}{1-p_{ij,\text{train}}}\right).
}
\]
Thus, minimising the expected logistic loss corresponds to estimating the conditional log-odds of link formation under the subsampled training distribution. The raw LightGBM score \(\ell_{ij}\) can therefore be interpreted as an estimate of these log-odds, subject to model approximation and regularisation. Because non-links are subsampled during training, these scores do not directly represent the log-odds of link formation in the full network. We account for this difference during the network sampling step (Section~\ref{sec:network_realisation}).

\paragraph{Categorical features.}
Supplier and buyer sector enter as categorical features, while \texttt{sector\_match} is binary. For a categorical feature with $n_c$ levels, LightGBM avoids searching all $2^{n_c-1}-1$ possible binary partitions. Instead, it orders categories by the ratio of the accumulated first- and second-order derivatives of the logistic loss (Eq.~\eqref{eq:loss}) and evaluates the $n_c-1$ possible splits along this ordering \parencite{fisher1958grouping,lightgbm_docs_features}. In addition, LightGBM's default settings allow categories with few observations to be grouped together during split construction (\texttt{min\_data\_per\_group} = 100). To reduce computational costs, LightGBM also limits the categorical split search to at most 32 candidate group sizes from each end of the ordered categories (\texttt{max\_cat\_threshold} = 32), rather than evaluating all possible divisions. We retain both parameters at their default values, see \textcite{lightgbm_docs_parameters} for the related documentation.

\paragraph{Hyperparameter tuning.} \label{sec:lgbm_hyperparams}
An ensemble that is too large or too weakly regularised fits noise in the
training network. We tuned the three settings that control complexity most
directly: the number of leaves per tree, the number of trees and the minimum
number of training rows per leaf. As a starting point, we take the settings from \textcite{mungo2023reconstructing}. Our grid covered
$\texttt{num\_leaves}\in\{150,250,400\}$,
$\texttt{num\_iterations}\in\{400,500\}$ and
$\texttt{min\_data\_in\_leaf}\in\{500,1000,1500,5000\}$. For computational
reasons we ran 18 of the 24 combinations, each three times, training on ECU1
and evaluating on ECU2 (Section~\ref{sec:ecu_split}). We compared runs on the precision of links in the reconstructed networks and their Kolmogorov--Smirnov (KS) distances on the CCDFs of the in- and out-degree distributions, where the KS distance is the largest absolute difference between two distributions, i.e., 
\[
D_{\mathrm{KS}}(P,Q)
=
\max_{k\geq0} |F_P(k)-F_Q(k)|,
\]
where $F_P$ and $F_Q$ are the cumulative distribution functions of the (discrete) observed and reconstructed distributions, respectively.
Specifically, since all three values (i.e., precision, KS in-degree and KS out-degree) are between 0 and 1, and of similar magnitudes, we compared runs by considering the sum of (1-precision) and the KS statistics.
Differences between the LightGBM settings were minor. Table~\ref{tab:lgbm_hyperparams} lists the
values we use across all our experiments. 
We fix the L2 penalty at $\lambda=1$ and the minimum Hessian sum per leaf at $0.01$. The latter hyperparameter has a LightGBM default of $0.001$ and requires that the sum of the second derivatives of the logistic loss (Eq.~\eqref{eq:loss}) across observations in each leaf exceeds the chosen minimum threshold. Increasing this threshold helps to reduce overfitting. Preliminary runs showed little sensitivity to the other hyperparameters, which we keep at their defaults in LightGBM 4.6.0, including a learning rate of $\eta=0.1$ \parencite{lightgbm_docs_parameters}.

Finally, we fix the minimum leaf size at $\mu=1500$. LightGBM rejects any split
that would leave a child with fewer than $\mu$ training rows, regardless of the gain,
so a combination of feature values supported by fewer than 1,500 training pairs
cannot get its own leaf. This limits overfitting to rare combinations that are
specific to the training country, at the expense of the quality of the training-sample fit. The settings were tuned
on the within-country experiment only and are used unchanged in all other
experiments.

\begin{table}[htbp]
\centering
\setlength{\tabcolsep}{9pt}
\renewcommand{\arraystretch}{1.15}
\caption{LightGBM hyperparameter settings that we use for all experiments. Settings not presented here are kept at their LightGBM defaults, see \textcite{lightgbm_docs_parameters}.}
\label{tab:lgbm_hyperparams}
\begin{tabular}{lll}
\toprule
LightGBM setting & Description & Value \\
\midrule
\texttt{num\_iterations} & Number of boosting rounds, $M$ & 400 \\
\texttt{num\_leaves} & Maximum number of leaves per tree & 250 \\
\texttt{min\_data\_in\_leaf} & Minimum training rows per leaf, $\mu$ & 1500 \\
\texttt{min\_sum\_hessian\_in\_leaf} & Minimum sum of Hessians per leaf & 0.01 \\
\texttt{lambda\_l2} & L2 penalty, $\lambda$ & 1.0 \\
\texttt{learning\_rate} & Learning rate, $\eta$ (default) & 0.1 \\
\bottomrule
\end{tabular}
\end{table}

\subsection{Benchmark models}
\label{sec:benchmark_models}

We compare LightGBM with two logistic-regression benchmarks, GravDist and LogReg FE, trained on the same underlying subsampled training data. Both models are estimated with L2 regularisation to reduce overfitting and stabilise coefficient estimates. The benchmark models differ from LightGBM in terms of their explanatory variables and functional forms, but follow the same network reconstruction and evaluation procedures as LightGBM (Section~\ref{sec:network_realisation}).

\paragraph{GravDist.}
Gravity models predict that interactions between two economic units increase with their size and decrease with the geographic distance between them \parencite{tinbergen1962shaping}. In the trade literature, the expected flow is modelled as
\[
w_{ij}=e^{\beta_0}\,\frac{S_i^{\beta_1}S_j^{\beta_2}}{d_{ij}^{\beta_3}},
\qquad\text{i.e.}\qquad
\log w_{ij}=\beta_0+\beta_1\log S_i+\beta_2\log S_j-\beta_3\log d_{ij},
\]
where $S_i$ and $S_j$ are the economic sizes of firms $i$ and $j$, and $d_{ij}$ is the distance between them. We adapt this framework to binary link prediction by following \textcite{mungo2023reconstructing} and specifying
\[
\Pr(y_{ij}=1)=\sigma\!\left(\beta_0+\beta_1\log(\tilde s_i+1)
+\beta_2\log(\tilde s_j+1)-\beta_3\log(\tilde d_{ij}+1)\right),
\]
where $\tilde s_i$, $\tilde s_j$ and $\tilde d_{ij}$ are the ECDF-transformed sales and geographic distance (Section~\ref{sec:feature_scaling}). Before estimation, we standardise each log-transformed feature to have zero mean and unit variance, using statistics calculated exclusively from the training data. We then estimate the coefficients using L2-regularised logistic regression, implemented in scikit-learn with a maximum of 1,000 iterations. The coefficients are estimated without sign restrictions, allowing the data to determine the direction and magnitude of each relationship.

\paragraph{LogReg FE.}
As a second benchmark, we estimate a logistic regression using numerical firm and pair characteristics and with fixed effects for each ordered pair of 2-digit ISIC sectors (LogReg FE):
\[
\Pr(y_{ij}=1)=\sigma\!\left(\beta_0+x_{ij}'\boldsymbol\beta
+\theta_{\mathrm{sec}(i),\mathrm{sec}(j)}\right),
\]
where $x_{ij}$ contains the standardised numerical supplier, buyer and pair characteristics, and $\mathrm{sec}(i)$ denotes the 2-digit sector of firm $i$. Categorical sector variables are excluded from $x_{ij}$, with sector information included by the pair fixed effects.

We estimate the numerical coefficients and sector-pair effects using L2-regularised logistic regression, minimising the penalised negative log-likelihood with an unpenalised intercept. Regularisation shrinks coefficient estimates towards zero and prevents divergence for sector pairs containing only non-links in the training sample. All sector pairs observed during training receive a (penalised) coefficient. Sector pairs absent from training instead receive a zero fixed-effect contribution at prediction time. We use 2-digit rather than 4-digit sector pairs to limit model dimensionality and reduce sparsity.

\subsection{Negative sampling and subsampling ratio} \label{sec:subsampling_ratio}

Production networks are extremely sparse. The Ecuadorian network has 3,372,929
directed links among $86{,}345\times86{,}344\approx7.46\times10^{9}$ ordered firm
pairs, i.e., a link density of about $4.5\times10^{-4}$, or roughly $2.2\times10^{3}$ non-links per link. Training on all pairs is computationally infeasible, and a classifier
trained on all pairs can reach a low loss by predicting that there are no links.

Following common practice in link prediction for supply networks
\parencite{brintrup2018predicting,mungo2024reconstructing}, we subsample the negatives in the
\textit{train} data. We keep all $R$ observed links and draw $\kappa R$ non-links
uniformly at random from all unlinked ordered pairs, where $\kappa$ is the
subsampling ratio. All main results use $\kappa=50$ for the train data (see Section~\ref{sec:ssr_sensitivity}). Since all observed links are retained while non-links are subsampled, the conditional link probabilities under the training distribution, \(p_{ij,\mathrm{train}}\), differ from those in the full network. We account for this difference when recalibrating the predicted log-odds during network reconstruction (Section \ref{sec:network_realisation}).

We tested several alternatives to uniform negative subsampling. Weighting positive links in the LightGBM loss produced worse reconstructions than subsampling negatives, while oversampling positives increased the training set beyond available memory. Implementing hard-negative mining was computationally costly and improved in-sample fit but led to overfitting out of sample. Finally, restricting negative samples to firm pairs belonging to the same ISIC section did not improve sector representation.

Importantly, we subsample negatives only in the training data, not in the test data. In practical applications, the test labels are unknown, so the test set cannot be subsampled. Therefore, we score
every candidate pair in the test network. Subsampling the test set would also
bias evaluation, because removing negatives makes every predicted link more
likely to be correct \parencite{mungo2023reconstructing}.

\subsection{Sampling a binary network from predicted probabilities}
\label{sec:network_realisation}

Many questions of interest concern the reconstructed network itself: its degree
heterogeneity, reciprocity, community structure, and spatial or sectoral
assortativity. We therefore need to turn a vector of pairwise scores into a set
of edges in a realised network.

One approach is to keep the $K$ highest-scoring candidate pairs (``top-$K$'').
This is the standard way to evaluate link predictors, where the top-ranked pairs
are compared with held-out links
\parencite{libennowell2007link,lu2011link}. For its own objective, the
rule is optimal: if links form independently with probabilities $p_{ij}$, selecting
the pairs with the highest $p_{ij}$ maximises the expected share of predicted
links that are true
\parencite{garciaperez2020precision}.

Our objective is different. Rather than finding the edge set with the highest expected precision, we aim to reconstruct a network whose aggregate properties resemble those of the true network. Top-$K$ selection never includes pairs below the cutoff and tends to concentrate edges on large firms and common industries. As we show in Section~\ref{sec:temperature_experiment}, moving towards top-$K$ selection distorts precisely the properties we want to recover.

We therefore draw edges at random, with probabilities derived from the model scores. However, we cannot use the raw predicted probabilities directly for two reasons. First, subsampling negatives during training inflates the predicted probabilities. Second, differences in network density between the training and test networks mean that the predicted probabilities do not necessarily sum to the desired number of edges. We therefore need to adjust the probabilities before drawing the reconstructed network, which we do by rescaling the log-odds.

Our procedure has three steps. We choose a target number of edges, rescale the
scores so that the expected number of edges equals that target and then draw the
edges to form the network.

\paragraph{Step 1 -- Setting a target number of edges.} \label{sec:target_edge_count}
In the validation experiments, we set $E_{\mathrm{target}}$ to the number of links
in the true test network, $|\mathcal{E}_{\mathrm{test}}|$. Since the networks are
truncated, there is no reliable outside estimate of how many links
such networks are expected to contain. Using the true count isolates the model's ability to correctly
allocate links.

For estimating complete networks between a given set of firms, $E_{\mathrm{target}}$ can be derived from the
scaling relation between the number of firms and the number of links that
\textcite{bacilieri2026firm} estimate across fully observed production networks.
Given the number of firms in the target network, this relation gives the
expected number of links. A deviation of the estimated target number of links from the true value can also introduce bias to the resulting network properties, as shown in Section~\ref{sec:avg_degree_sensitivity}, although this effect appears when the relative error is high.

\paragraph{Step 2 -- Log-odds rescaling.} \label{sec:log_odds_rescaling}

Log-odds recalibration is well established. Platt scaling fits $\sigma(Af+B)$ to the output $f$ of a classifier, estimating $A$ and $B$ by maximum likelihood, that is, by a logistic regression of the observed labels on $f$ in a held-out calibration set \parencite{platt2000probabilistic}. It was introduced for support vector machines and has also been applied to boosted trees \parencite{niculescu2005predicting}. Its one-parameter variant, temperature scaling, is also widely used for neural networks \parencite{guo2017calibration}. In credit risk, predicted probabilities of default are recalibrated so that their mean on a new portfolio matches an expected default rate, without observing defaults in that portfolio \parencite{tasche2013art,tasche2025recalibrating}. In network reconstruction, the fitness model \parencite{caldarelli2002scalefree} in its simplest form gives the link probability as $p_{ij}=zx_ix_j/(1+zx_ix_j)$, where $x_i$ is a node-specific fitness, so that $\log z$ is a constant added to every log-odds. This constant can be set in several ways \parencite{garlaschelli2004fitness,cimini2015systemic,bhattathiripad2025reconstructing}.

We transform each predicted log-odds score $\ell_{ij}$ with a global shift $\delta$ and a temperature $\tau>0$:
\[
\ell^{*}_{ij}=\frac{\ell_{ij}}{\tau}+\delta,
\qquad
\hat p^{*}_{ij}(\delta,\tau)=\sigma\!\left(\ell^{*}_{ij}\right).
\]
This has the form of Platt scaling with $A=1/\tau$ and $B=\delta$. At $\tau=1$, it also has the form of the fitness model, with $z=e^{\delta}$ and $e^{\ell_{ij}}$ in place of the product $x_ix_j$.

\begin{figure}[htbp]
    \centering
    \includegraphics[width=\textwidth]{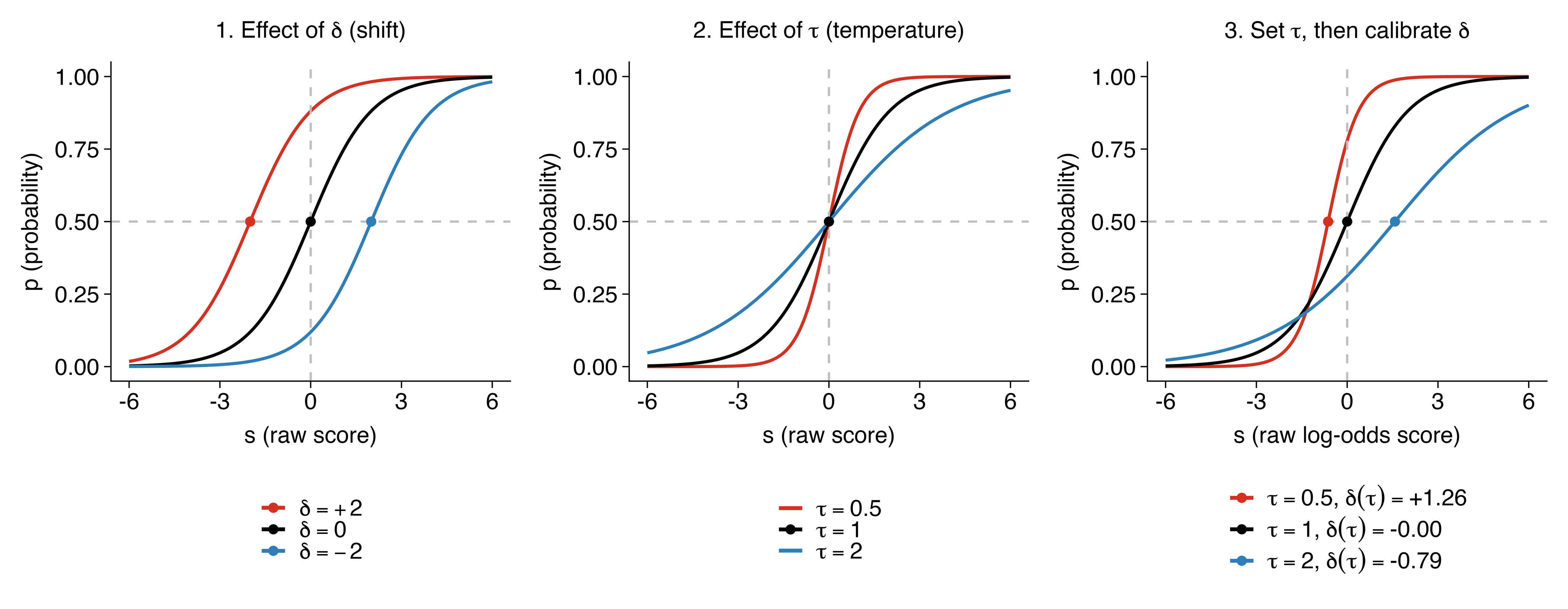}
    \caption{Illustration of the individual effects of the shift $\delta$ and the temperature $\tau$ on the logistic function $\sigma$, as well as the effect of $\tau$ and $\delta$ when $\delta(\tau)$ is calibrated such that the sum of probabilities equals a fixed value.}
    \label{fig:logodds}
\end{figure}

The shift $\delta$ moves all log-odds up or down together, while the temperature $\tau$ controls how strongly the probability mass concentrates on high-scoring pairs. At $\tau=1$, the transformation is a pure log-odds shift. Values of $\tau<1$ sharpen the distribution and move the draw towards top-$K$ selection, whereas $\tau>1$ flattens it and spreads edges more evenly over candidates. For each value of $\tau$, we calibrate $\delta$ such that the expected number of edges matches a target value $E_{\mathrm{target}}$:
\begin{equation} \label{eq:calibration}
    \sum_{(i,j)\in\mathcal{C}}
    \sigma\!\left(\frac{\ell_{ij}}{\tau}+\delta(\tau)\right)
    =E_{\mathrm{target}},
\end{equation}
where $\mathcal{C}$ is the set of candidate firm pairs. Calibrating $\delta$ separately for each $\tau$ ensures that changing the temperature does not change the expected edge count. Figure~\ref{fig:logodds} illustrates the effects of the two parameters, both separately and when $\delta$ is calibrated for different values of $\tau$ to match a fixed expected edge count.

The left-hand side of Eq.~\eqref{eq:calibration} is continuous and strictly increasing in $\delta$, so a unique solution exists for any $0<E_{\mathrm{target}}<|\mathcal{C}|$. Because $\delta$ enters a sum of logistic functions with heterogeneous scores $\ell_{ij}$, the equation has no general closed-form solution. We therefore solve it using bisection search, iteratively adjusting $\delta$ until the expected number of links matches the target. Moreover, evaluating Eq.~\eqref{eq:calibration} over all possible firm pairs would be computationally expensive, given the order of $N^2$ candidate pairs. Instead, we approximate the score distribution using a histogram with one million bins of the model's predicted log-odds scores. The histogram bin range contains scores in [-140, 140], with values outside this range clipped to the minimum and maximum. Finally, we set $\tau=1$ for all our main experiments. Therefore, we solve for $\delta$ such that
\[
\sum_{b=1}^{B} n_b\,\sigma\!\left(\ell_b+\delta\right)
\approx E_{\mathrm{target}},
\]
where $\ell_b$ is the representative log-odds score of histogram bin $b=1,\ldots,B$, $n_b$ is the number of firm pairs in that bin, and $B=10^6$ is the number of bins. We use bisection search to find the value of $\delta$ that satisfies this constraint.

We examine the empirical impact of other values of $\tau$ in Section~\ref{sec:temperature_experiment}.

\paragraph{Step 3 -- Sampling the network.} \label{sec:network_realisation_draws}
For each candidate pair we draw $A_{ij}\sim\mathrm{Bernoulli}(\hat p^{*}_{ij})$ independently and keep the edge if $A_{ij}=1$. The realised edge count $E=\sum A_{ij}$ has mean $E_{\mathrm{target}}$ and variance $\sum\hat p^{*}_{ij}(1-\hat p^{*}_{ij})<E_{\mathrm{target}}$. We also find that network statistics are stable across draws from the same scores, even though the individual edges differ, see Section~\ref{sec:realisations} for details.

\clearpage

\section{Additional results}
\label{sec:validation_results}

This section reports additional results that complement those reported in the main text.
Table~\ref{tab:experiments} lists an overview of the experiments. In the in-sample (IS)
experiments, the model is trained on and applied to the same network. Thus, this shows how well the pipeline reproduces a network without any shift in the underlying firms or distribution. The out-of-sample (OOS) experiment trains the model on one part of Ecuador (ECU1) and reconstructs another part (ECU2), see Section~\ref{sec:ecu_split} for details. This tests generalisation to a new set of firms within the same country. The cross-country (CC) experiments train on the network of one country and reconstruct the other. Unless stated otherwise, all reconstruction experiments use LightGBM with the settings documented in Section~\ref{sec:methods} and all statistics are computed on the LWCC.

\begin{table}[htbp]
\centering
\small
\setlength{\tabcolsep}{4pt}
\caption{Overview of experiments, datasets used and related results sections.}
\label{tab:experiments}
\begin{tabular}{lllll}
\toprule
Experiment & Abbr. & Train & Test & Section \\
\midrule
Truncated to full             & --- & ECU trunc & ECU       & \ref{sec:trunc_to_full} \\
Out-of-sample, within country & OOS & ECU1      & ECU2      & \ref{sec:oos_results}, \ref{sec:pfi} \\
Cross-country, Ecuador        & CC  & JPN       & ECU trunc & \ref{sec:benchmark_results}--\ref{sec:sector_results}, \ref{sec:pfi} \\
Cross-country, Japan          & CC  & ECU trunc & JPN       & \ref{sec:network_topology}--\ref{sec:sector_results} \\
In-sample, Ecuador            & IS  & ECU trunc & ECU trunc & \ref{sec:network_topology}--\ref{sec:distance_results}, \ref{sec:pfi} \\
In-sample, Japan              & IS  & JPN       & JPN       & \ref{sec:network_topology}--\ref{sec:distance_results} \\
National Japan              & ---  & ECU full  & JPN full  & \ref{sec:jpn_nationwide_res} \\
\bottomrule
\end{tabular}
\end{table}

\subsection{Reconstructing the full network from truncated data}
\label{sec:trunc_to_full}

\begin{figure}[htbp]
    \centering
    \includegraphics[width=\textwidth]{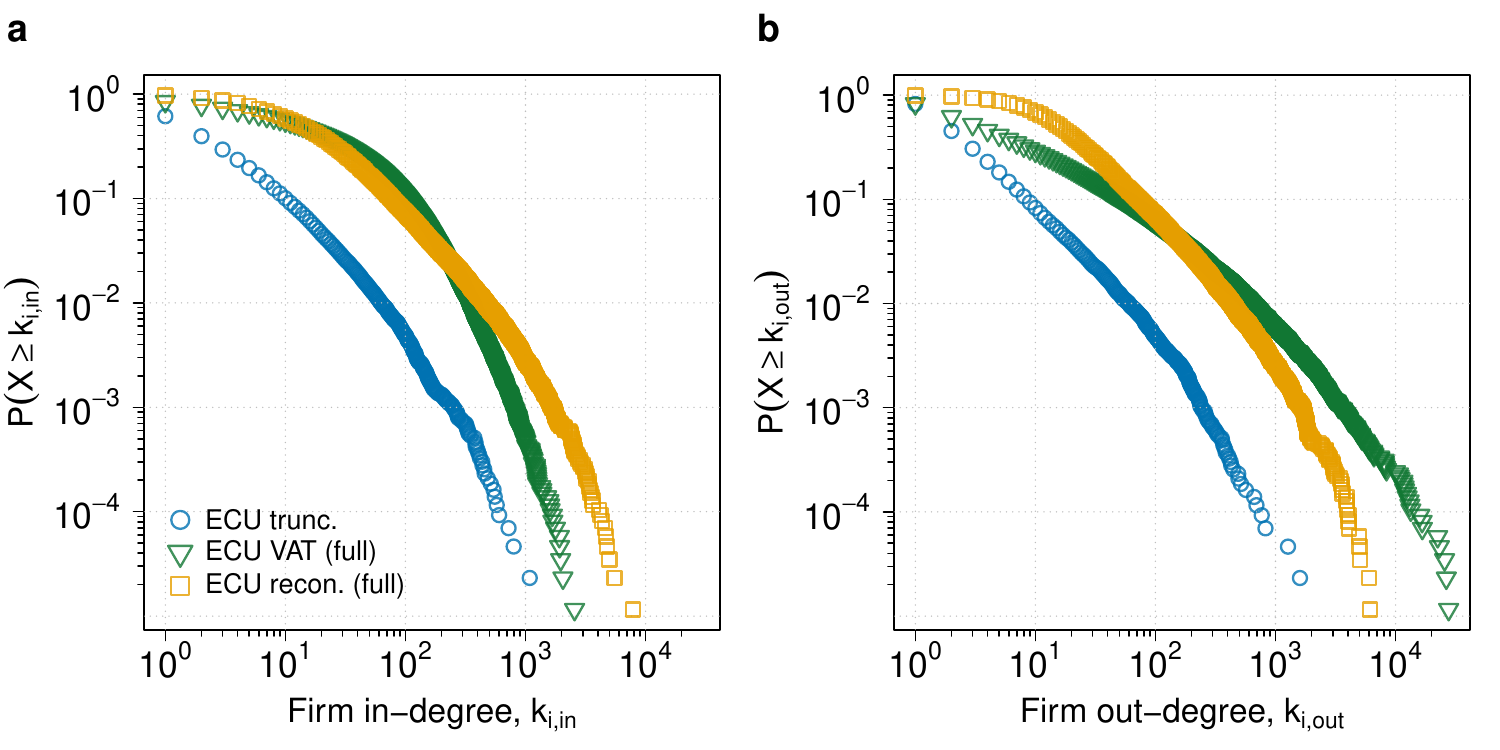}
    \caption{Degree CCDFs of the full Ecuadorian network (ECU), its reconstruction from a model trained on a truncated version of the Ecuadorian network (ECU trunc), and the true ECU trunc network used for training. The reconstruction retains the symmetry between in- and out-degree distributions that we observe in the truncated training network, rather than recovering the asymmetry of the full, target network.}
    \label{fig:ccdf_ecut_ecu_full}
\end{figure}

In this experiment, we train the model on ECU trunc and use it to reconstruct the full Ecuadorian network (ECU), with $E_{\mathrm{target}}$ set to the true number of links observed in Ecuador's empirical network. This allows us to test whether a model trained on incomplete and truncated network data, as is often available in practice, can recover the topology of a fully observed network.

Figure~\ref{fig:ccdf_ecut_ecu_full} shows that the model fails to recover the degree distributions of the full network. The reconstructed in- and out-degree distributions have similar shapes and reproduce the symmetry of the truncated training network. In the full network, however, the out-degree distribution has a much heavier tail than the in-degree distribution. The reconstruction therefore overestimates the number of highly connected buyers and underestimates the number of highly connected suppliers.

The results of this experiment have two implications for our cross-country reconstruction approach. First, the results illustrate the limitations of reconstructing a complete production network using only incomplete data from the same country. In particular, this helps establish what we can expect when attempting to reconstruct the full Japanese network using the partially observed TSR data alone. The result motivates our approach of training on a fully observed network from another country, which better allows us to recover structural properties that are missing from the truncated domestic data. Second, the experiment shows that it is important for us to account for differences in data coverage when evaluating cross-country reconstruction. This motivates our use of the truncated Ecuadorian network when validating the pipeline against the observed Japanese TSR network, so that the training and target networks have more comparable levels of coverage.

\subsection{Out-of-sample, within-country validation} \label{sec:oos_results}

\begin{figure}[htbp]
    \centering
    \includegraphics[width=\textwidth]{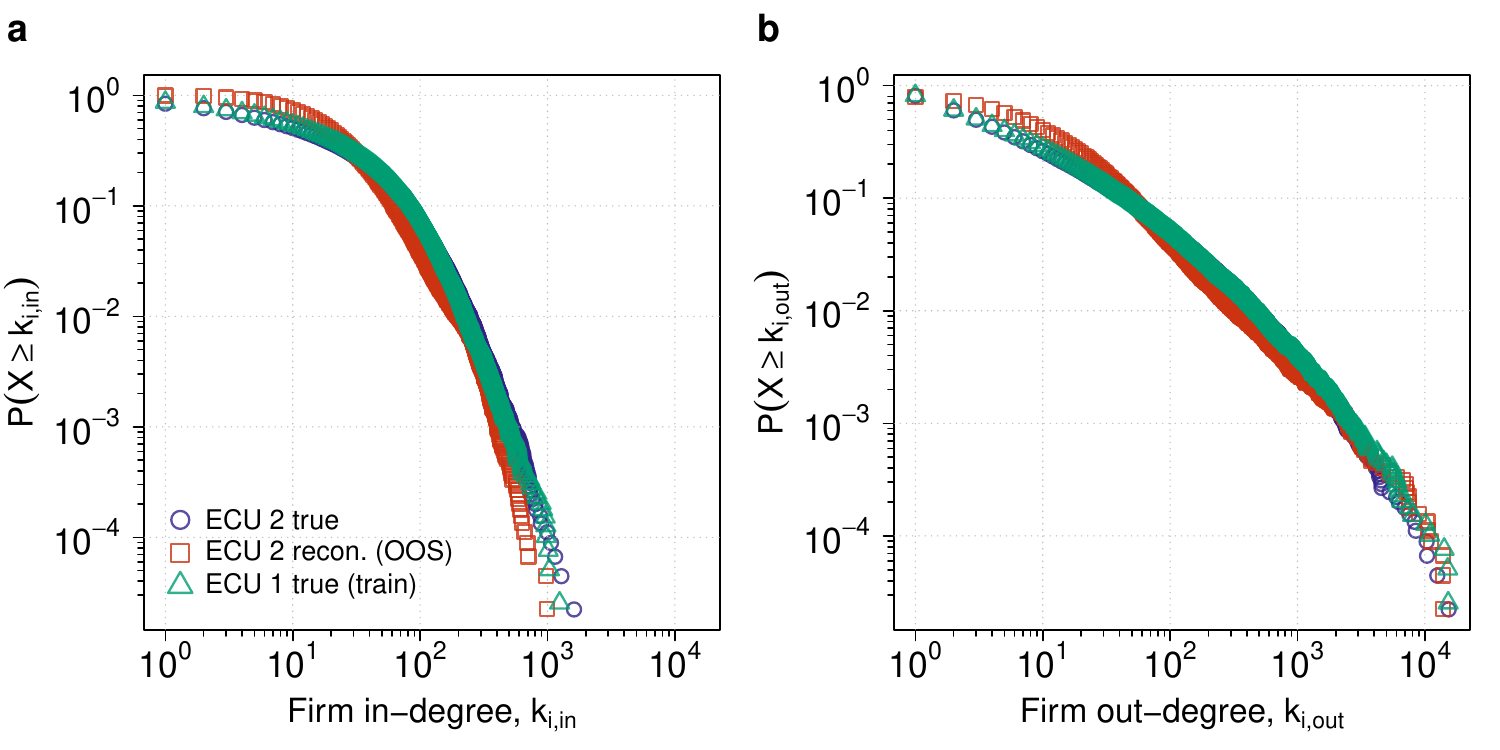}
    \caption{CCDFs of the degree distributions of the true and reconstructed ECU2 network, where the network is reconstructed from a model trained on ECU1, as well as the training data (ECU1). Both the in- and out-degree distributions are accurately recovered.}
    \label{fig:ccdf_ecu1_ecu2}
\end{figure}

Figure~\ref{fig:ccdf_ecu1_ecu2} and Table~\ref{tab:ecuador2_summary} show the
reconstruction results of ECU2 from a model trained on ECU1. The degree distributions and the largest in- and out-degree statistics show that the network recovers the characteristic asymmetry between the in- and out-degree distributions that has been found in real-world networks \parencite{bacilieri2026firm}. Reciprocity, clustering and the fraction of firms with zero in-degree are all underestimated, which is similar to what we find in the in-sample and cross-country experiments. The reason why we reproduce the fraction of zero out-degree better than the in-degree is because the model trains on firm sales, where zero sales typically corresponds to zero out-degree, but we do not include data on firm expenses, which is related to the in-degree of firms. Overall, these results demonstrate that the model can recover key structural properties of a production network when applied to previously unseen firms within the same economy, but it does not fully capture the higher-order network dependencies. 

\begin{table}[htbp]
\centering
\setlength{\tabcolsep}{9pt}
\renewcommand{\arraystretch}{1.15}
\caption{Statistics of the true and reconstructed ECU2 network, and of the
training network ECU1.}
\label{tab:ecuador2_summary}
\begin{tabular}{lrrr}
\toprule
& \multicolumn{2}{c}{ECU2} & ECU1 \\
\cmidrule(lr){2-3}
Network statistic & True & Reconstructed & True (training) \\
\midrule
Firms ($N$)                               & 44,981    & 44,813    & 39,256    \\
Directed links ($E$)                      & 1,312,003 & 1,318,711 & 1,228,902 \\
Mean degree ($E$/$N$)                     & 29.2      & 29.4      & 31.3      \\
Maximum in-degree                         & 1,614     & 995       & 1,245     \\
Maximum out-degree                        & 15,368    & 13,874    & 15,239    \\
Firms with in-degree 0 (\%)               & 16        & 0         & 13        \\
Firms with out-degree 0 (\%)              & 22        & 20        & 22        \\ \hline
Assortativity (undirected, $\times 100$)  & -12.2     & -4.8      & -13.3   \\
Reciprocity ($\times 100$)                & 4.7       & 1.0       & 4.7       \\
Average local clustering ($\times 100$)   & 23.2      & 13.7       & 25.3      \\
Global clustering ($\times 100$)          & 3.4       & 1.4       & 2.9       \\
\bottomrule
\end{tabular}
\end{table}

\subsection{Benchmark performance} \label{sec:benchmark_results}

\begin{figure}[htbp]
    \centering
    \includegraphics[width=\textwidth]{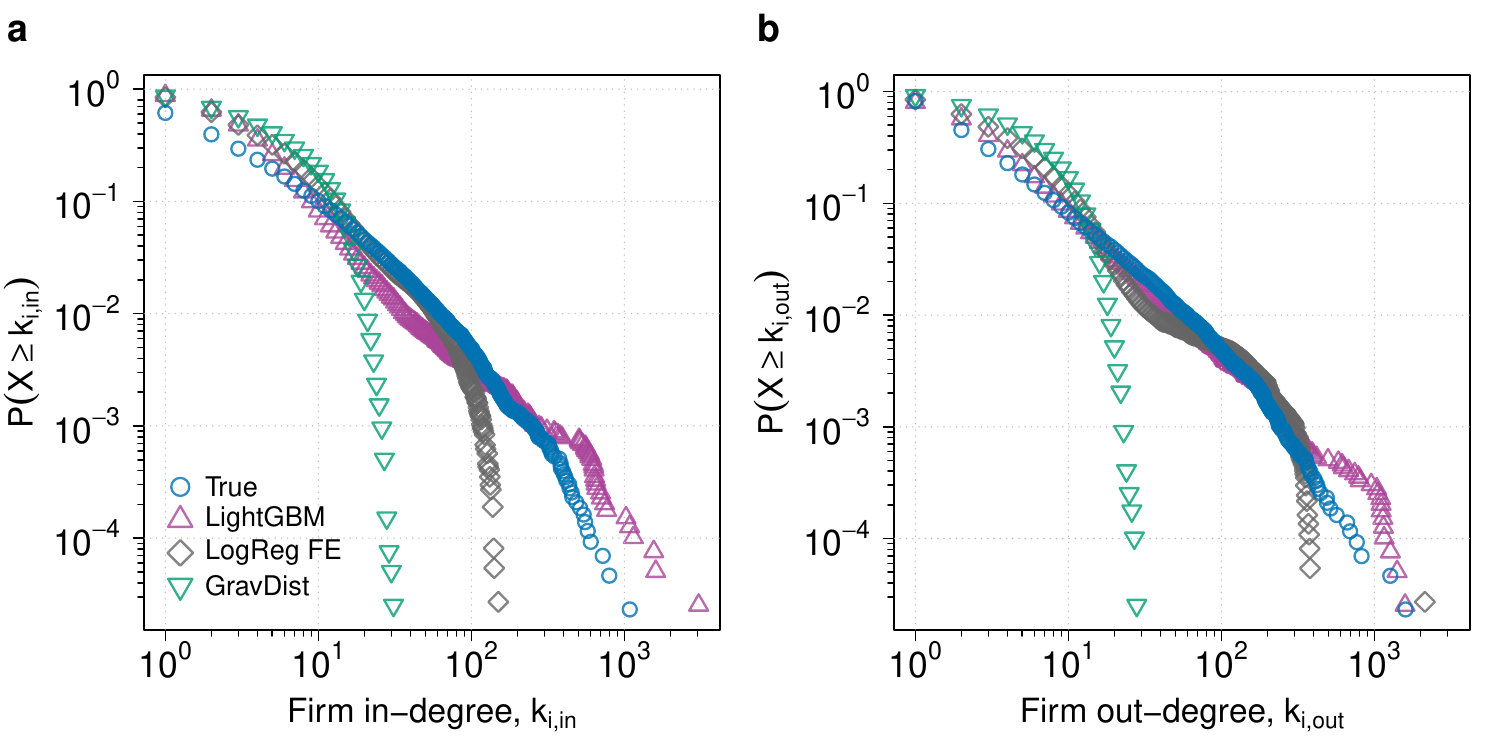}
    \caption{Degree CCDFs of the true network and its reconstructions using LightGBM, GravDist and LogReg FE for the cross-country experiment JPN $\rightarrow$ ECU trunc. LightGBM provides the closest reconstruction of the empirical degree distributions.}
    \label{sifig:ccdf_benchmarks}
\end{figure}

We compare the LightGBM performance with that of the benchmark models discussed in Section~\ref{sec:benchmark_models}. Here, we report the results for the cross-country experiment JPN $\rightarrow$ ECU trunc. Figure~\ref{sifig:ccdf_benchmarks} shows the degree distributions of the networks that have been reconstructed using the different models, Table~\ref{tab:benchmark_stats} the corresponding network statistics and Table~\ref{tab:link_prediction_performance_v1} the standard link-prediction metrics.

GravDist spreads links too uniformly among firms, with maximum in- and out-degrees of 31 and 28, respectively. Moreover, the reconstructed network exhibits almost no reciprocity or clustering and has almost no assortativity. LogReg FE performs better on both recovering the (asymmetry of the) degree distributions, clustering and reciprocity, although the tail of the in-degree distribution still deviates quite a bit and the assortativity is positive. LightGBM comes closest to the true maximum out-degree but overestimates the maximum in-degree. It is the only model that reproduces some local clustering (8.8\% against 10.3\%) and the negative assortativity of the true network, although it overstates the latter (-17.2 against -7.7). LogReg FE comes closest on global clustering (3.7\% against 2.8\%) and reciprocity (4.3 against 6.0).

\begin{table}[bp]
\centering
\setlength{\tabcolsep}{9pt}
\renewcommand{\arraystretch}{1.15}
\caption{Statistics of the true and reconstructed networks for LightGBM and the benchmark models. CC experiment for Ecuador (JPN to ECU trunc).}
\begin{threeparttable}
\begin{tabular}{lrrrr}
\toprule
Network statistic
& True & LightGBM & GravDist & LogReg FE \\

\midrule

Number of firms ($N$)
& 43,127 & 39,520 & 43,127 & 43,127 \\
Number of directed links ($E$)
& 199,462 & 199,176 & 199,338 & 199,353 \\
Mean degree (directed)
& 4.6 & 5.0 & 4.6 & 4.6 \\
Maximum in-degree
& 1,085 & 3,060 & 31 & 150 \\
Maximum out-degree
& 1,599 & 1,587 & 28 & 2,140 \\
Nodes zero in-degree (in \%)
& 39 & 12 (19) & 13 & 15 \\
Nodes zero out-degree (in \%)
& 18 & 20 (27) & 8 & 15 \\

\midrule

Assortativity (undirected, $\times 100$)
& -7.7 & -17.2 & 0.5 & 4.4 \\
Reciprocity ($\times 100$)
& 6.0 & 2.5 & 0.1 & 4.3 \\
Average local clustering ($\times 100$)
& 10.3 & 8.8 & 0.1 & 1.5 \\
Global clustering ($\times 100$)
& 2.8 & 0.7 & 0.1 & 3.7 \\

\bottomrule
\end{tabular}

\begin{tablenotes}[flushleft]
\footnotesize
\item \textit{Notes:} For LightGBM, the shares of firms with in- or out-degree
zero are given relative to the firms in the LWCC of the reconstructed network,
and in parentheses relative to the firms in the LWCC of the true network.
\end{tablenotes}
\end{threeparttable}
\label{tab:benchmark_stats}
\end{table}

LightGBM also achieves the highest AU-ROC, AU-PR (tied with GravDist) and precision. Its precision of 1.2\% is low in absolute terms, but approximately 110 times higher than random link selection, given the network density of $1.1\times10^{-4}$. These findings are consistent with previous work on supply-network link prediction, e.g., \textcite{mungo2023reconstructing}, who also find that gradient-boosted models outperform simpler benchmarks.

\begin{table}[htbp]
\centering
\setlength{\tabcolsep}{9pt}
\renewcommand{\arraystretch}{1.15}
\caption{Link-prediction performance in the CC experiment for Ecuador (JPN to ECU trunc). The link density (in \%) of the true network equals $1.1\times10^{-2}$ and is the expected precision when we assign the set of links at random. Precision, recall and F1 are approximately equal because the realised networks have approximately the same number of links as the true network, in expectation.}
\label{tab:link_prediction_performance_v1}
\begin{tabular}{lccc}
\toprule
Method & Precision $\approx$ recall $\approx$ F1 (\%) & AU-ROC & AU-PR \\
\midrule 
LightGBM  & 1.2 & 0.89 & 0.01 \\
GravDist  & 0.1 & 0.85 & 0.01 \\
LogReg FE & 0.4 & 0.86 & 0.00 \\
\bottomrule
\end{tabular}
\end{table}

Overall, our results suggest that LightGBM captures structural properties of the network that the simpler benchmarks fail to reproduce in this cross-country experiment.
An important caveat is that the benchmark models here were not subjected to the same degree of tuning and optimisation as our LightGBM. Moreover, the ECDF-based feature transformations, introduced to facilitate cross-country transfer, may be better suited to the flexible, nonlinear structure of LightGBM than to the assumptions underlying the simpler benchmarks. This transformation could especially limit the ability of regression models to capture link-formation patterns.

\subsection{Network topology} \label{sec:network_topology}

\subsubsection{True and reconstructed degrees} \label{sec:degree_comparison}

\begin{figure}[htbp]
    \centering
    \begin{subfigure}[b]{0.6\textwidth}
        \centering
        \textbf{CC, JPN $\rightarrow$ ECU trunc.}
        \par\vspace{0.4em}
        \begin{tikzpicture}
            \node[anchor=north west, inner sep=0] (panel) at (0,0)
            {\includegraphics[width=\linewidth]{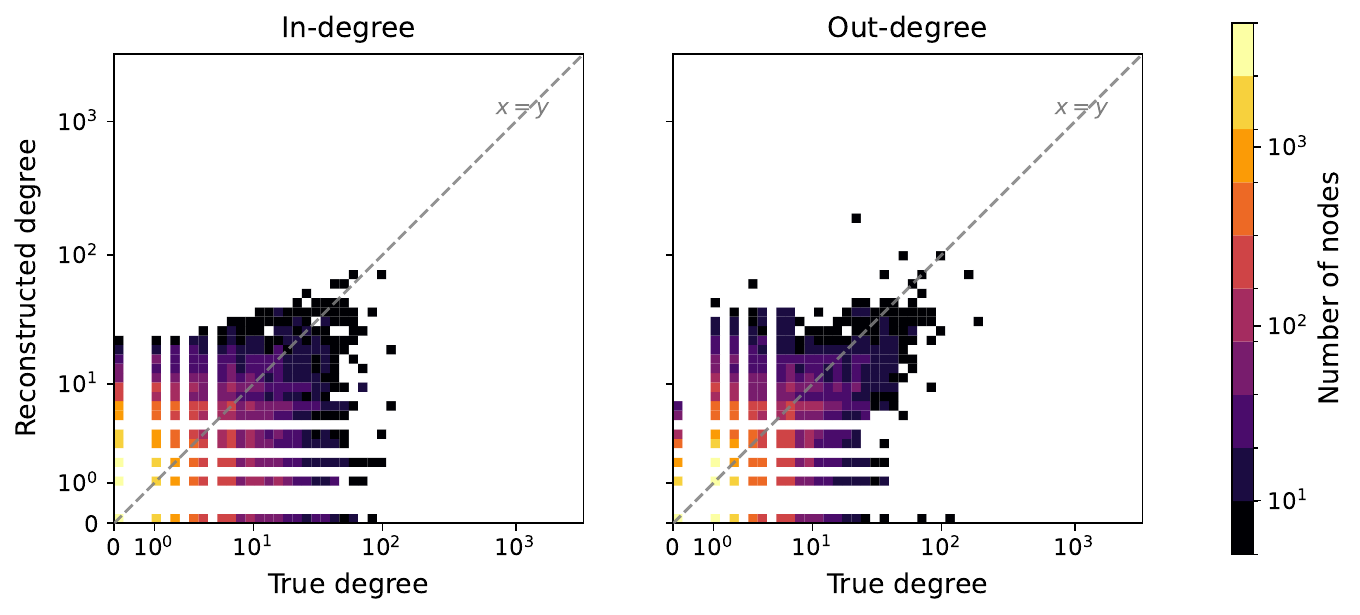}};
            \node[anchor=north west, inner sep=0, xshift=2pt, yshift=-2pt,
                font=\bfseries\large] at (panel.north west) {a};
        \end{tikzpicture}
    \end{subfigure}
    \vspace{5pt}
    \begin{subfigure}[b]{0.6\textwidth}
        \centering
        \textbf{IS, ECU trunc. $\rightarrow$ ECU trunc.}
        \begin{tikzpicture}
            \node[anchor=north west, inner sep=0] (panel) at (0,0)
            {\includegraphics[width=\linewidth]{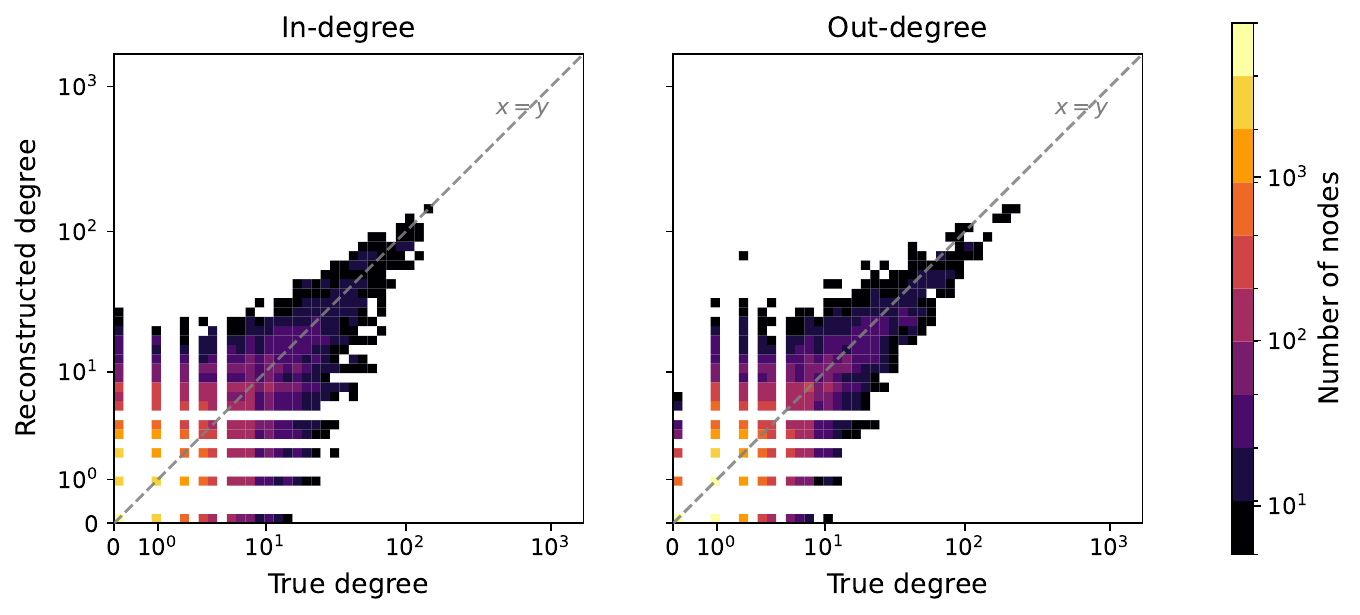}};
            \node[anchor=north west, inner sep=0, xshift=2pt, yshift=-2pt,
                font=\bfseries\large] at (panel.north west) {b};
        \end{tikzpicture}
    \end{subfigure}
    \vspace{5pt}
    \begin{subfigure}[b]{0.6\textwidth}
        \centering
        \textbf{CC, ECU trunc. $\rightarrow$ JPN}
        \begin{tikzpicture}
            \node[anchor=north west, inner sep=0] (panel) at (0,0)
            {\includegraphics[width=\linewidth]{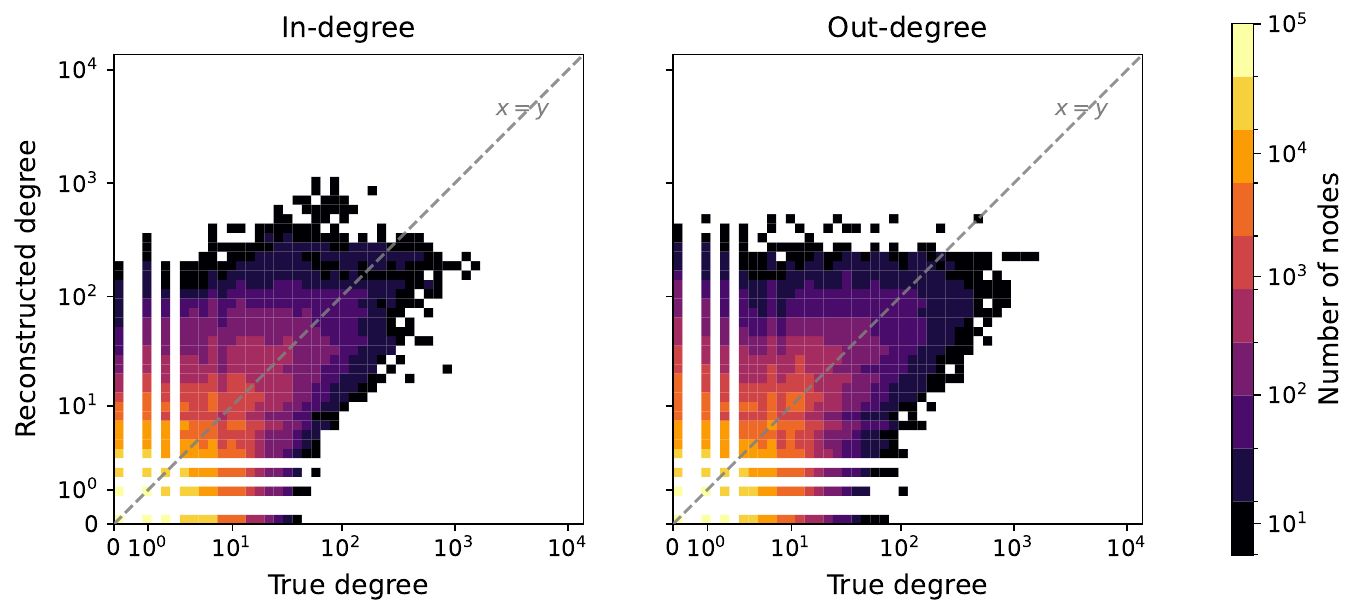}};
            \node[anchor=north west, inner sep=0, xshift=2pt, yshift=-2pt,
                font=\bfseries\large] at (panel.north west) {c};
        \end{tikzpicture}
    \end{subfigure}
    \vspace{5pt}
    \begin{subfigure}[b]{0.6\textwidth}
        \centering
        \textbf{IS, JPN $\rightarrow$ JPN}
        \begin{tikzpicture}
            \node[anchor=north west, inner sep=0] (panel) at (0,0)
            {\includegraphics[width=\linewidth]{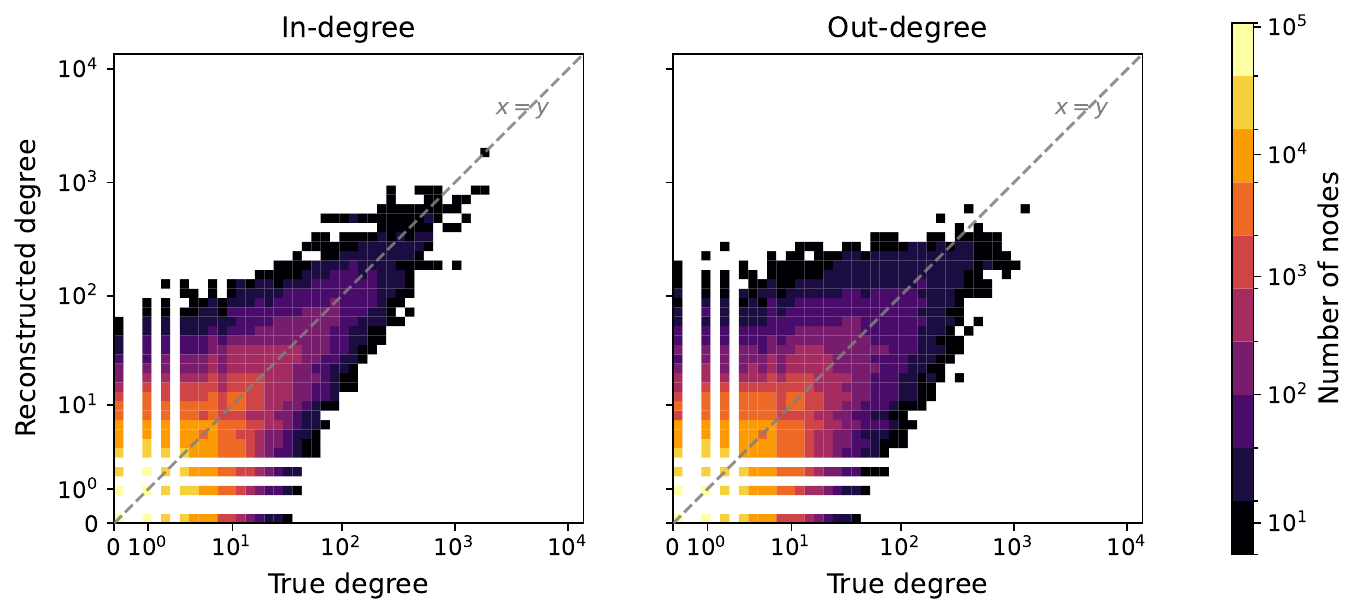}};
            \node[anchor=north west, inner sep=0, xshift=2pt, yshift=-2pt,
                font=\bfseries\large] at (panel.north west) {d};
        \end{tikzpicture}
    \end{subfigure}

    \caption{Heatmaps of observed versus reconstructed firm in- and out-degrees in Ecuador trunc. and Japan, for in-sample (IS) and cross-country (CC) reconstruction. We omit bins with fewer than five observations. Exact recovery of firm-level degrees is weak, where firm degrees are recovered better for high-degree than low-degree firms.}
    \label{fig:in_vs_out_degrees_ecu}
\end{figure}

Figure~\ref{fig:in_vs_out_degrees_ecu} compares each firm's reconstructed in- and out-degree with its true degree across the four validation experiments (i.e., ECU trunc. in-sample and cross-country plus JPN in-sample and cross-country). For data confidentiality, only heatmap bins containing at least five firms are plotted. 

In Ecuador, out-degrees are reconstructed more accurately than in-degrees across both experiments. This likely reflects the use of network-inferred sales as a model feature: firms with zero sales necessarily have zero out-degree, whereas sales provide less information about the in-degree. As a result, firms with zero true out-degree tend to be assigned lower reconstructed degrees than firms with zero true in-degree. Interestingly, the opposite pattern emerges in Japan, where firms with zero true out-degree show larger deviations in the reconstructed networks. This difference may be explained by the underlying data: unlike Ecuador, the sales information in Japan is obtained from balance sheet statements rather than inferred from observed transactions in the network. These data sources do not always have to match, and so it can occur that a firm has nonzero out-degree and sales equal to zero, or vice versa. This data difference is important for real-world applications, since sales information comes from sources like balance sheet data as the network is unobserved.

In-sample reconstruction outperforms cross-country reconstruction in both countries, although the improvement is considerably larger in Ecuador. Overall, while the reconstructed networks capture the broad degree distributions, they reproduce individual firms' degrees less accurately, particularly for firms with few observed connections, whose degrees can be overestimated by several orders of magnitude. The bigger, more central, firms show a smaller reconstruction error. One option to get a better reconstruction of the firm-specific in- and out-degrees could be to introduce an explicit step in the framework that estimates the in- and out-degree for each firm directly based on the firm features.

\subsubsection{Degree correlations and clustering}
\label{sec:knn_clustering_degree}

We examine two other properties of the reconstructed networks: degree correlations and local clustering as a function of firm degree.

\paragraph{Degree correlations.}

\begin{figure}[htbp]
    \centering

    \begin{subfigure}[b]{0.32\textwidth}
        \centering
        \textbf{ECU trunc. true}
        \par\vspace{0.4em}
        \begin{tikzpicture}
            \node[anchor=north west, inner sep=0] (panel) at (0,0)
            {\includegraphics[width=\linewidth]{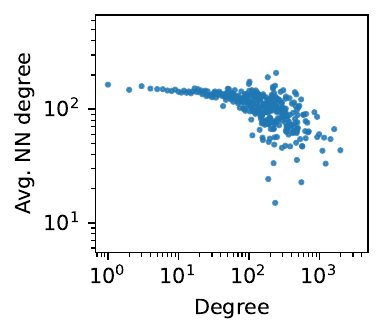}};
            \node[anchor=north west, inner sep=0, xshift=2pt, yshift=-2pt,
                font=\bfseries\large] at (panel.north west) {a};
        \end{tikzpicture}
    \end{subfigure}
    \hfill
    \begin{subfigure}[b]{0.32\textwidth}
        \centering
        \textbf{IS, ECU trunc.}
        \par\vspace{0.4em}
        \begin{tikzpicture}
            \node[anchor=north west, inner sep=0] (panel) at (0,0)
            {\includegraphics[width=\linewidth]{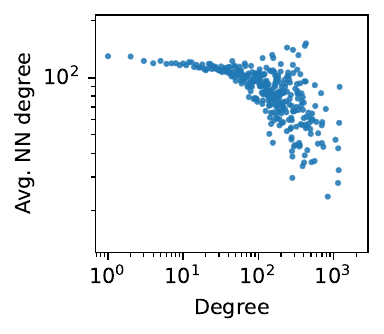}};
            \node[anchor=north west, inner sep=0, xshift=2pt, yshift=-2pt,
                font=\bfseries\large] at (panel.north west) {b};
        \end{tikzpicture}
    \end{subfigure}
    \hfill
    \begin{subfigure}[b]{0.32\textwidth}
        \centering
        \textbf{CC, JPN $\rightarrow$ ECU trunc.}
        \par\vspace{0.4em}
        \begin{tikzpicture}
            \node[anchor=north west, inner sep=0] (panel) at (0,0)
            {\includegraphics[width=\linewidth]{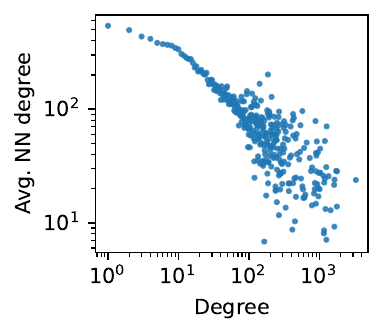}};
            \node[anchor=north west, inner sep=0, xshift=2pt, yshift=-2pt,
                font=\bfseries\large] at (panel.north west) {c};
        \end{tikzpicture}
    \end{subfigure}

    \vspace{5pt}

    \begin{subfigure}[b]{0.32\textwidth}
        \centering
        \textbf{JPN true}
        \par\vspace{0.4em}
        \begin{tikzpicture}
            \node[anchor=north west, inner sep=0] (panel) at (0,0)
            {\includegraphics[width=\linewidth]{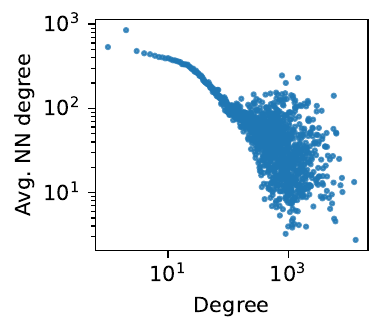}};
            \node[anchor=north west, inner sep=0, xshift=2pt, yshift=-2pt,
                font=\bfseries\large] at (panel.north west) {d};
        \end{tikzpicture}
    \end{subfigure}
    \hfill
    \begin{subfigure}[b]{0.32\textwidth}
        \centering
        \textbf{IS, JPN}
        \par\vspace{0.4em}
        \begin{tikzpicture}
            \node[anchor=north west, inner sep=0] (panel) at (0,0)
            {\includegraphics[width=\linewidth]{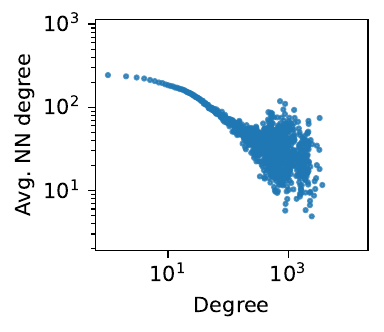}};
            \node[anchor=north west, inner sep=0, xshift=2pt, yshift=-2pt,
                font=\bfseries\large] at (panel.north west) {e};
        \end{tikzpicture}
    \end{subfigure}
    \hfill
    \begin{subfigure}[b]{0.32\textwidth}
        \centering
        \textbf{CC, ECU trunc. $\rightarrow$ JPN}
        \par\vspace{0.4em}
        \begin{tikzpicture}
            \node[anchor=north west, inner sep=0] (panel) at (0,0)
            {\includegraphics[width=\linewidth]{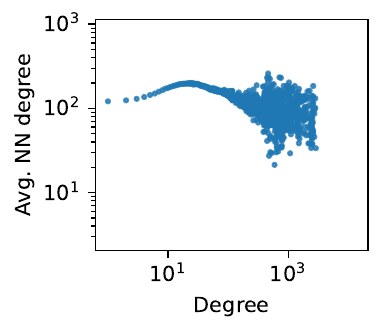}};
            \node[anchor=north west, inner sep=0, xshift=2pt, yshift=-2pt,
                font=\bfseries\large] at (panel.north west) {f};
        \end{tikzpicture}
    \end{subfigure}

    \caption{Average nearest-neighbour (NN) degree as a function of firm degree for the empirical networks (first column), in-sample (IS) reconstructions (second column), and cross-country (CC) reconstructions (third column), for Ecuador (top) and Japan (bottom). Reconstructions reproduce the negative relationship between firm degree and neighbours' average degree at various magnitudes.}
    \label{fig:knn_vs_degree}
\end{figure}

We assess degree correlations through the average nearest-neighbour (NN) degree, $k_{\mathrm{nn}}$, which measures the connectivity of a firm's neighbours as a function of its own degree. For each firm $i$, let $\mathcal{N}(i)$ denote its set of neighbours, where we consider neighbours on the undirected network, i.e., irrespective of link direction. The average NN degree of firm $i$ equals
\[
k_{\mathrm{NN},i}
=
\frac{1}{|\mathcal{N}(i)|}
\sum_{j\in\mathcal{N}(i)}k_j.
\]
Averaging over firms with the same degree $h$ gives the average nearest neighbour degree $k_{\mathrm{nn}}(h)$. A decreasing relationship indicates that highly connected firms tend to be linked to less connected firms, which is a well-known property for firm-level production networks \parencite{fujiwara2010large,bacilieri2026firm}.

Figure~\ref{fig:knn_vs_degree} compares the average nearest-neighbour degree in the true and reconstructed networks. Most reconstructions reproduce the decreasing relationship between firm degree and average neighbour degree that we also observe in the empirical networks. This indicates that we preserve negative assortativity in the reconstructions. The in-sample (IS) reconstructions closely reproduce the empirical patterns in both countries, while the cross-country (CC) reconstructions show larger deviations. In Ecuador, the CC reconstruction exhibits a steeper decline in average neighbour degree, i.e. it overestimates the negative assortativity, whereas in Japan it produces a less negative relationship, particularly among low-degree firms.

\paragraph{Clustering.}

We also examine how local clustering varies with firm degree. The local clustering coefficient $C_i$ measures the fraction of possible links between a firm's neighbours that are realised, computed on the undirected network. We average this coefficient over firms with the same degree:
\[
C(k)
=
\frac{1}{|\{i:k_i=k\}|}
\sum_{i:k_i=k}C_i
.
\]
A decreasing $C(k)$ indicates that the neighbours of highly connected firms are less frequently connected to one another.

\begin{figure}[bp]
    \centering

    \begin{subfigure}[b]{0.32\textwidth}
        \centering
        \textbf{ECU trunc. true}
        \par\vspace{0.4em}
        \begin{tikzpicture}
            \node[anchor=north west, inner sep=0] (panel) at (0,0)
            {\includegraphics[width=\linewidth]{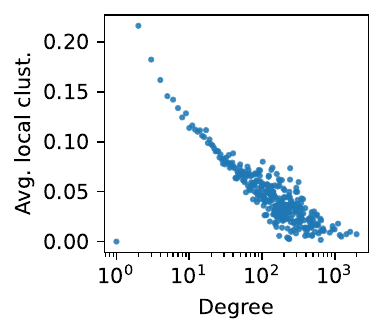}};
            \node[anchor=north west, inner sep=0, xshift=2pt, yshift=-2pt,
                font=\bfseries\large] at (panel.north west) {a};
        \end{tikzpicture}
    \end{subfigure}
    \hfill
    \begin{subfigure}[b]{0.32\textwidth}
        \centering
        \textbf{IS, ECU trunc.}
        \par\vspace{0.4em}
        \begin{tikzpicture}
            \node[anchor=north west, inner sep=0] (panel) at (0,0)
            {\includegraphics[width=\linewidth]{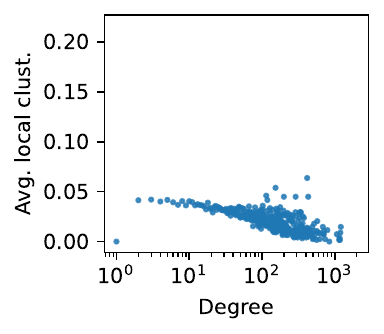}};
            \node[anchor=north west, inner sep=0, xshift=2pt, yshift=-2pt,
                font=\bfseries\large] at (panel.north west) {b};
        \end{tikzpicture}
    \end{subfigure}
    \hfill
    \begin{subfigure}[b]{0.32\textwidth}
        \centering
        \textbf{CC, JPN $\rightarrow$ ECU trunc.}
        \par\vspace{0.4em}
        \begin{tikzpicture}
            \node[anchor=north west, inner sep=0] (panel) at (0,0)
            {\includegraphics[width=\linewidth]{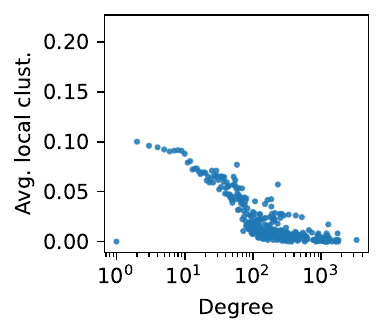}};
            \node[anchor=north west, inner sep=0, xshift=2pt, yshift=-2pt,
                font=\bfseries\large] at (panel.north west) {c};
        \end{tikzpicture}
    \end{subfigure}

    \vspace{5pt}

    \begin{subfigure}[b]{0.32\textwidth}
        \centering
        \textbf{JPN true}
        \par\vspace{0.4em}
        \begin{tikzpicture}
            \node[anchor=north west, inner sep=0] (panel) at (0,0)
            {\includegraphics[width=\linewidth]{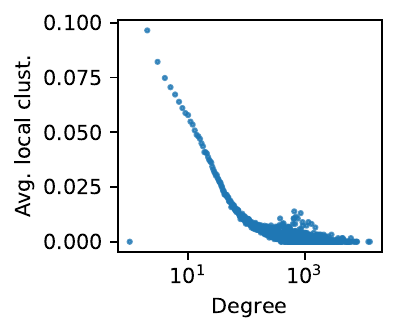}};
            \node[anchor=north west, inner sep=0, xshift=2pt, yshift=-2pt,
                font=\bfseries\large] at (panel.north west) {d};
        \end{tikzpicture}
    \end{subfigure}
    \hfill
    \begin{subfigure}[b]{0.32\textwidth}
        \centering
        \textbf{IS, JPN}
        \par\vspace{0.4em}
        \begin{tikzpicture}
            \node[anchor=north west, inner sep=0] (panel) at (0,0)
            {\includegraphics[width=\linewidth]{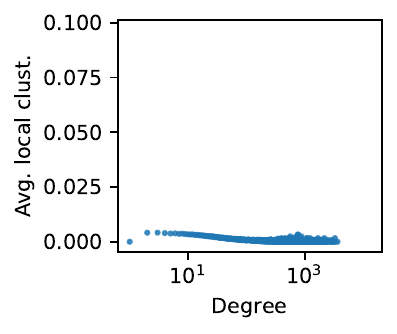}};
            \node[anchor=north west, inner sep=0, xshift=2pt, yshift=-2pt,
                font=\bfseries\large] at (panel.north west) {e};
        \end{tikzpicture}
    \end{subfigure}
    \hfill
    \begin{subfigure}[b]{0.32\textwidth}
        \centering
        \textbf{CC, ECU trunc. $\rightarrow$ JPN}
        \par\vspace{0.4em}
        \begin{tikzpicture}
            \node[anchor=north west, inner sep=0] (panel) at (0,0)
            {\includegraphics[width=\linewidth]{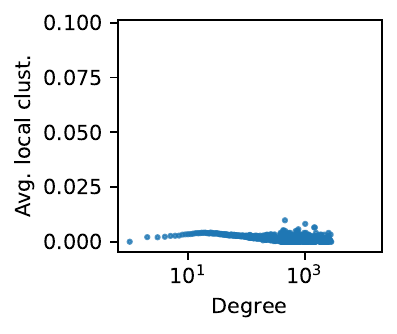}};
            \node[anchor=north west, inner sep=0, xshift=2pt, yshift=-2pt,
                font=\bfseries\large] at (panel.north west) {f};
        \end{tikzpicture}
    \end{subfigure}

    \caption{Average local clustering coefficient as a function of firm degree for the empirical networks (first column), in-sample (IS) reconstructions (second column), and cross-country (CC) reconstructions (third column), for Ecuador (top) and Japan (bottom). All reconstructions underestimate local clustering, particularly among low-degree firms.}
    \label{fig:clustering_vs_degree}
\end{figure}

Figure~\ref{fig:clustering_vs_degree} compares the average local clustering coefficient as a function of degree for the true and reconstructed networks. In both countries, the empirical networks exhibit decreasing clustering with firm degree, indicating that the neighbours of highly connected firms are less likely to be connected to one another. However, all reconstructions systematically underestimate clustering, particularly among low-degree firms. In Ecuador, the IS reconstruction produces a relatively flat clustering profile, whereas the CC reconstruction better reproduces the decreasing pattern observed in the empirical network, although still at substantially lower levels. In Japan, both IS and CC reconstructions exhibit almost no clustering across the degree distribution, despite the considerably higher clustering observed among low-degree firms in the true network. These findings suggest that, while the models reproduce degree correlations reasonably well, they struggle to capture the local interconnectedness of firms, even under in-sample reconstruction. This is because clustering measures the dependencies between links that our pairwise classifier and subsequent Bernoulli draws do not explicitly capture.

\subsection{Links by firm sales} \label{sec:firm_sales_links}

\begin{figure}[htbp]
    \centering

    \begin{subfigure}[b]{0.48\textwidth}
        \centering
        \textbf{CC, JPN to ECU trunc.}
        \par\vspace{0.4em}
        \begin{tikzpicture}
            \node[anchor=north west, inner sep=0] (panel) at (0,0)
            {\includegraphics[width=\linewidth]{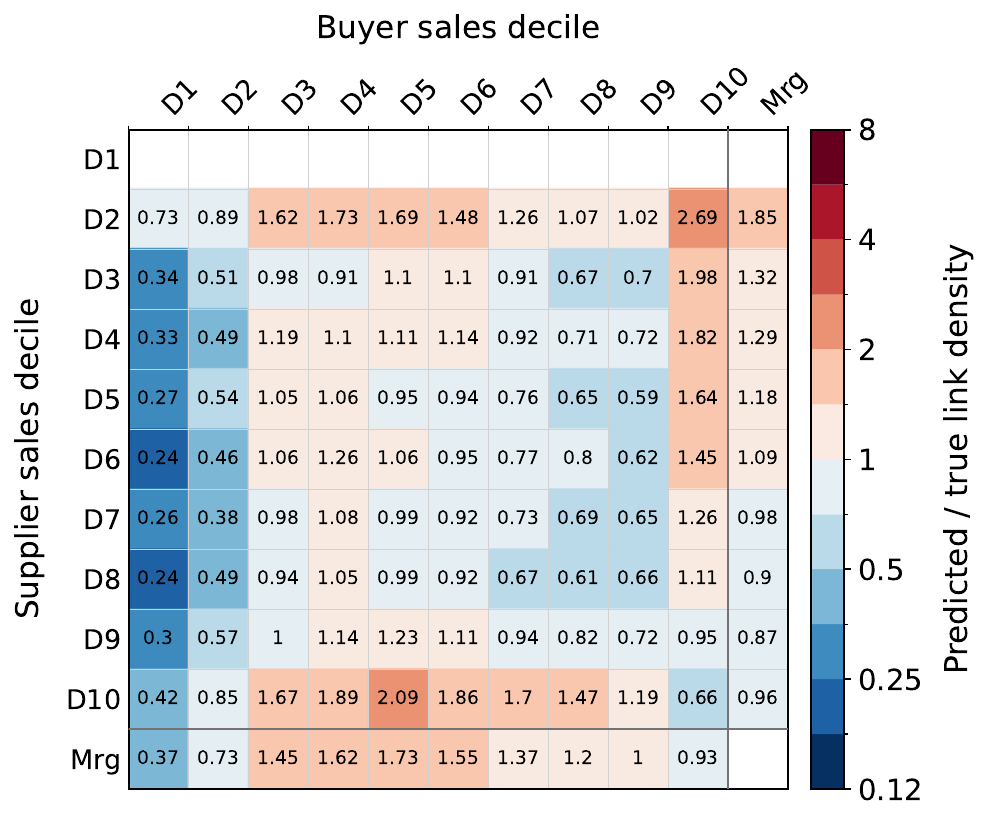}};
            \node[anchor=north west, inner sep=0, xshift=2pt, yshift=-2pt,
                font=\bfseries\large] at (panel.north west) {a};
        \end{tikzpicture}
    \end{subfigure}
    \hfill
    \begin{subfigure}[b]{0.48\textwidth}
        \centering
        \textbf{IS, ECU trunc.}
        \par\vspace{0.4em}
        \begin{tikzpicture}
            \node[anchor=north west, inner sep=0] (panel) at (0,0)
            {\includegraphics[width=\linewidth]{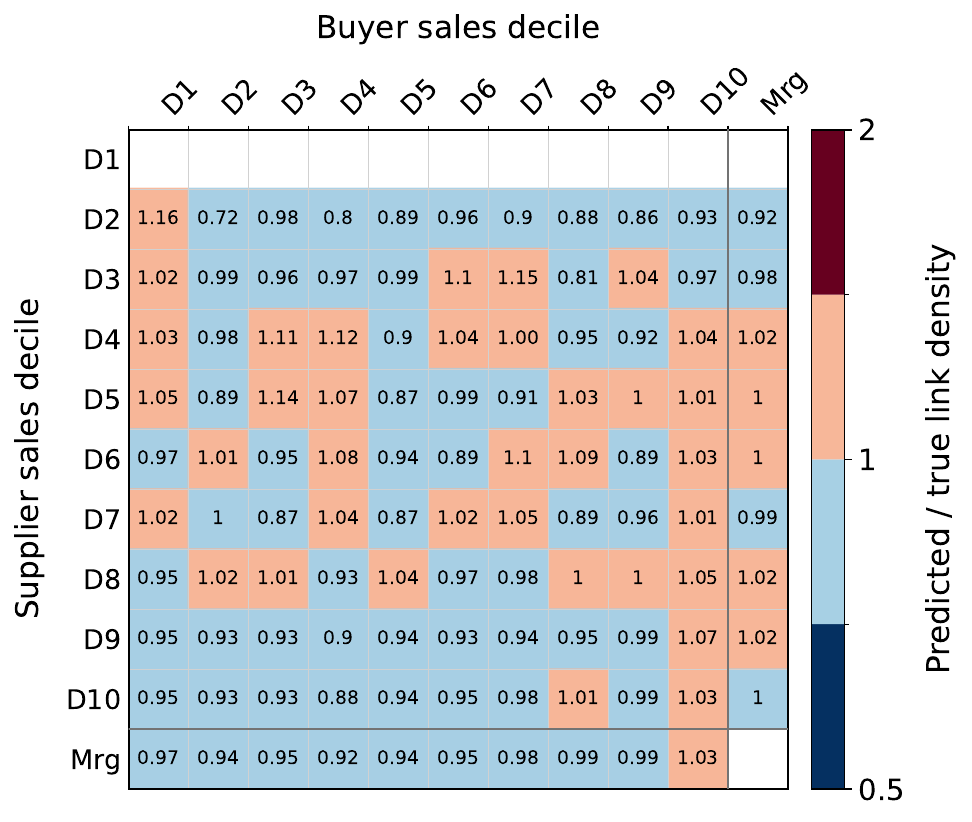}};
            \node[anchor=north west, inner sep=0, xshift=2pt, yshift=-2pt,
                font=\bfseries\large] at (panel.north west) {b};
        \end{tikzpicture}
    \end{subfigure}
    
    \vspace{0.5em}

    \begin{subfigure}[b]{0.48\textwidth}
        \centering
        \textbf{IS, JPN}
        \par\vspace{0.4em}
        \begin{tikzpicture}
            \node[anchor=north west, inner sep=0] (panel) at (0,0)
            {\includegraphics[width=\linewidth]{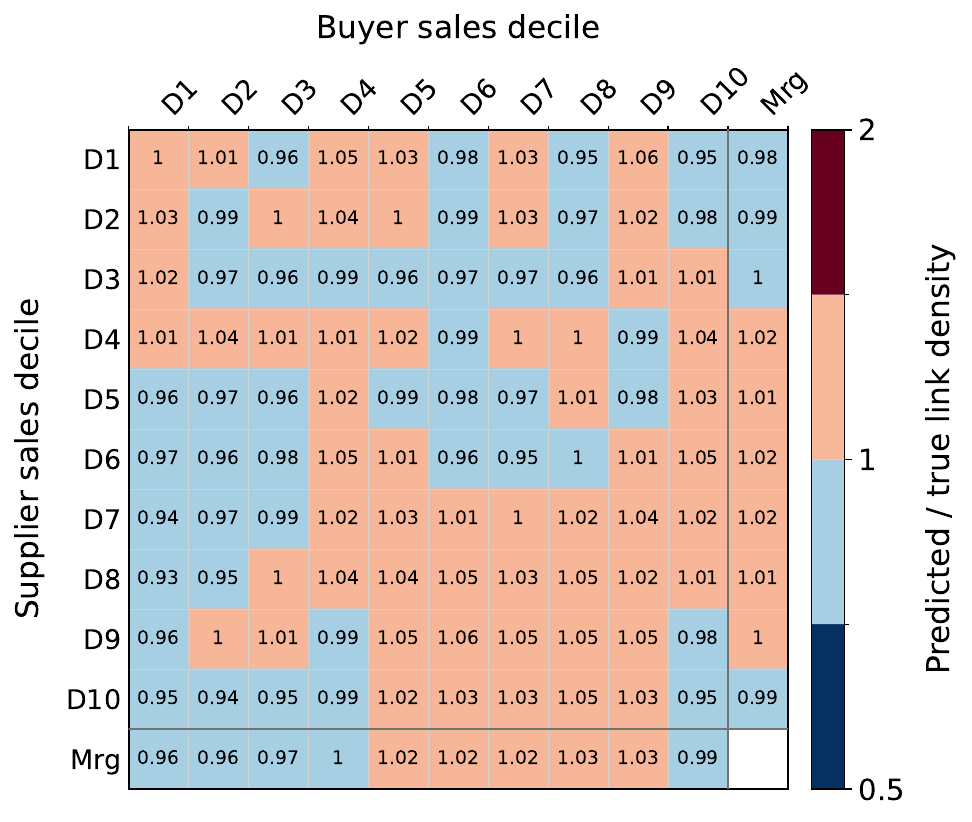}};
            \node[anchor=north west, inner sep=0, xshift=2pt, yshift=-2pt,
                font=\bfseries\large] at (panel.north west) {c};
        \end{tikzpicture}
    \end{subfigure}
    \hfill
    \begin{subfigure}[b]{0.48\textwidth}
        \centering
        \textbf{CC, ECU trunc. to JPN}
        \par\vspace{0.4em}
        \begin{tikzpicture}
            \node[anchor=north west, inner sep=0] (panel) at (0,0)
            {\includegraphics[width=\linewidth]{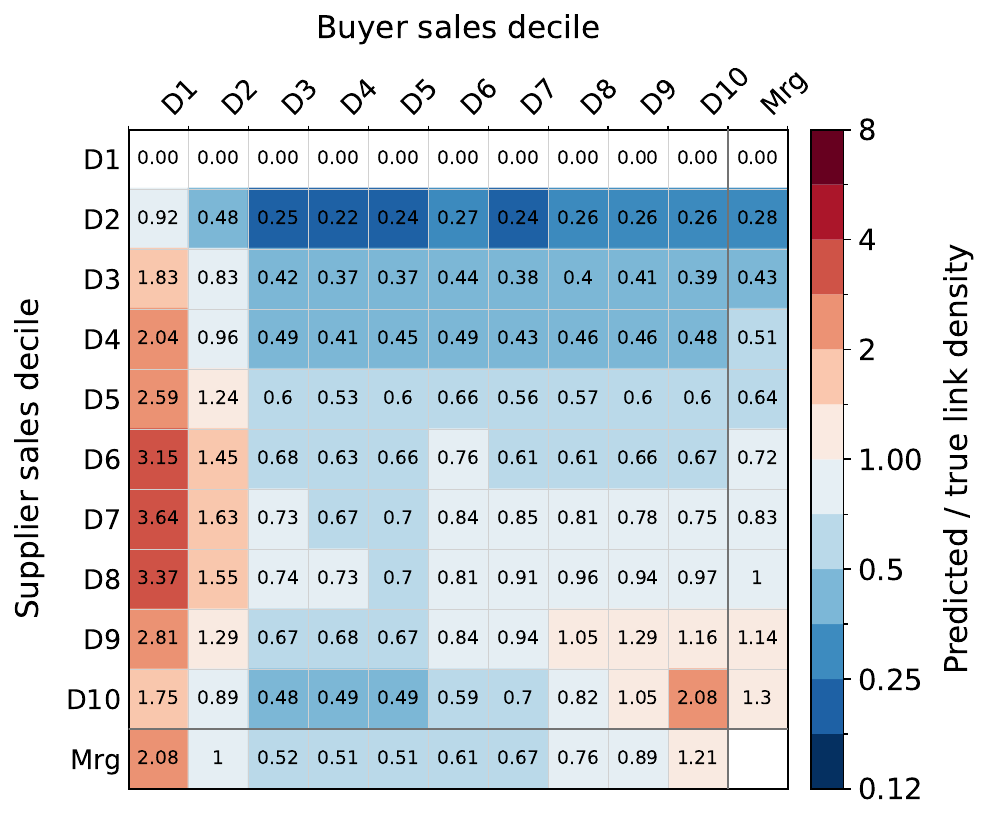}};
            \node[anchor=north west, inner sep=0, xshift=2pt, yshift=-2pt,
                font=\bfseries\large] at (panel.north west) {d};
        \end{tikzpicture}
    \end{subfigure}

    \caption{Ratio of reconstructed to observed links between supplier and buyer sales deciles, for cross-country (CC; diagonal plots) and in-sample (IS; off-diagonal plots) reconstructions of Ecuador trunc. and Japan. A ratio of one means that the number of reconstructed links equals the observed number for that bin. Ratios above and below one indicate over- and underestimation, respectively. The final row and column represent the marginals (Mrg.) over the corresponding rows and columns. In-sample reconstructions closely reproduce the observed link counts across firm sizes. Cross-country reconstructions show larger under- and overestimation, especially for firms in the lowest and highest sales deciles.}
    \label{fig:sales_blocks_plots}
\end{figure}

Figure~\ref{fig:sales_blocks_plots} evaluates how well the reconstructed networks reproduce links between firms of different sizes. Firms are grouped into sales deciles within each network. Let $E_{ab}$ denote the number of observed directed links from suppliers in sales decile $a$ to buyers in sales decile $b$, and let $\widehat E_{ab}$ denote the corresponding number of reconstructed links. We evaluate
\[
R_{ab} = \frac{\widehat E_{ab}}{E_{ab}},
\]
where $R_{ab}=1$ indicates that the reconstructed and true networks contain the same number of links between the two groups. Values above and below one indicate over- and underestimation, respectively. Since the deciles are based on sales rather than degree, these results are not directly comparable to the degree distributions, although sales and degree are positively correlated.

In Ecuador, sales are inferred from the observed, full Ecuadorian network (Section~\ref{sec:ecu_vat_data}). Firms with zero sales have zero out-degree by definition. The lowest sales decile contains only such firms and consequently has no outgoing links, leaving its row empty. The second decile still contains firms with zero out-degree, but also firms without.

The in-sample (IS) reconstructions reproduce the number of links between sales deciles very well in both countries, with ratios generally close to one. By contrast, the cross-country (CC) reconstructions show substantial deviations, particularly among firms in the lowest and highest sales deciles. In Ecuador, the CC reconstruction underestimates links to buyers in the two lowest and the highest sales deciles, while overestimating links to buyers in the intermediate deciles. On the supplier side, links from firms in the lower sales deciles are generally overestimated, whereas those from firms in the upper deciles are underestimated. In Japan, we observe the reverse for the CC reconstruction. Here, the CC reconstruction systematically underestimates links across most sales-decile pairs, with the largest overestimations concentrated among the smallest buyers. These differences are partly caused by the differences in the underlying datasets. Truncating the Ecuadorian network at a minimum transaction value removes smaller transactions, which remain represented in the Japanese data.

\subsection{Sector-to-sector structure} \label{sec:sector_results}

\begin{figure}[htbp]
    \centering

    \begin{subfigure}[b]{0.48\textwidth}
        \centering
        \textbf{CC, JPN to ECU trunc.}
        \par\vspace{0.4em}
        \begin{tikzpicture}
            \node[anchor=north west, inner sep=0] (panel) at (0,0)
            {\includegraphics[width=\linewidth]{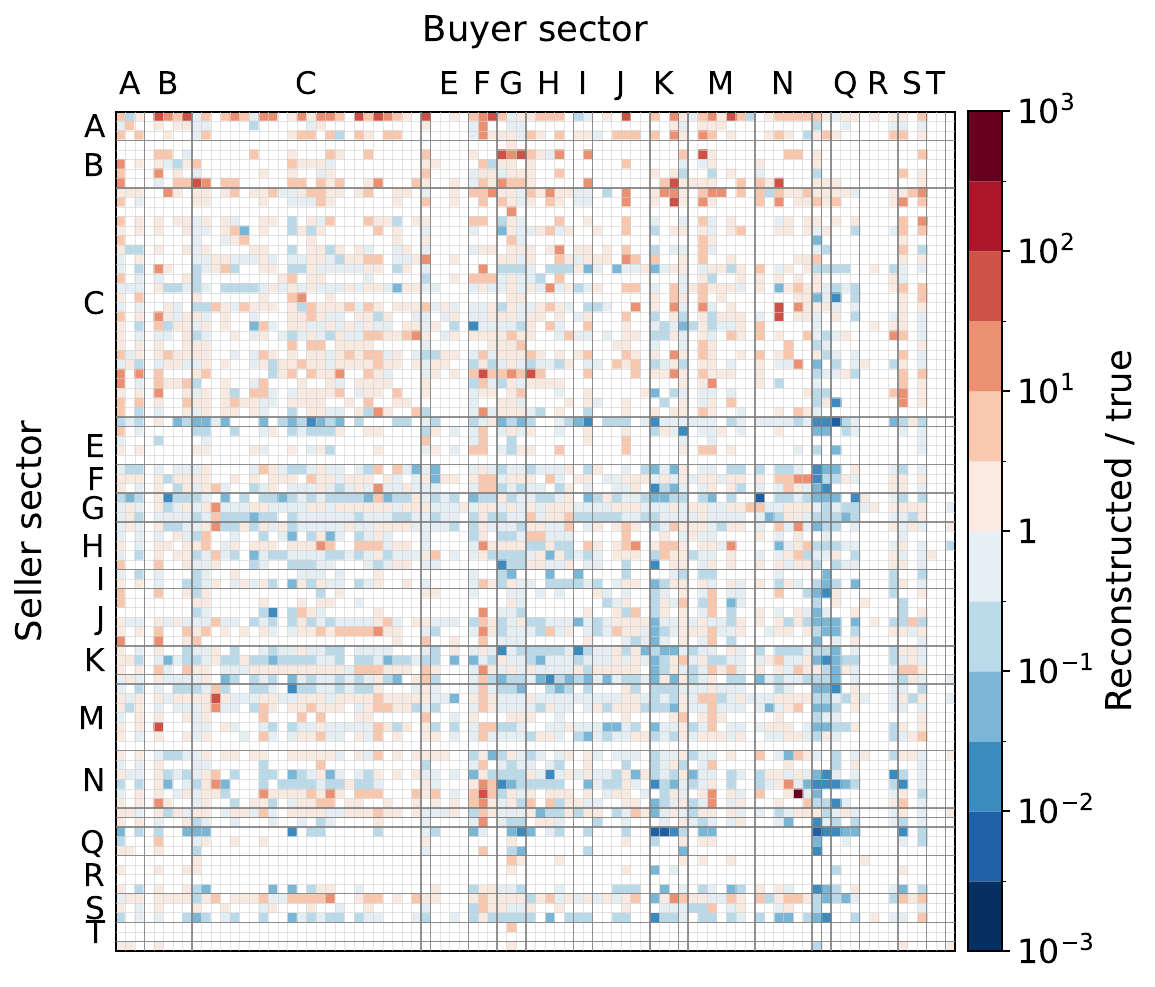}};
            \node[anchor=north west, inner sep=0, xshift=2pt, yshift=-2pt,
                font=\bfseries\large] at (panel.north west) {a};
        \end{tikzpicture}
    \end{subfigure}
    \hfill
    \begin{subfigure}[b]{0.48\textwidth}
        \centering
        \textbf{IS, ECU trunc. to ECU trunc.}
        \par\vspace{0.4em}
        \begin{tikzpicture}
            \node[anchor=north west, inner sep=0] (panel) at (0,0)
            {\includegraphics[width=\linewidth]{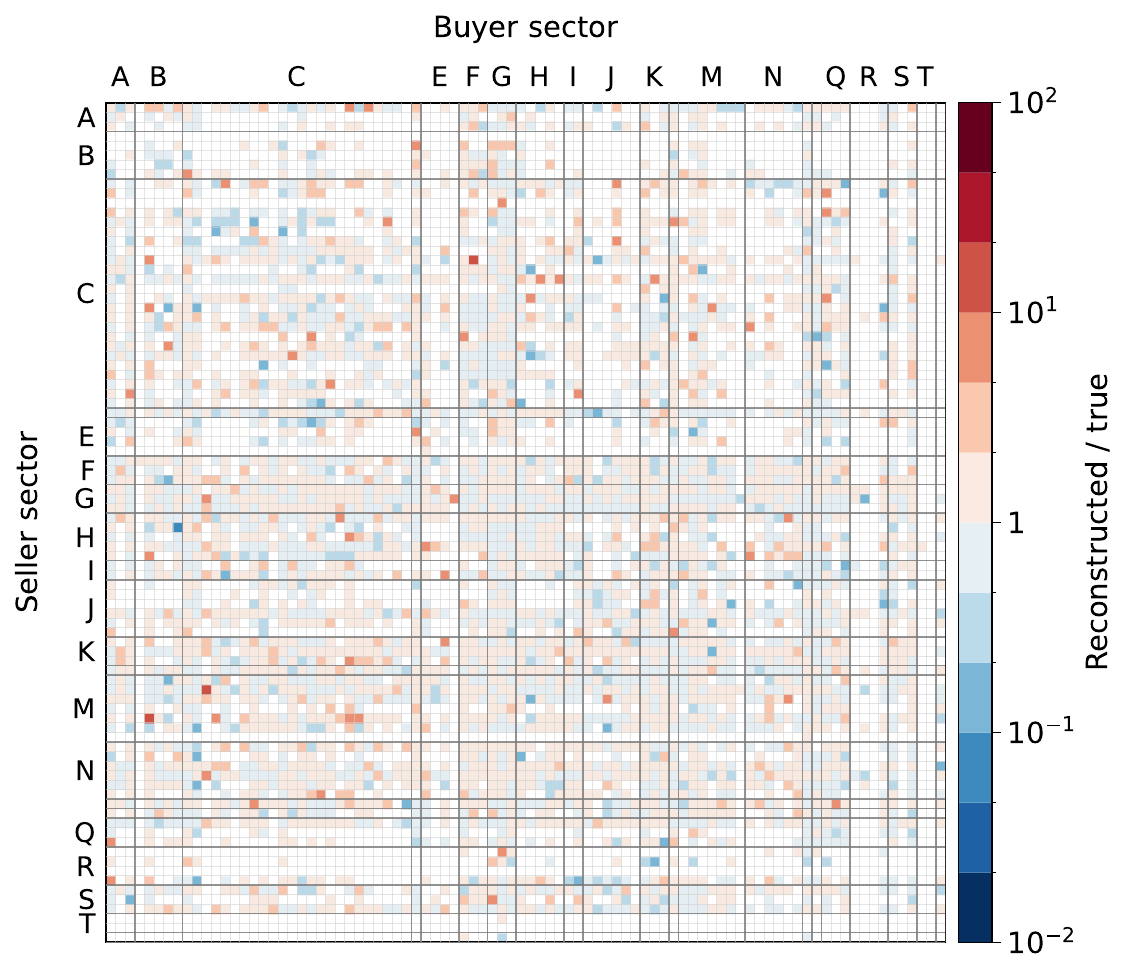}};
            \node[anchor=north west, inner sep=0, xshift=2pt, yshift=-2pt,
                font=\bfseries\large] at (panel.north west) {b};
        \end{tikzpicture}
    \end{subfigure}
    
    \vspace{0.5em}

    \begin{subfigure}[b]{0.48\textwidth}
        \centering
        \textbf{IS, JPN to JPN}
        \par\vspace{0.4em}
        \begin{tikzpicture}
            \node[anchor=north west, inner sep=0] (panel) at (0,0)
            {\includegraphics[width=\linewidth]{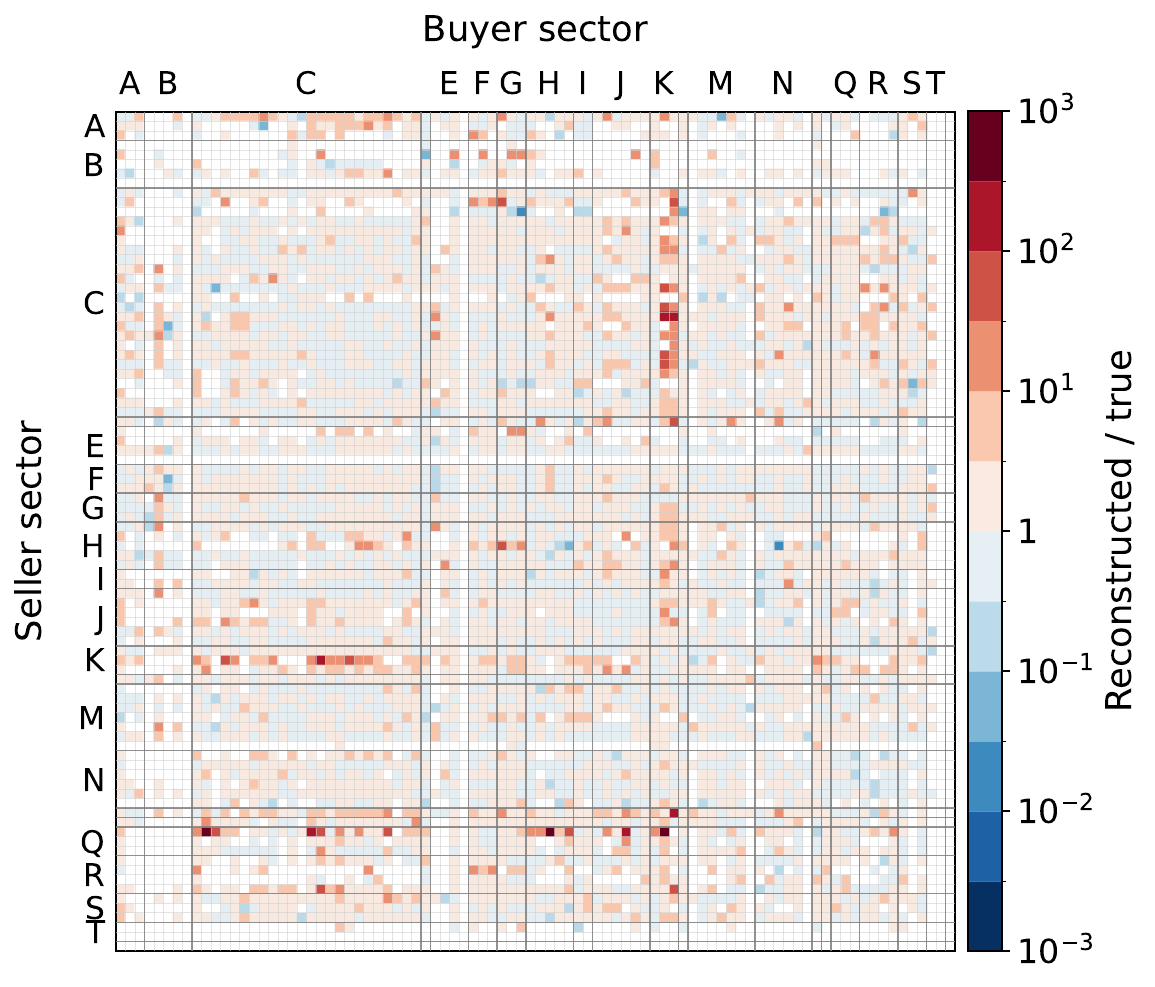}};
            \node[anchor=north west, inner sep=0, xshift=2pt, yshift=-2pt,
                font=\bfseries\large] at (panel.north west) {c};
        \end{tikzpicture}
    \end{subfigure}
    \hfill
    \begin{subfigure}[b]{0.48\textwidth}
        \centering
        \textbf{CC, ECU trunc. to JPN}
        \par\vspace{0.4em}
        \begin{tikzpicture}
            \node[anchor=north west, inner sep=0] (panel) at (0,0)
            {\includegraphics[width=\linewidth]{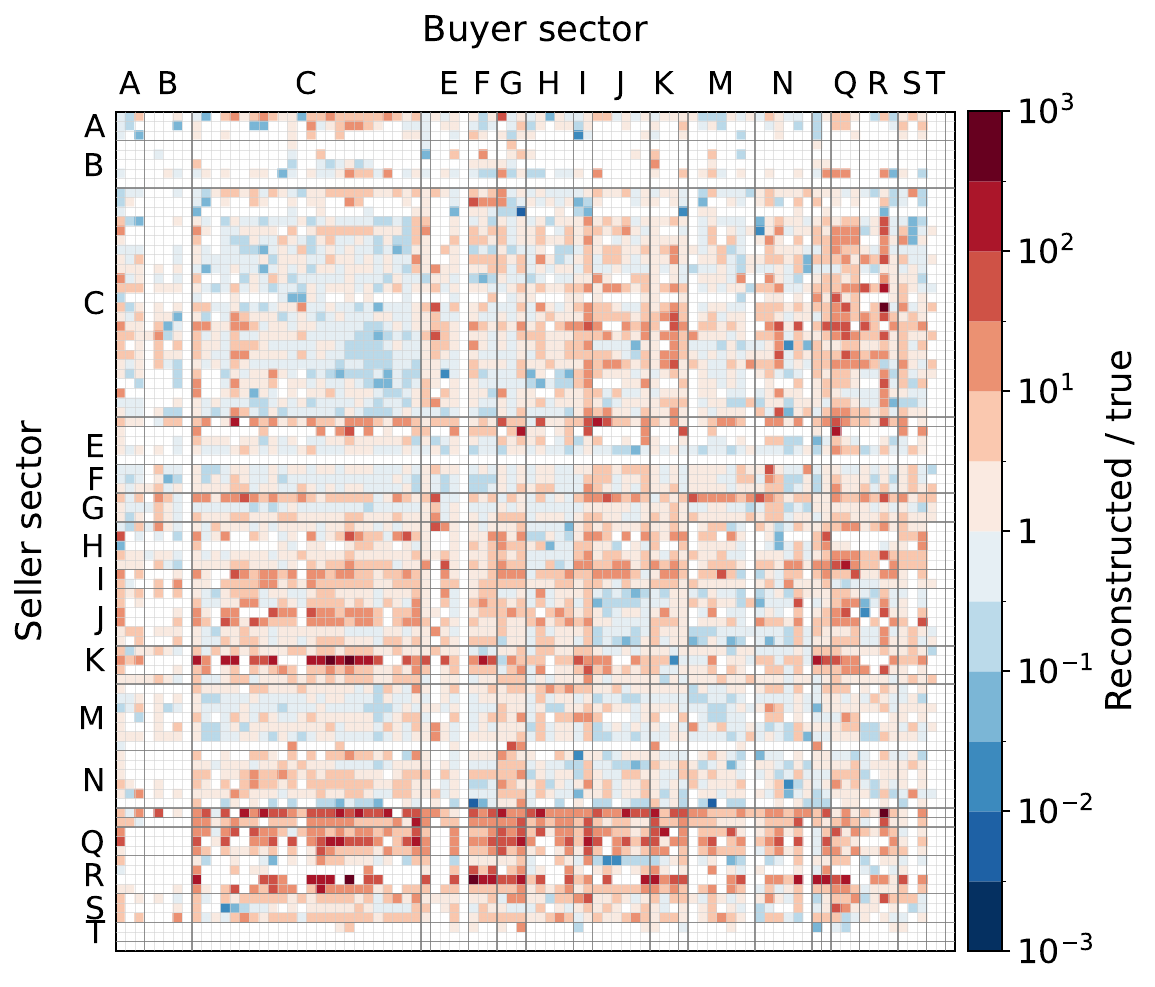}};
            \node[anchor=north west, inner sep=0, xshift=2pt, yshift=-2pt,
                font=\bfseries\large] at (panel.north west) {d};
        \end{tikzpicture}
    \end{subfigure}

    \caption{Ratio of reconstructed to observed links between pairs of
    2-digit sectors, grouped by ISIC section, for cross-country (CC; diagonal) and in-sample (IS; off-diagonal) experiments for Ecuador (top row) and Japan (bottom row).
    Ratios above and below one indicate over- and underestimation,
    respectively. In-sample reconstructions reproduce sector-to-sector
    link counts more closely, while cross-country reconstructions
    show larger deviations across sector pairs.}
    \label{fig:sector2_comparison}
\end{figure}

Here we examine whether the reconstructed networks preserve the distribution of links between sectors. Figure~\ref{fig:sector2_comparison} compares the number of reconstructed and observed links between pairs of 2-digit sectors, grouped by their broader ISIC sections. Ratios above and below one indicate over- and underestimation of the number of links between a sector pair, respectively.

The in-sample (IS) reconstructions reproduce sector-to-sector link counts more accurately than the cross-country (CC) reconstructions. The Ecuadorian IS reconstruction shows the smallest deviations, with errors relatively evenly distributed across sector pairs rather than concentrated in particular sectors. The Japanese IS reconstruction also captures the broad intersectoral structure, but we overestimate links for certain sector combinations, particularly for buyers in manufacturing (C) and suppliers in financial and insurance activities (K) and human health and social work activities (Q).

The CC reconstructions exhibit more sector-specific biases. In Ecuador, we underestimate links between service sectors, particularly for administrative and support service activities (N) and human health and social work activities (Q). In Japan, we overestimate the number of links from suppliers in financial and insurance activities (K), public administration (O), education (P) and human health and social work activities (Q). The overestimation of sectors K and Q is already present in the Japanese IS reconstruction, but becomes substantially stronger under CC transfer. Overall, these results show that the models reproduce the broad intersectoral structure more accurately within countries than across countries, with cross-country errors concentrated in particular production relationships. However, the ratios should be interpreted with some caution, as even small differences in link counts can produce large relative deviations for sector pairs with few observed links.

In addition to the 2-digit sector-to-sector relationships, we have checked the sector-to-sector relationships at different levels (i.e., letter- and 4-digit level) and the marginal in-link (buyer) and out-link (supplier) counts of the sectors. We find that the gap widens when considering sectors at the more detailed 4-digit level. Across all four experiments, the number of links between individual sector pairs is harder to reconstruct than the total incoming and outgoing links of each sector, which are also less sensitive to the level of sector aggregation.

\subsection{Geographic distance} \label{sec:distance_results}

\begin{figure}[htbp]
    \centering

    \begin{subfigure}[b]{0.49\textwidth}
        \centering
        \begin{tikzpicture}
            \node[
                anchor=north west,
                inner sep=0
            ] (panel) at (0,0)
            {\includegraphics[width=\linewidth]{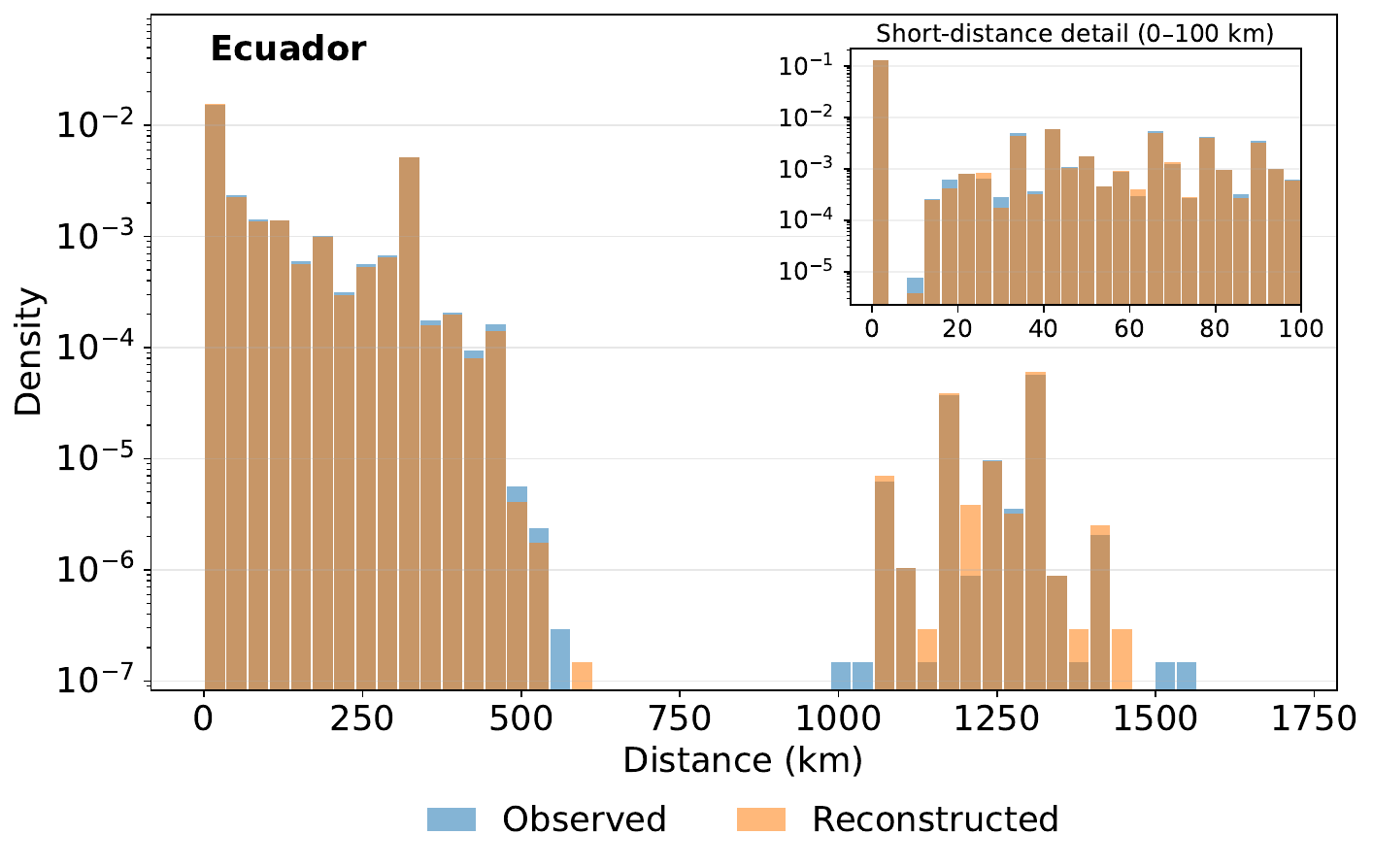}};

            \node[
                anchor=north west,
                inner sep=0,
                xshift=2pt,
                yshift=-2pt,
                font=\bfseries\large
            ] at (panel.north west) {a};
        \end{tikzpicture}
    \end{subfigure}
    \hfill
    \begin{subfigure}[b]{0.49\textwidth}
        \centering
        \begin{tikzpicture}
            \node[
                anchor=north west,
                inner sep=0
            ] (panel) at (0,0)
            {\includegraphics[width=\linewidth]{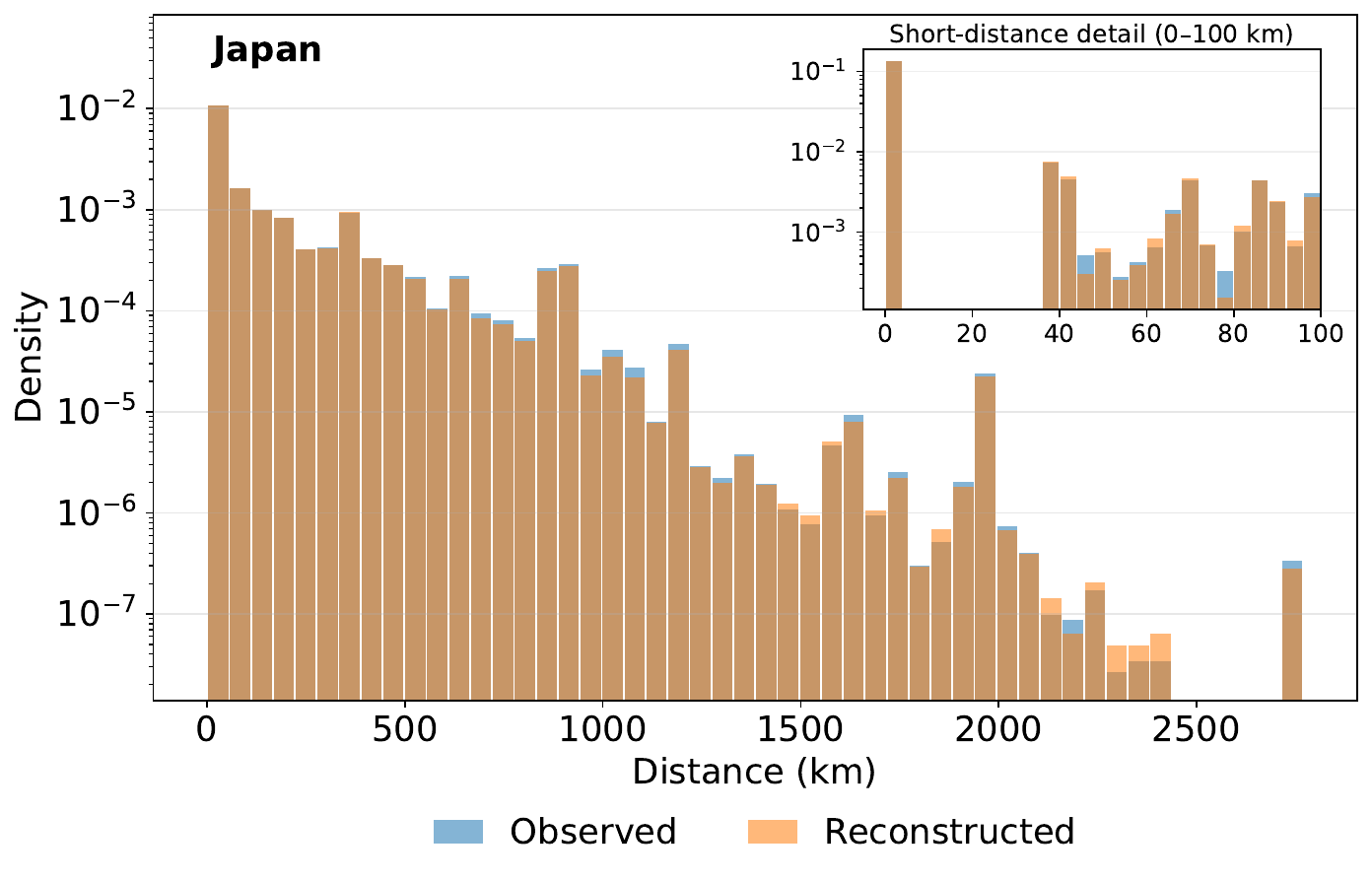}};

            \node[
                anchor=north west,
                inner sep=0,
                xshift=2pt,
                yshift=-2pt,
                font=\bfseries\large
            ] at (panel.north west) {b};
        \end{tikzpicture}
    \end{subfigure}
    \caption{Distance link density histograms for the true and reconstructed networks for the in-sample experiments of Ecuador and Japan. For both experiments, we replicate the distance distributions accurately.}
    \label{fig:distance_plots_si}
\end{figure}

Figure~\ref{fig:distance_plots_si} compares the distribution of link distances in the true and reconstructed networks for the IS experiments. For both IS experiments, the distance distributions are accurately replicated.

\subsection{Raw score distributions} \label{sec:raw_scores}

\begin{figure}[htbp]
    \centering
    \includegraphics[width=\textwidth]{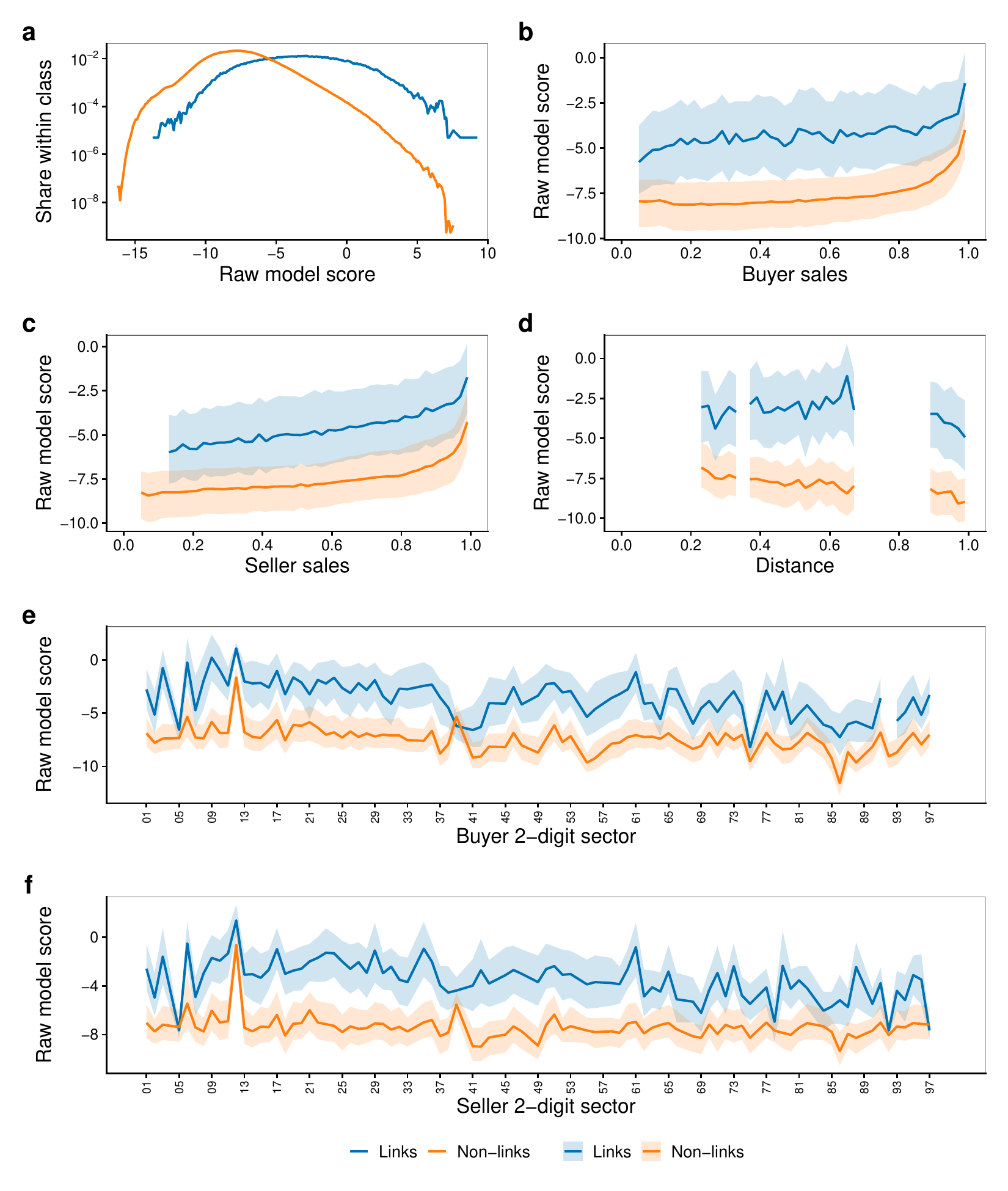}
    \caption{Raw LightGBM scores for observed links (blue) and non-links (orange) in the Japan $\rightarrow$ Ecuador trunc. cross-country reconstruction. \textbf{(a)} Score distributions, shown as the share of each class. \textbf{(b–f)} Median scores by buyer sales rank, supplier sales rank, geographic distance rank, buyer sector, and supplier sector, with shaded areas indicating the interquartile range (Q1--Q3). The model consistently assigns higher scores to links than non-links across all features. The relationship between scores and geographic distance is relatively weak.}
    \label{fig:raw_scores_jpn_to_ecu}
\end{figure}

\begin{figure}[htbp]
    \centering
    \includegraphics[width=\textwidth]{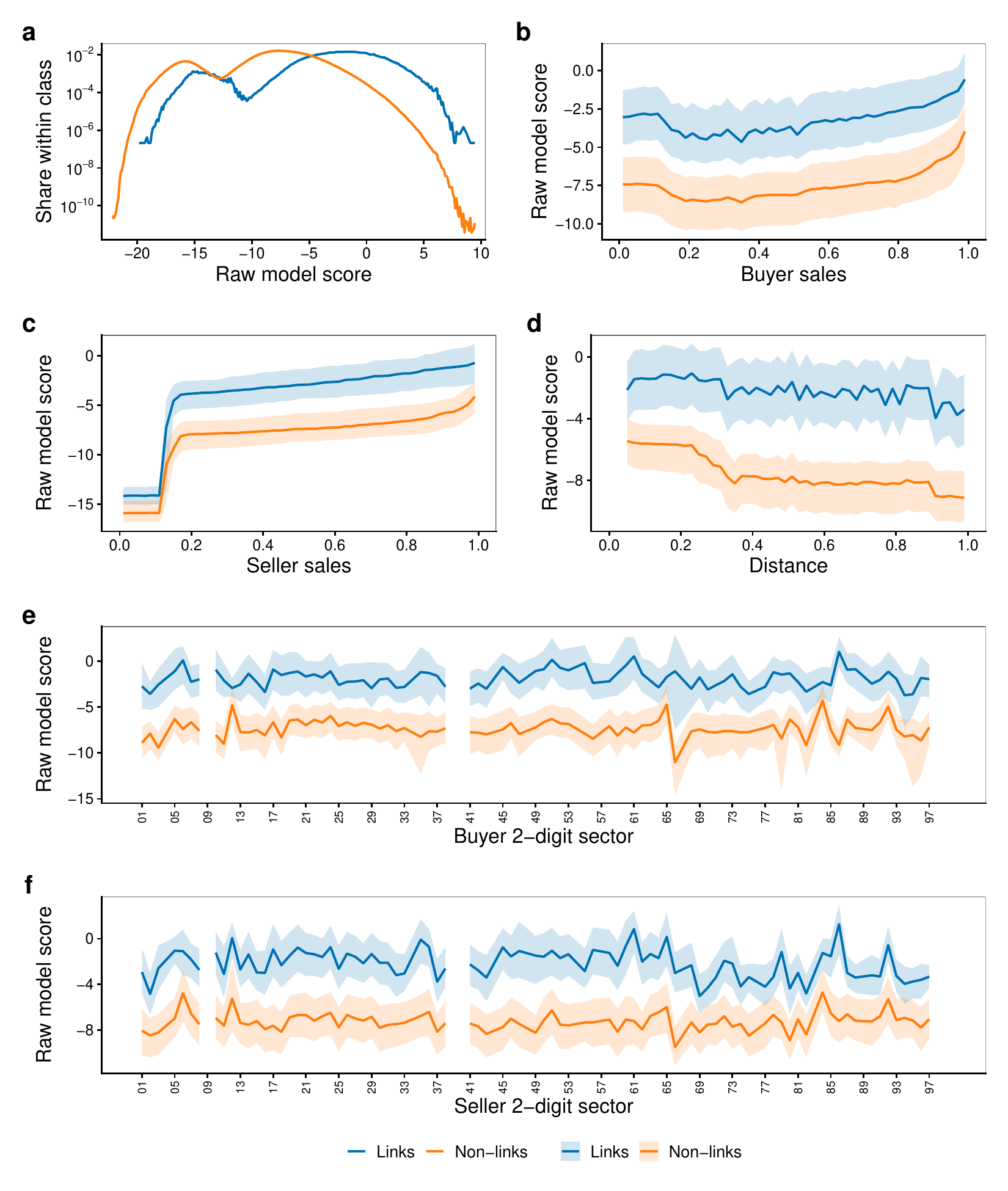}
    \caption{Raw LightGBM scores for observed links (blue) and non-links (orange) in the Ecuador-to-Japan cross-country reconstruction. \textbf{(a)} Score distributions, shown as the share of each class. \textbf{(b–f)} Median scores by buyer sales rank, supplier sales rank, geographic distance rank, buyer sector, and supplier sector, with shaded areas indicating the interquartile range (Q1--Q3). The model consistently assigns higher scores to links than non-links. Scores increase with firm sales and decrease with geographic distance.}
    \label{fig:raw_scores_ecu_to_jpn}
\end{figure}

Figures~\ref{fig:raw_scores_jpn_to_ecu} and \ref{fig:raw_scores_ecu_to_jpn} examine how the LightGBM models score observed links and non-linked candidate pairs in the two cross-country experiments. We consider the raw model scores before log-odds calibration (Section~\ref{sec:network_realisation}). Although the calibration changes the numerical scale of the scores, it preserves the ranking of the scores. Higher scores indicate that the model assigns higher odds to that directed pair having a link, although they cannot be interpreted directly as link probabilities, in part because of the negative subsampling employed during training (Section~\ref{sec:subsampling_ratio}). The in-sample score distributions (not shown here) exhibit similar patterns with slightly different ranges of the scores.

In both cross-country experiments, observed links receive, on average, higher scores than non-links. This separation persists across buyer and supplier sales ranks, geographic distances, and sectors. Average scores increase with firm sales, particularly buyer sales, which means that the trained models assign a higher likelihood of link formation to larger firms. Another striking observation is for low percentiles of the supplier sales (Figure~\ref{fig:raw_scores_jpn_to_ecu}c and ~\ref{fig:raw_scores_ecu_to_jpn}c). For the Ecuador trunc., we see that links only appear above the 15th percentile of supplier sales. For the Japanese score, we see that the model assigns very negative scores to the first decile, with a sharp increase in the next decile. This can be explained from the fact that sales are inferred from the full VAT network, such that zero recorded sales implies an out-degree of zero. (Note that since we take the sales from the full network, an out-degree of zero in the Ecuadorian truncated network does not necessarily imply firm sales equal zero.) Consequently, the model trained on Ecuadorian data learns to assign very low (negative) scores to candidate pairs with suppliers that have zero sales. When transferring the trained model to Japan, this produces nearly constant scores for candidate pairs involving firms in the lowest supplier-sales ranks.

The relationship between scores and geographic distance is less consistent across experiments. Scores generally decrease with distance in the Ecuador-to-Japan reconstruction, whereas the Japan-to-Ecuador reconstruction exhibits a weaker and less systematic relationship. This difference partly reflects the geographic structure of the Ecuadorian network, where a substantial share of observed links either connect firms within the same canton, resulting in zero measured distance, or connect the two largest cities. Since we clip ECDF-transformed distances at the upper end of their support, this produces regions of the distance distributions with no observations, visible as white areas in the figures. Finally, scores vary across sectors, although the separation between observed links and non-links remains apparent for most sectors.

Overall, these results demonstrate that the models systematically assign higher scores to observed links across a range of firm and pair characteristics. Yet, these findings show the influence of country-specific data characteristics on the cross-country experiments.

\subsection{Systemic risk} \label{sec:esri_results}

A key use of firm-level production networks (FPNs) is to quantify how shocks, ranging from individual firm failures to natural disasters, propagate through the economy. Reproducing structural properties alone, however, does not guarantee that a reconstruction captures these dynamics. As in existing reconstruction studies, we evaluate this using the Economic Systemic Risk Index (ESRI) \parencite{diem2022quantifying}. ESRI measures the aggregate output losses caused by the failure of an individual firm through nonlinear shock propagation in FPNs. These losses are calculated by aggregating reductions in output across affected firms, accounting for both upstream disruptions to suppliers and downstream disruptions to customers. As our reconstructions yield binary links without transaction values, we use ESRI to assess the systemic importance of firms arising from their positions in the network (as in \textcite{reisch2026supply}).

Following \textcite{fessina2026inferring}, we assign an ESRI value to each industrial sector, defined at the four-digit ISIC level, by summing the ESRI values of its constituent firms. This is a proxy for sector-level systemic importance rather than the ESRI associated with simultaneously shocking all firms in a sector, but provides a useful measure for comparing reconstructions at a coarser level of aggregation. Beyond existing reconstruction studies \parencite{fessina2026inferring,mancini2026evolution}, we extend this approach to regions and sector--region combinations, again aggregating the ESRI values of the firms belonging to each group.

\begin{figure*}[htbp]
    \centering
    \begin{subfigure}{\textwidth}
        \centering
        \includegraphics[width=\linewidth,
        trim=0 7mm 0 0,
        clip
        ]{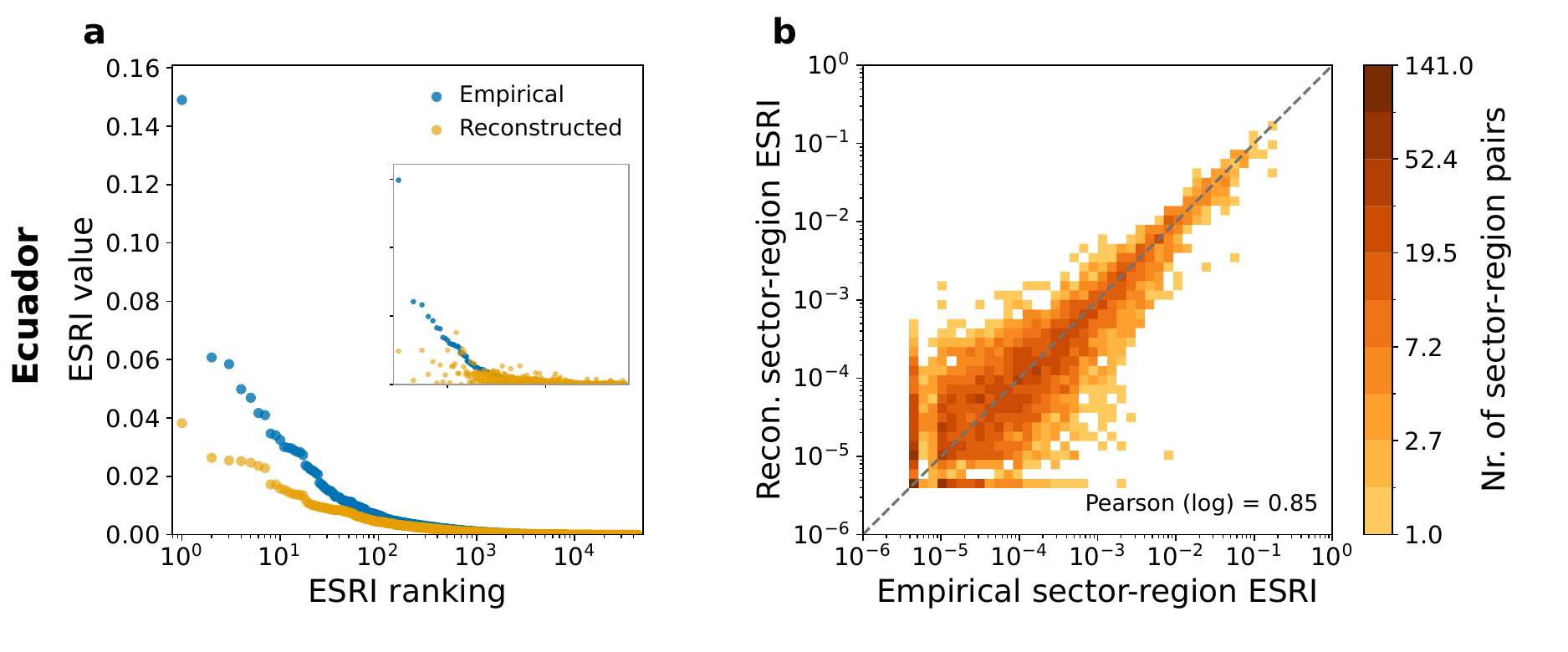}
    \end{subfigure}
    \begin{subfigure}{\textwidth}
        \centering
        \includegraphics[width=\linewidth,
        trim=0 7mm 0 0,
        clip
        ]{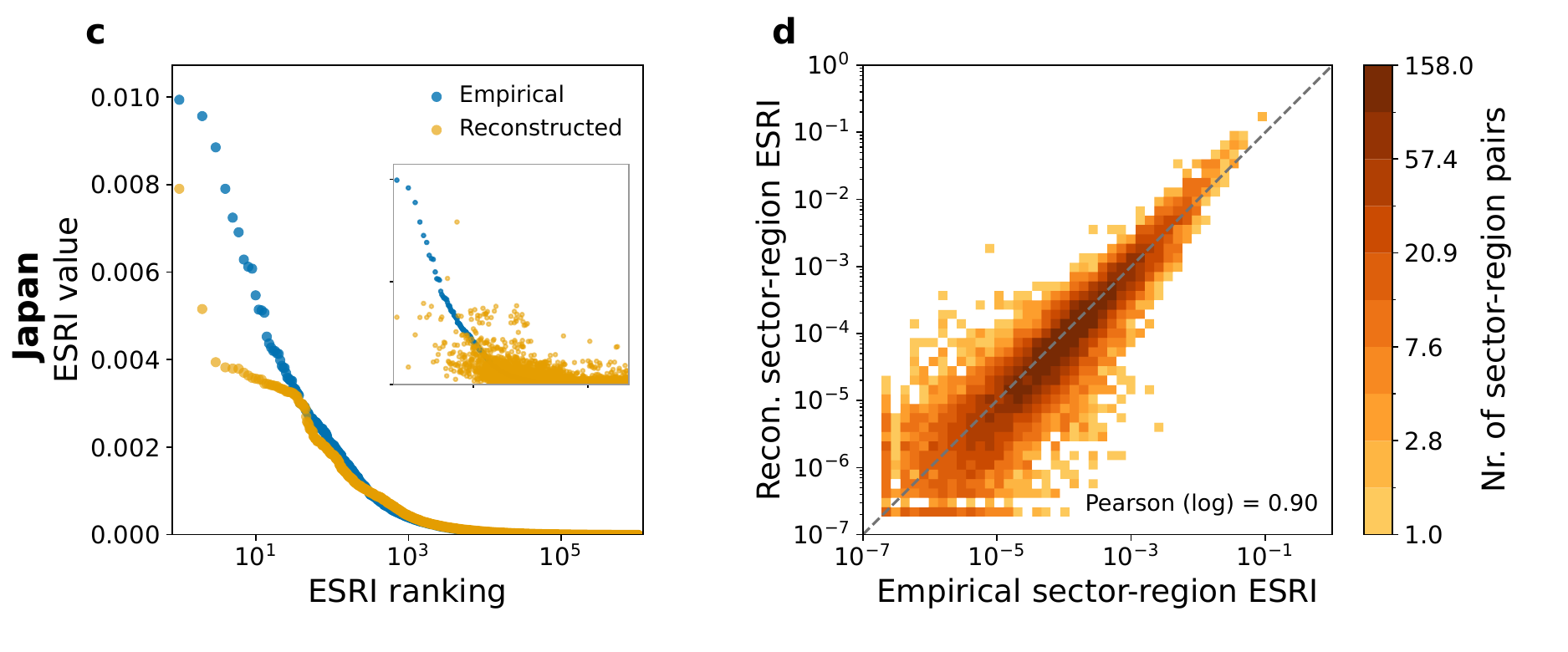}
    \end{subfigure}
    \begin{subfigure}{\textwidth}
        \centering
        \includegraphics[width=\linewidth,
        trim=0 7mm 0 0,
        clip
        ]{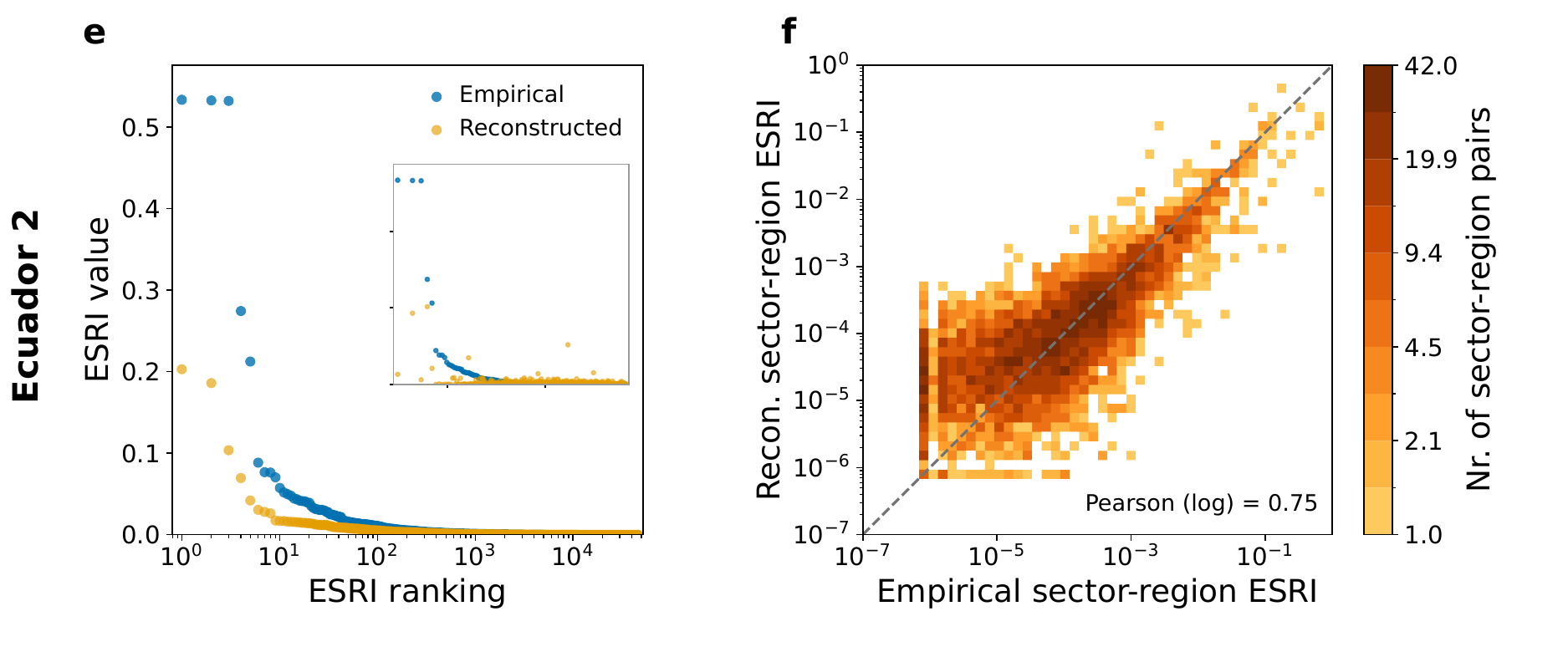}
    \end{subfigure}
    \vspace{-4mm}
    \caption{Comparison of empirical and reconstructed ESRI distributions in the Ecuador trunc. in-sample (top row) and Japanese in-sample (mid row) and the ECU1 to ECU2 OOS experiment (bottom row). Ranked distributions of firm-level ESRI in the empirical and reconstructed networks (left column). Heatmaps of the empirical versus the reconstructed aggregated ESRI across sector--region combinations, defined using four-digit ISIC sectors (right column).}
    \label{fig:esri_is}
\end{figure*}

Figure~\ref{fig:esri_is} compares the empirical and reconstructed ESRI distributions for the in-sample Ecuador, in-sample Japan and out-of-sample, within-country ECU1 to ECU2 experiment. We recover the rank distributions, although the ESRI values of the firms with highest systemic risk are underestimated. Moreover, the aggregated sector-region ESRI values for the reconstructed network are close to those of the empirical network, with the highest value for the Japanese in-sample experiment and lowest for the out-of-sample, within-country experiment.
Table~\ref{tab:esri_correlations} reports the Pearson correlations between log-transformed empirical and reconstructed ESRI values across the three experimental settings and four levels of aggregation. At the firm level, correlations decline from 0.64 in the in-sample (IS) experiment to 0.51 in the within-country out-of-sample (OOS) experiment and 0.43 under cross-country (CC) reconstruction. At the individual sectoral and regional levels, these declines are considerably smaller. Sector-level correlations range from 0.91 to 0.96 across all three settings, while regional correlations range from 0.91 to 0.94. Sector--region correlations decline from 0.85 in IS to 0.73 in CC for Ecuador. 
For Japan, we also find strong recovery of aggregate systemic risk, despite the substantially larger size of its production network. In the in-sample experiment, Pearson correlations reach 0.96 at the sector level, 0.97 at the regional level and 0.90 for sector--region combinations, compared with 0.46 at the firm level. Under cross-country transfer, aggregate correlations remain high, at 0.92, 0.94 and 0.86, respectively. The firm-level correlation declines by only a little, to 0.42. Notably, the sector--region correlation under CC transfer in Japan (0.86) exceeds that of the Ecuadorian in-sample experiment (0.85). 
These results indicate that aggregate systemic risk patterns are more robust to out-of-sample prediction and cross-country transfer than the systemic importance of individual firms.

\begin{table}[htbp]
    \centering
    \caption{
        Pearson correlation coefficients between log-transformed empirical and reconstructed Economic Systemic Risk Index (ESRI) values across reconstruction settings and levels of aggregation, for Ecuador trunc. (ECU) and Japan (JPN). In-sample (IS), within-country out-of-sample (OOS), and cross-country (CC) experiments are evaluated at the sector, region, sector--region, and individual-firm levels. The ECU CC ensemble reports the correlation values with the mean ESRI values across five cross-country reconstruction of the network. Sector-level ESRI is obtained by summing firm-level ESRI within four-digit ISIC sectors; the same aggregation is applied to regions and sector--region combinations.
    }
    \label{tab:esri_correlations}
    \begin{tabular}{lcccc}
        \toprule
        \textbf{Experiment}
        & \textbf{Sector (4-digit)}
        & \textbf{Region}
        & \textbf{Sector--region}
        & \textbf{Firm-level} \\
        \midrule
        ECU IS     & 0.96 & 0.94 & 0.85 & 0.64 \\
        ECU CC     & 0.91 & 0.92 & 0.73 & 0.43 \\
        ECU CC ensemble & 0.92 & 0.93 & 0.75 & 0.45 \\
        \midrule
        JPN IS     & 0.96 & 0.97 & 0.90 & 0.46 \\
        JPN CC     & 0.92 & 0.94 & 0.86 & 0.42 \\
        \midrule
        ECU 2 OOS  & 0.93 & 0.91 & 0.75 & 0.51 \\
        \bottomrule
    \end{tabular}
\end{table}

\begin{figure*}[htbp]
    \centering
        \begin{subfigure}[b]{0.49\textwidth}
        \centering
        \begin{tikzpicture}
            \node[
                anchor=north west,
                inner sep=0
            ] (panel) at (0,0)
            {\includegraphics[width=\linewidth]{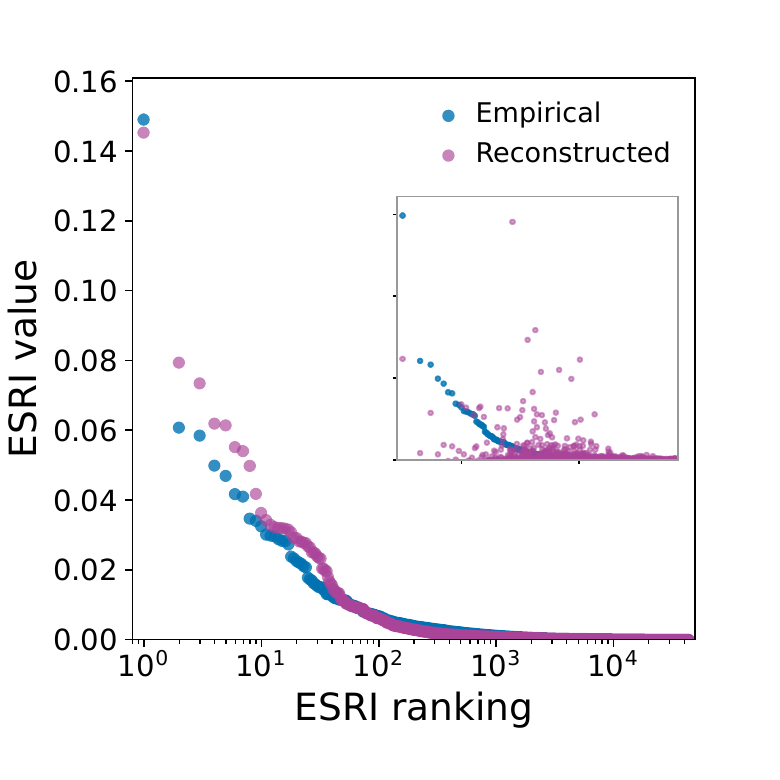}};

            \node[
                anchor=north west,
                inner sep=0,
                xshift=2pt,
                yshift=-2pt,
                font=\bfseries\large
            ] at (panel.north west) {a};
        \end{tikzpicture}
    \end{subfigure}
    \hfill
    \begin{subfigure}[b]{0.49\textwidth}
        \centering
        \begin{tikzpicture}
            \node[
                anchor=north west,
                inner sep=0
            ] (panel) at (0,0)
            {\includegraphics[width=\linewidth]{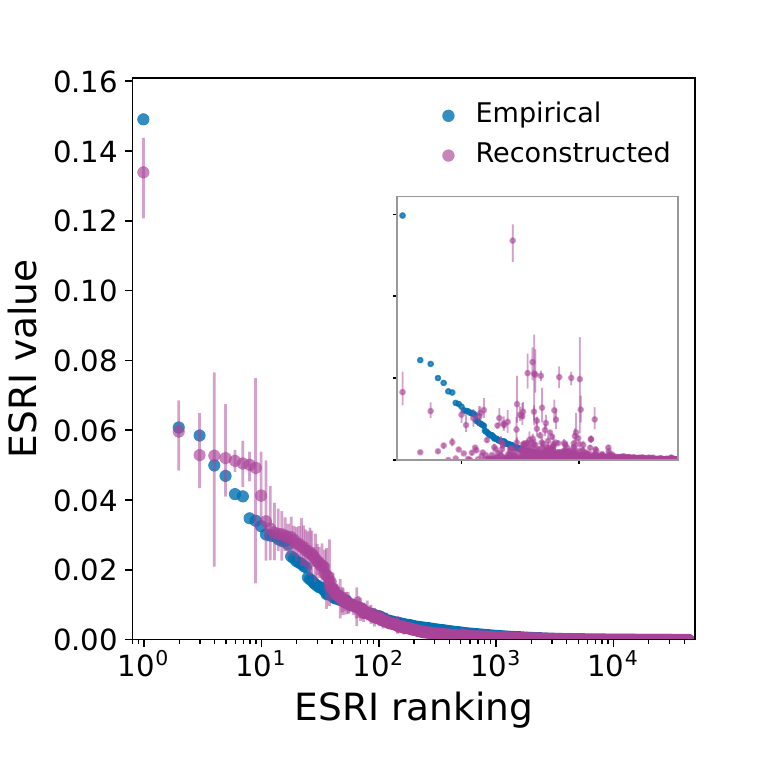}};

            \node[
                anchor=north west,
                inner sep=0,
                xshift=2pt,
                yshift=-2pt,
                font=\bfseries\large
            ] at (panel.north west) {b};
        \end{tikzpicture}
    \end{subfigure}
    \caption{ESRI rank distributions for the cross-country Ecuador trunc. of the reconstruction for (a) a single run (same run as in the main text) and (b) the mean ESRI for networks across five different seeds, with the empirical ranges across the five seeds.}
    \label{fig:esri_ensemble}
\end{figure*}

We also compare our results with \textcite{fessina2026inferring}, who provide a benchmark for reconstructing a similar VAT-based FPN. Their density-corrected gravity model (DCGM), which uses firm in- and out-strengths as well as the target network density, achieves a firm-level ESRI correlation of 0.66. This is comparable to the correlation of 0.64 in our IS Ecuador experiment. Models incorporating more detailed information about the target network achieve higher firm-level correlations of 0.79 and 0.84. These models also reproduce firm-level clustering more accurately, which could imply that additional constraints on the configuration of individual links can improve the recovery of firm-level systemic importance. However, their analysis considers weighted networks, whereas our ESRI calculations are based on binary production relationships, so the results are not directly comparable. At the sector level, our ESRI correlations exceed those reported for all reconstruction models evaluated by \textcite{fessina2026inferring}, including models using more detailed target-network information, even under CC transfer.

To assess the sensitivity of these results to stochastic network reconstruction, we also consider an ensemble of five independently generated CC reconstructions of the Ecuadorian network. 
Specifically, we compute the ESRI values for each firm over five different cross-country reconstructions for Ecuador (i.e., reconstructions with different seeds).
Figure~\ref{fig:esri_ensemble} also shows the rank distributions of the mean ESRI values in the ensemble of five seeds, together with the min-max interval across these seeds, and the ESRI rank distribution of one draw. These results show that the individual firm-level rank distributions show varying degrees of heterogeneity between different runs.
Averaging firm-level ESRI across these realisations increases its correlation with empirical ESRI from 0.43 to 0.45, with similarly modest improvements at higher aggregation levels (Table~\ref{tab:esri_correlations}). 
This suggests that averaging over stochastic realisations reduces some reconstruction variability (although we show this here at a very small scale with only five different seeds), but does not explain all the discrepancy between reconstructed and empirical firm-level ESRI.

The remaining discrepancy is consistent with the dependence of firm-level ESRI on the precise configuration of production relationships.
While our reconstructions recover degree distributions and sectoral patterns, they do not reproduce individual firm degrees, clustering and reciprocity with the same accuracy. 
Since ESRI depends on the reconstructed network topology and the sectoral composition of production relationships, differences in individual links can affect the propagation of shocks even when aggregate structural properties are well recovered. 
This sensitivity is illustrated by examining firms with particularly large differences between empirical and reconstructed ESRI. For example, a real-estate firm that has 112 suppliers and one customer in the empirical network and 3,060 suppliers and 365 customers in one CC reconstructed realisation of the Ecuadorian FPN has an increase in ESRI from 0.008 to 0.145. Conversely, an electricity-sector firm has 1,598 empirical customers but 143 reconstructed customers, with the ESRI decreasing from 0.149 to 0.062.
Although the precise relationship between clustering, reciprocity and ESRI has not been established, the model comparisons of \textcite{fessina2026inferring} are consistent with this interpretation.

Taken together, these findings show that our reconstructions recover aggregate systemic risk patterns particularly well at the sectoral and regional levels, and that these results remain robust under cross-country transfer between different economies. Firm-level systemic importance is recovered less accurately.

\subsection{Permutation feature importance} \label{sec:pfi}

We measure how much each feature contributes to the reconstructed networks using permutation feature importance (PFI) \parencite{breiman2001random}. In PFI, the values of one feature are permuted across candidate pairs.  This breaks the relationship between the feature and the target variable without changing the total distribution of the feature's values. Importantly, PFI shows us how much the trained models rely on that feature; it does not show how the model would perform if we dropped that feature completely from the pipeline.

The importance of each feature is typically evaluated with link-prediction metrics such as the AU-ROC. Since we are interested in the quality of the reconstructed networks, we instead rerun inference and network sampling for every permuted feature, and compare the structural properties of the networks with those of the non-permuted reconstruction and empirical network. Because inference and network sampling must be repeated for every permutation, we can only compute PFI for the experiments that reconstruct Ecuador (CC, IS and OOS). We run five different permutation experiments, each with its own seed. There are no big differences between the permutations and so we report the results of the first permutation here. The OOS experiment showed strong resemblance with IS, and hence we report only IS. Where results are consistent across all experiments, we report only CC results.

\paragraph{Degree distributions and network statistics.}

\begin{figure}[htbp]
    \centering
    \includegraphics[width=\textwidth]{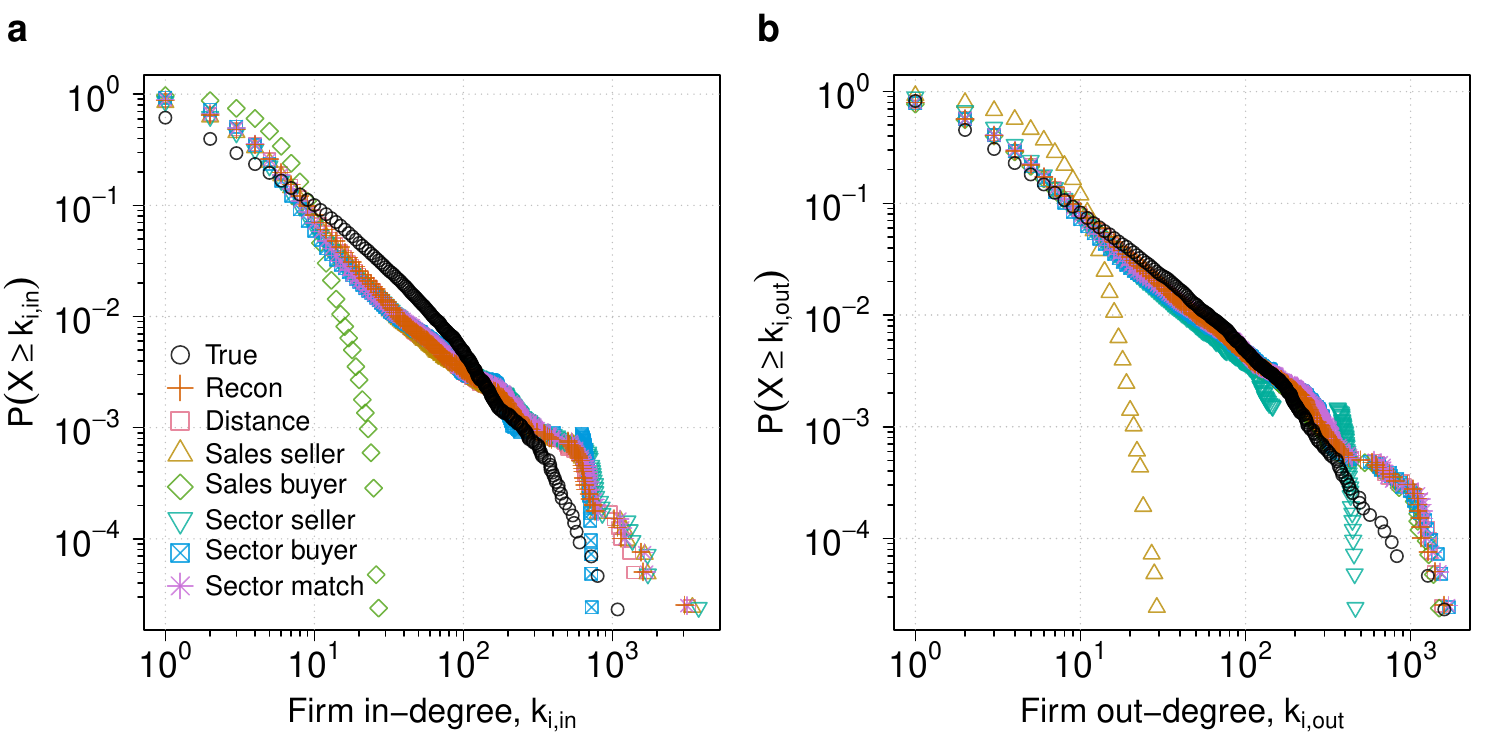}
    \caption{CCDFs of the degree distributions of the true network, the reconstructed network for the full model and the reconstructed networks after permuting each feature for the cross-country Japan-to-Ecuador trunc experiment. Firm sales impact the degree distributions most, with firm sectors impacting the tails of the distributions.}
    \label{fig:pfi_ccdfs}
\end{figure}

\begin{figure}[htbp]
    \centering
    \includegraphics[width=\textwidth]{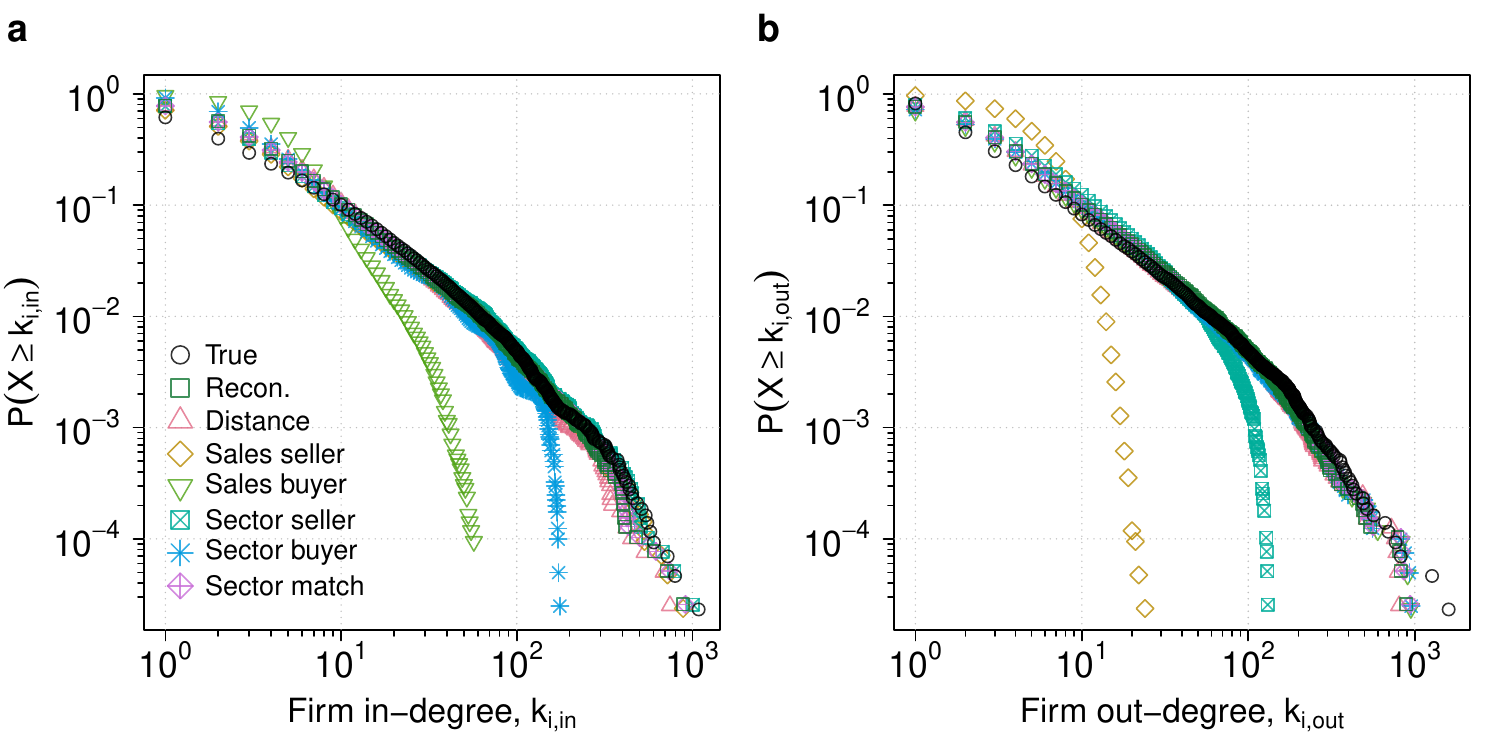}
    \caption{CCDFs of the degree distributions of the true network, the reconstructed network for the full model and the reconstructed networks after permuting each feature for the in-sample Ecuador trunc. experiment. Buyer and supplier sales impact the reconstructed in- and out-degree distributions most (respectively), followed closely by supplier sector and buyer sector.}
    \label{fig:pfi_ecu}
\end{figure}

The degree distributions of the empirical network and reconstructed networks of the full model and under the feature permutations are shown in Figures~\ref{fig:pfi_ccdfs} and \ref{fig:pfi_ecu}. In all of the different experiments, permuting the sales of the supplier makes the out-degree distributions more uniform and permuting the sales of the buyer makes the in-degree distribution more uniform. This effect is strong. Moreover, permuting the sector of the supplier and buyer has a noticeable effect on the out- and in-degree distributions, respectively, although the magnitude of this effect differs per experiment. The strongest deviations occur for the IS experiment and weakest for the CC experiment. For the CC experiment, we see that the sectors are relevant for getting the tails of the distributions right. This implies that, conditional on sales, our model relies on sector information to get the tails of the reconstructed distributions right.

Table~\ref{tab:pfi_network_stats_cc} shows
the network statistics of the empirical network, the reconstructed network under the full model and the reconstructed model under the permuted features for the CC experiment (JPN to ECU trunc.). Sales are the most important features in both experiments. Permuting supplier sales mainly changes which firms have customers: the share of firms with out-degree zero falls from 20\% to 8\%. Permuting buyer sales has the same effect but then for firms without suppliers. Reciprocity and clustering almost disappear and assortativity moves close to zero. Permuting supplier or buyer sector roughly halves local clustering in the CC experiment (from 8.8 to 4.7 and 4.6). Distance and sector match have smaller effects. We find similar effects for the IS Ecuador and OOS Ecuador experiments.

\begin{table}[htbp]
\centering
\caption{Permutation feature importance for network statistics,
CC experiment (JPN to ECU trunc). Statistics of the true network,
of the reconstruction by the full model, and of the reconstructions
after permuting each feature. We find similar patterns for the IS and OOS
experiments. Assortativity, reciprocity and clustering are all
reported in values $\times100$.}
\label{tab:pfi_network_stats_cc}
\small
\setlength{\tabcolsep}{9pt}
\renewcommand{\arraystretch}{1.15}
\begin{tabular}{lrrrrrr}
\toprule
& \multicolumn{2}{c}{Degree 0 (\%)}
& Assortativity
& Reciprocity
& \multicolumn{2}{c}{Clustering} \\
\cmidrule(lr){2-3}
\cmidrule(lr){6-7}
& In & Out & &
& Avg.\ local & Global \\
\midrule
True            & 39 & 18 & -7.7  & 6.0 & 10.3 & 2.8 \\
Full model      & 12 & 20 & -17.2 & 2.5 &  8.8 & 0.7 \\
\midrule
\multicolumn{7}{l}{\textit{Permuted feature}} \\
Distance        & 12 & 19 & -16.9 & 1.8 & 7.3 & 0.5 \\
Supplier sales  & 16 &  8 &  -3.0 & 0.3 & 1.7 & 0.2 \\
Buyer sales     &  3 & 23 &  -1.0 & 0.3 & 1.9 & 0.4 \\
Supplier sector & 15 & 11 & -15.0 & 1.0 & 4.7 & 0.3 \\
Buyer sector    &  7 & 21 & -21.7 & 0.9 & 4.6 & 0.3 \\
Sector match    & 11 & 20 & -19.3 & 1.4 & 6.9 & 0.4 \\
\bottomrule
\end{tabular}
\end{table}

\paragraph{Sector-to-sector structure.}

We also examine how permuting individual features affects the reconstructed sector-to-sector structure. Table~\ref{tab:pfi_sector} reports the total variation distance (TVD) between the true and reconstructed sector-to-sector matrices, using log-transformed link counts and link densities. In the IS experiment, sector affiliation is particularly important: permuting either supplier or buyer sector increases the TVD of log-transformed link counts from 0.12 to 0.23. Permuting supplier or buyer sales also increases the TVD, although to a lesser extent. By contrast, the CC experiment is much less sensitive to feature permutations, with the TVD of log-transformed counts remaining between 0.26 and 0.29. However, sector affiliation remains important for reproducing link densities, particularly on the buyer side, where permutation increases the TVD from 0.68 to 0.75.

\begin{table}[htbp]
\centering
\caption{Permutation feature importance for sector-to-sector structure
in the in-sample (IS) and cross-country (CC) experiments.
TVD between the true and reconstructed sector-to-sector matrices
(Section~\ref{sec:sector_results}) for the full model and after
permuting each feature. The TVD is computed on matrices of
log-transformed link counts and link densities.
Lower values indicate closer agreement.}
\label{tab:pfi_sector}
\small
\setlength{\tabcolsep}{9pt}
\renewcommand{\arraystretch}{1.15}
\begin{tabular}{lcc cc}
\toprule
& \multicolumn{2}{c}{In-sample (IS)}
& \multicolumn{2}{c}{Cross-country (CC)} \\
\cmidrule(lr){2-3}
\cmidrule(lr){4-5}
& Log counts & Link densities
& Log counts & Link densities \\
\midrule
Full model      & 0.12 & 0.41 & 0.28 & 0.68 \\
\midrule
\multicolumn{5}{l}{\textit{Permuted feature}} \\
Distance        & 0.13 & 0.45 & 0.28 & 0.68 \\
Supplier sales  & 0.15 & 0.51 & 0.27 & 0.68 \\
Buyer sales     & 0.17 & 0.48 & 0.29 & 0.67 \\
Supplier sector & 0.23 & 0.64 & 0.26 & 0.71 \\
Buyer sector    & 0.23 & 0.58 & 0.28 & 0.75 \\
Sector match    & 0.12 & 0.44 & 0.28 & 0.72 \\
\bottomrule
\end{tabular}
\end{table}

We further examine the supplier and buyer marginal distributions of these matrices. In the IS experiment, permuting supplier sector primarily worsens the supplier marginal, while permuting buyer sector primarily worsens the buyer marginal. In the CC experiment, however, permuting either sector feature improves the corresponding marginal for log-transformed counts. The results differ for link densities: permuting buyer sector increases the supplier marginal TVD from 0.37 to 0.47 and the buyer marginal TVD from 0.42 to 0.46. This suggests that, although sector information contributes little to reproducing sector-level link counts in the CC experiment, it remains useful for capturing differences in link density across sectors.

Finally, permuting the \texttt{sector\_match} feature has little effect on the overall sector-to-sector distributions or other network statistics, but primarily affects the diagonal of the sector-to-sector matrix, which represents links between firms in the same sector. Since these intra-sector links account for an important share of production relationships, their accurate reconstruction remains relevant for reproducing the structure of production networks and input-output tables.

\paragraph{Distance.}

Permuting geographic distance substantially distorts the distribution of link distances in the reconstructed network.
In particular, the model underestimates links between nearby firms (within approximately 50 km) and overestimates longer-distance links, especially those connecting Ecuador's two main economic hubs. This occurs because permuting distance removes the relationship between geographic proximity and link formation. As a result, the model no longer favours nearby firms and instead distributes links more evenly across candidate pairs at different distances. Given the large number of possible firm pairs connecting the two economic hubs, this leads to an overestimation of long-distance links at the expense of local connections.

\subsection{Japan nationwide reconstruction}
\label{sec:jpn_nationwide_res}

\begin{figure}[htbp]
    \centering

    \begin{subfigure}[t]{0.49\textwidth}
        \begin{tikzpicture}
            \node[anchor=north west, inner sep=0] (panel) at (0,0)
            {\includegraphics[width=\linewidth]{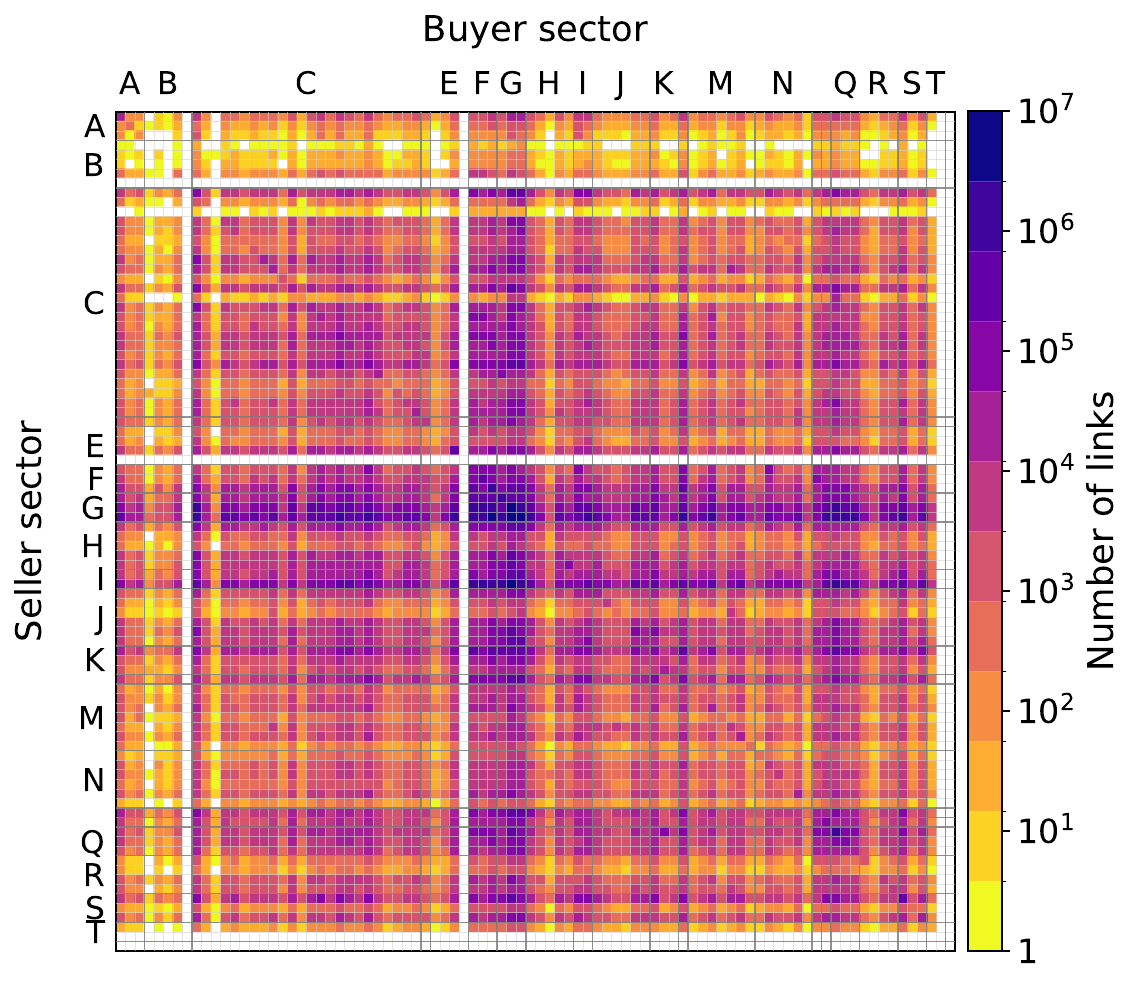}};
            \node[anchor=north west, inner sep=0, xshift=2pt, yshift=-2pt,
                font=\bfseries\large] at (panel.north west) {a};
        \end{tikzpicture}
    \end{subfigure}
    \hfill
    \begin{subfigure}[t]{0.49\textwidth}
        \begin{tikzpicture}
            \node[anchor=north west, inner sep=0] (panel) at (0,0)
            {\includegraphics[width=\linewidth]{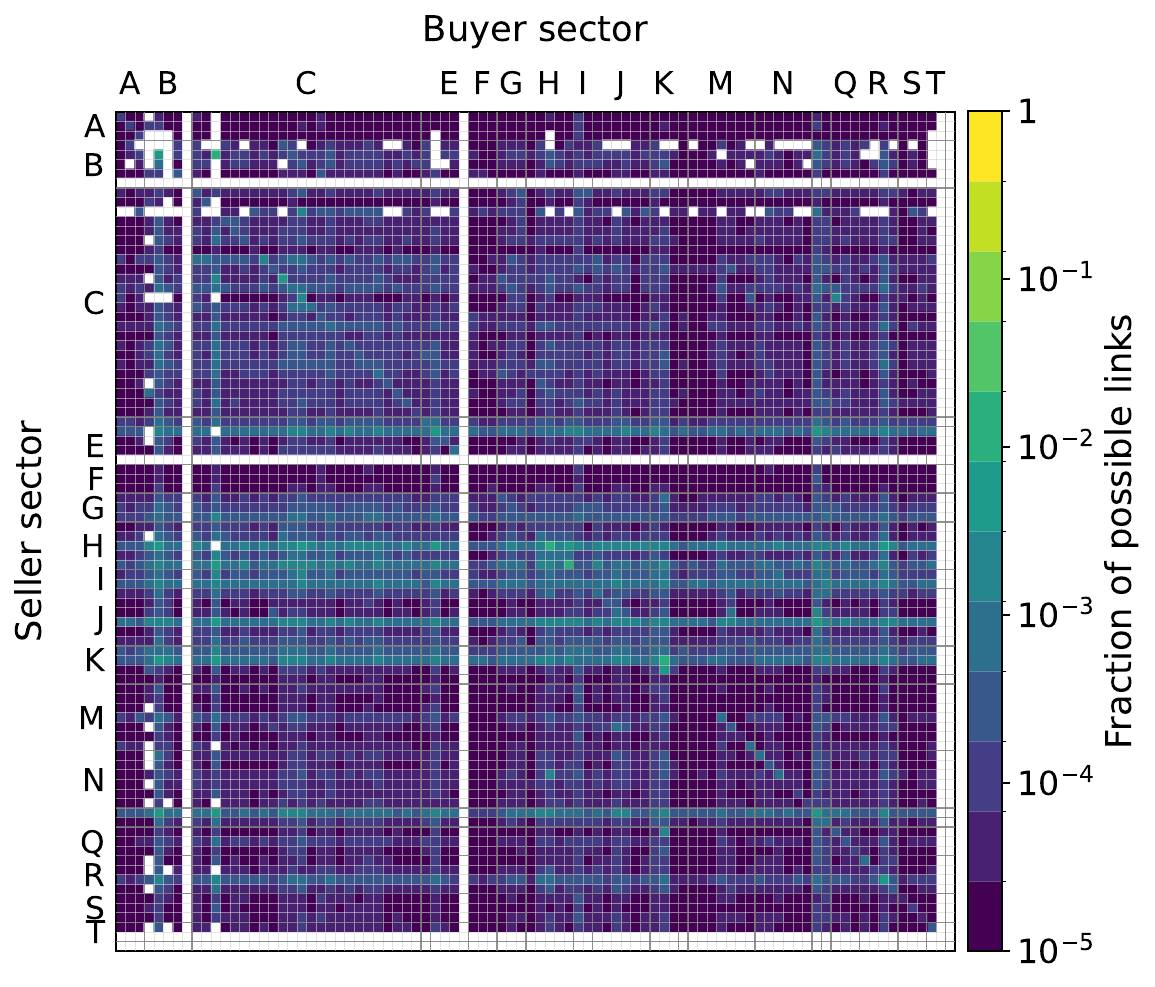}};
            \node[anchor=north west, inner sep=0, xshift=2pt, yshift=-2pt,
                font=\bfseries\large] at (panel.north west) {b};
        \end{tikzpicture}
    \end{subfigure}

    \caption{
    Sectoral structure of the reconstructed nationwide Japanese production network, using a model trained on the full Ecuadorian production network. Rows represent supplier sectors and columns represent buyer sectors, classified at the two-digit ISIC level and grouped by ISIC section (letters). \textbf{(a)} Absolute number of reconstructed links between each supplier--buyer sector pair. \textbf{(b)} Link density, defined as the fraction of all possible directed firm pairs between the corresponding sectors that are reconstructed as links. Both panels reveal substantial heterogeneity in sector-to-sector connectivity, as well as a diagonal that shows that our reconstruction captures within-sector links.
    }
    \label{fig:jpn_nationwide_sectors}
\end{figure}

Figure~\ref{fig:jpn_nationwide_sectors} shows the sector-level absolute link counts and link densities for the reconstructed network of the nationwide reconstruction of Japan that was trained on full Ecuador, at the two-digit ISIC sector classification. 

The number of predicted links varies substantially across sector pairs (Fig.~\ref{fig:jpn_nationwide_sectors}a), with pronounced horizontal and vertical bands indicating that certain sectors account for a disproportionate share of links. These differences partly reflect variation in the number of firms across sectors. Normalising by the number of possible links (Fig.~\ref{fig:jpn_nationwide_sectors}b) shows that there is a considerable heterogeneity in link density across sector pairs and we capture the diagonal, which matches the within-sector connectivity that we observe in production networks. These patterns resemble those observed in the truncated Ecuador-to-Japan cross-country validation experiment. In particular, the full-network reconstruction retains the sectoral biases identified in the truncated experiment, notably the overrepresentation of links originating from financial and insurance activities (K) and education (P). Incorporating transaction weights would allow us to compare the generated sectoral patterns with empirical data, e.g., the supply-chain input–output tables of \textcite{colon2026supply}.

\clearpage

\section{Sensitivity and robustness analyses} \label{sec:sensitivity}

This section tests how the results depend on choices in the pipeline: the granularity of the sector feature (Section~\ref{sec:sector_granularity}), the
subsampling ratio (Section~\ref{sec:ssr_sensitivity}), the temperature $\tau$
(Section~\ref{sec:temperature_experiment}), stochasticity of the networks sampling and random seeds (Section~\ref{sec:realisations}) and the target number of edges
(Section~\ref{sec:avg_degree_sensitivity}).

\subsection{Sector granularity}
\label{sec:sector_granularity}

Sector information can be encoded at different levels of
granularity. More granular classifications allow the model
to distinguish between a greater variety of firms, but
reduce the number of training observations associated with
each sector and may increase the risk of overfitting. We compare six
representations: no sector information, a binary
manufacturing--services (M\&S) classification, ISIC
sections (letters), 2-digit divisions, 4-digit classes,
and a combination of 2- and 4-digit codes. For the
M\&S classification, sections A--F are assigned to
'manufacturing' and sections G--U to 'services'.
All models are trained on ECU1 and evaluated on ECU2
(Section~\ref{sec:ecu_split}), allowing us to select
the sector representation independently of the
cross-country experiments.

\begin{figure}[htbp]
    \centering
    \includegraphics[width=\textwidth]
    {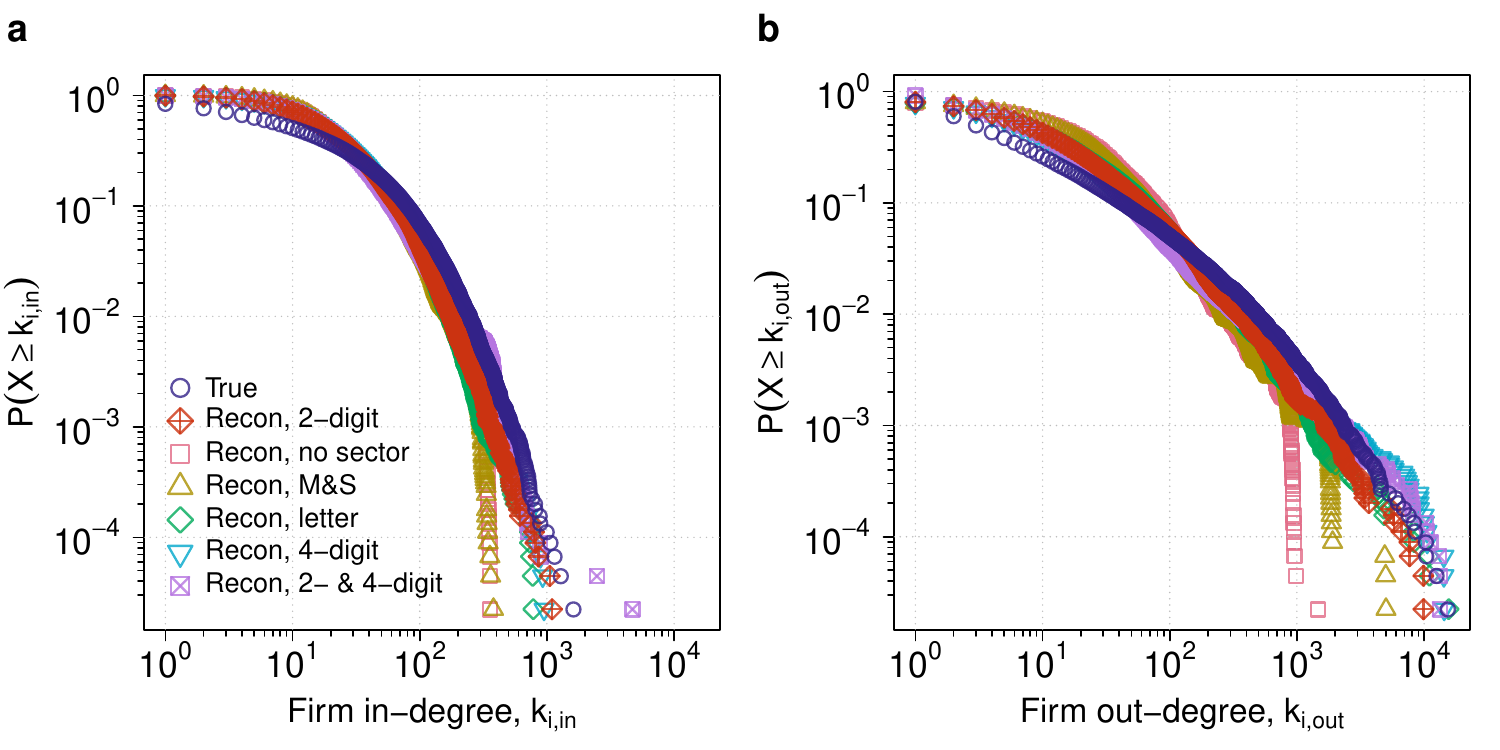}
    \caption{
    CCDFs of the in-
    and out-degree distributions for the true network and reconstructed networks under
    different sector representations: no sector,
    manufacturing--services (M\&S), ISIC sections,
    2-digit divisions, 4-digit classes, and combined
    2- and 4-digit codes. Models are trained on ECU1
    and evaluated on ECU2 (i.e., within-country OOS).
    Coarser representations exhibit more pronounced
    step-like patterns in the degree distributions.
    }
    \label{fig:sector_granularity_ccdfs}
\end{figure}

\paragraph{Degree distributions}
Sector granularity influences the range of firm-pair
relationships that the model can distinguish. With
$B$ sector codes, the combination of supplier and
buyer sectors defines at most $B^2$ distinct sector
pairs: 441 for ISIC sections ($B=21$), 7,744 for
2-digit divisions ($B=88$), and 175,561 for 4-digit
classes ($B=419$). Although additional splits on
continuous features allow LightGBM to distinguish
further between firm pairs, coarser sector
representations may result in larger groups of
candidate pairs receiving similar scores. Following
calibration and network sampling, this can produce
concentrations of firms with similar degrees.
Consistent with this interpretation,
Figure~\ref{fig:sector_granularity_ccdfs} shows
more pronounced step-like patterns in the
reconstructed degree distributions when sector
information is omitted or represented at a
coarse level.

\paragraph{Network topology}
We find that the effect of sector granularity on other network
properties is more limited, with one notable
exception. Average local clustering nearly doubles
when moving from 2-digit to 4-digit codes, increasing
from 7.1\% to 13.7\%, although it remains well
below the observed value of 23.2\%. By contrast,
global clustering varies little across sector
representations. Degree assortativity remains negative
and relatively close to the observed value,
while reciprocity increases modestly with
granularity but remains substantially
underestimated. The share of firms with zero
out-degree also varies relatively little across
specifications, whereas all reconstructed networks
contain virtually no firms with zero in-degree,
compared with 16\% in the observed network. This suggests that 2-digit sector
information is sufficient to reproduce much of the
observed network structure and 
4-digit information improves the reconstruction
of local network clustering.

\paragraph{Sectoral reconstruction accuracy}
We evaluate the correspondence between observed and
reconstructed sector-to-sector link distributions
using total variation distance (TVD). Specifically,
we consider three representations of the
sector-to-sector matrices: raw link counts $A_{ab}$,
log-transformed counts $\log(1+A_{ab})$, and link
densities $\rho_{ab}$. For each representation
$X_{ab}$, we construct the normalised matrix
\[
P_{ab} = \frac{X_{ab}}{\sum_{c,d} X_{cd}},
\]
with $Q_{ab}$ defined analogously for the
reconstructed network. We also evaluate supplier
and buyer marginals, obtained by summing over
buyer and supplier sectors, respectively, to
distinguish errors in sector-level link shares
from errors in the allocation of links between
sector pairs.

\begin{table}[htbp]
\centering
\small
\setlength{\tabcolsep}{9pt}
\renewcommand{\arraystretch}{1.15}
\caption{
Total variation distance (TVD) between observed
and reconstructed 2-digit sector-to-sector
distributions under different sector representations.
Results are reported for log-transformed link counts
and link densities. All models are trained on ECU1
and evaluated on ECU2 (within-country OOS).
Lower values indicate closer agreement with the
observed sectoral structure.
}
\label{tab:sector_metrics}
\begin{tabular}{lcc}
\toprule
Sector encoding & Log counts & Link densities \\
\midrule
No sector     & 0.16 & 0.50 \\
M\&S          & 0.15 & 0.49 \\
Letter        & 0.12 & 0.42 \\
2-digit       & 0.10 & 0.37 \\
4-digit       & 0.11 & 0.42 \\
2- \& 4-digit & 0.10 & 0.35 \\
\bottomrule
\end{tabular}
\end{table}

Increasing sector granularity substantially improves the reconstruction of sector-to-sector link patterns up to the two-digit level. The TVD of normalised log-transformed link counts decreases from 0.16 without sector information to 0.10 with two-digit codes, while the corresponding link-density TVD decreases from 0.50 to 0.37. Increasing granularity to four-digit codes provides no further improvement in these metrics.

Overall, these results suggest that 2-digit sector information is sufficient to reproduce the sector-to-sector patterns, with 4-digit information improving some aspects, e.g., the recovery of local network clustering. We use 4-digit sector codes in the main experiments instead of both 2- and 4-digit codes to keep the sector inclusion parsimonious. In practical applications where only 2-digit sector information is known, this data can also be used for model training and inference.

\subsection{Subsampling ratio} \label{sec:ssr_sensitivity}

\begin{figure}[htbp]
    \centering
    \includegraphics[width=\textwidth]{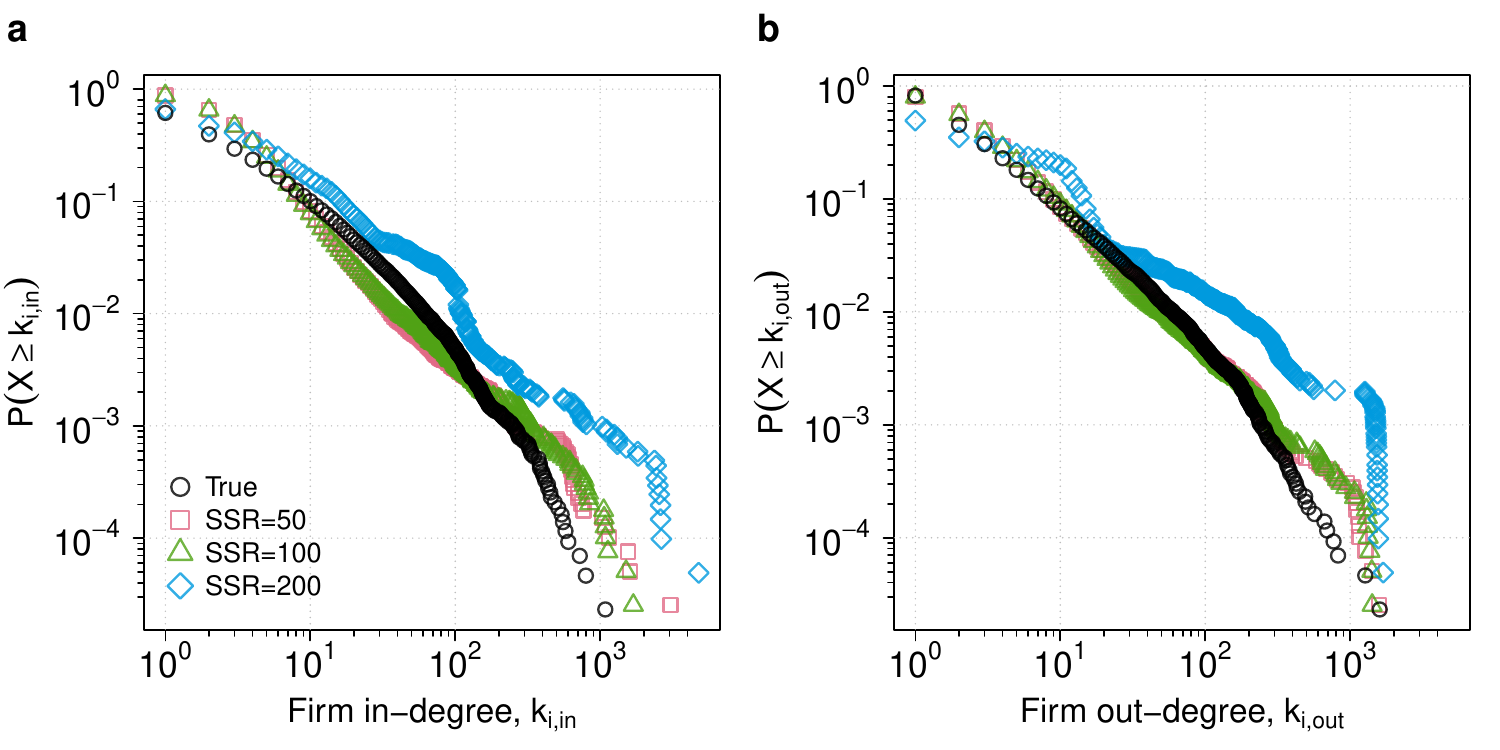}
    \caption{In- and out-degree CCDFs of the CC experiment for Ecuador trunc. Reconstructions have different numbers of
    non-links per link, SSR ($\kappa$), in the \textit{training} data. The reconstructions where we set SSR=50 and SSR=100 have similar deviations from the empirical degree distributions, and SSR=200 shows a bigger deviation.}
    \label{fig:ccdf_ssr_train_cc}
\end{figure}

We consider the subsampling ratio (SSR) to be the number of negatives (i.e., non-links) that we select for each positive (i.e., link). We take a SSR of 50 during training (a value also used by \textcite{mungo2023reconstructing}) and we do not subsample the test set because this is impossible for any unsupervised application where we want to fit an unobserved network based on only firm information. For the cross-country Japan to Ecuador trunc. experiment, we vary the number of non-links per link in the training data, $\kappa$, from 50, 100 to 200. Figure~\ref{fig:ccdf_ssr_train_cc} shows the degree distributions of the reconstructed networks under several train subsampling ratios. Here, the degree distributions where we set $\kappa=50$ and $\kappa=100$ perform similarly and the reconstruction where we use $\kappa=200$ shows a larger dispersion than the other two. Moreover, we find that for increasing values of $\kappa$ correspond to decreasing AU-PR values (when we evaluate the test set over the full candidate universe). Hence, all main results use $\kappa=50$.

\subsection{Temperature parameter in network sampling}
\label{sec:temperature_experiment}

We examine different settings of $\tau$ empirically by training on one half of Ecuador's firms, ECU1, and evaluating on the other half, ECU2 (see the data descriptions in Section~\ref{sec:ecu_split}). 
We vary $\tau$ while recalibrating $\delta(\tau)$ to match $E_{\mathrm{target}}$ for each value of $\tau$, as explained in Section~\ref{sec:network_realisation}.

\begin{figure}[htbp]
    \centering
    \includegraphics[width=0.9\textwidth]{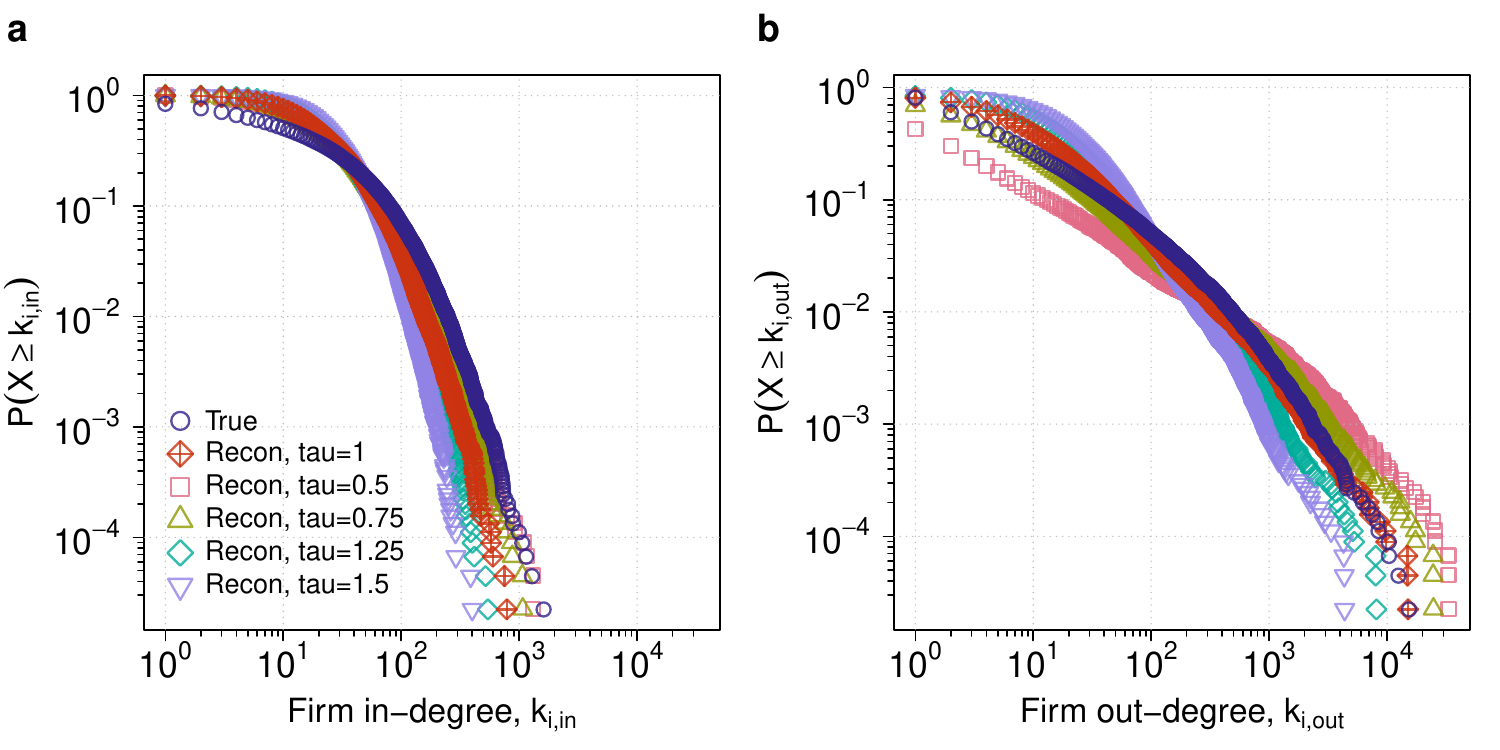}
    \caption{In- and out-degree CCDFs for different values of the temperature $\tau$ for the OOS, ECU1 to ECU2, experiment. Lower values of $\tau$ increase both the share of firms with zero out-degree and the prevalence of high-degree supplier hubs, whereas higher values suppress the upper tail. In-degree distributions are less sensitive to $\tau$.}
    \label{fig:tau_experiment}
\end{figure}

\paragraph{Degree distributions.}
Figure~\ref{fig:tau_experiment} shows the CCDFs of the in- and out-degree distributions. Lowering $\tau$ has two effects on the supplier side: more firms end up with out-degree zero, and the upper tail becomes heavier, with more supplier hubs serving many customers. Raising $\tau$ makes the tail decay faster, so very high out-degrees
become rarer. The in-degree distribution responds less, and its low-degree part barely changes: the share of firms with no supplier stays about the same across values of $\tau$.

Some firms consistently receive high link-prediction scores across many potential trading partners. Lowering $\tau$ increases the differences between these scores, making links involving high-scoring firms more likely and those involving low-scoring firms less likely. As a result, the reconstructed network concentrates more links around firms that the model already identifies as highly connected. Two factors explain why this effect is stronger for out-degree than for in-degree. First, supplier hubs are more prominent in observed production networks \parencite{bacilieri2026firm}. Second, our model lacks information on firms' expenses, which may limit its ability to distinguish between buyers with different levels of connectivity. Consequently, even at low $\tau$, many buyers retain at least one incoming link.

\paragraph{Sector-to-sector structure.}

For the sector-to-sector structure, we measure the total variation distance (TVD) between the reconstructed and observed sector-to-sector matrices at the 2-digit level, following Section~\ref{sec:sector_results}. We find the smallest divergence at $\tau=1$ for link counts, at $\tau=1$ and $\tau=1.25$ for log counts, and at $\tau=1.25$ for link densities. Outside this range, reconstruction quality deteriorates across all three measures, particularly when we decrease $\tau$ below 1. For instance, reducing $\tau$ from 1 to 0.5 nearly doubles the TVD for link counts and increases TVD by 50\% for link densities. 

Lowering $\tau$ below 1 strengthens hub formation, mostly among suppliers, at a clear cost in sector-to-sector accuracy. Raising $\tau$ flattens the degree distributions towards more uniform linking. $\tau$ can therefore be used to adjust the degree distribution after estimation, for instance when there is independent evidence that an economy is more hub-dominated than the training economy. Because no single value works best across several different train--test experiments, we use $\tau=1$ across experiments here.

Overall, these results demonstrate that there is an important trade-off: sharpening link probabilities concentrates connections around firms with high predicted connectivity, but comes at the cost of distorting the network's sectoral structure. More generally, our findings show that changes to the distribution of link probabilities can substantially alter the aggregate properties of reconstructed production networks, even when the underlying predictive model remains unchanged. This highlights the importance of evaluating network reconstruction methods beyond individual-link prediction accuracy, as adjustments that favour particular links do not necessarily improve how realistic the resulting reconstructed networks are.

\subsection{Stochasticity} \label{sec:realisations}

\paragraph{Repeated draws from the same scores} We assess the variability introduced by stochastic link sampling by drawing ten networks from the same predicted link probabilities, for the Ecuador trunc-to-Ecuador full experiment. The resulting networks have very similar degree distributions and aggregate statistics. Across ten draws, we find that the edge count, mean degree, assortativity, reciprocity and
clustering vary by less than 1\%, the maximum degrees by up to 3\%, and the
shares of firms with zero in- or out-degree by at most 0.12 percentage points.
Despite this stability, the individual links differ considerably between realisations. Across ten realisations, we find that only 3,310 (0.012\%) of the 27.8 million distinct links appear in all ten realisations, while 88\% of the distinct links appear in only one. 
In addition, we quantify the overlap between independently realised networks using the Jaccard similarity. For two sets of directed links $E_1$ and $E_2$, it is defined as
\[
J(E_1,E_2) = \frac{|E_1\cap E_2|}{|E_1\cup E_2|}.
\]
The Jaccard similarity ranges from zero, when the networks share no links, to one, when their edge sets are identical. Between these 10 realisations, we find that pairwise Jaccard similarities range from 0.01 to 0.29, with the mean equal to 0.05.
Thus, while the aggregate network properties are largely unaffected by stochastic sampling, the exact supplier--buyer links are much less stable. This is consistent with our earlier finding that the reconstructed networks can reproduce aggregate properties without necessarily accurately identifying individual links.

\paragraph{Different random seeds} The random seed controls the draw of training non-links, any randomness in
LightGBM training, and the Bernoulli draws of the network.
Degree distributions for five runs of the
full pipeline with different random seeds display very small deviations between the realised networks, as do network statistics.

\subsection{Target number of edges} \label{sec:avg_degree_sensitivity}

\begin{figure}[htbp]
    \centering
    \includegraphics[width=\textwidth]{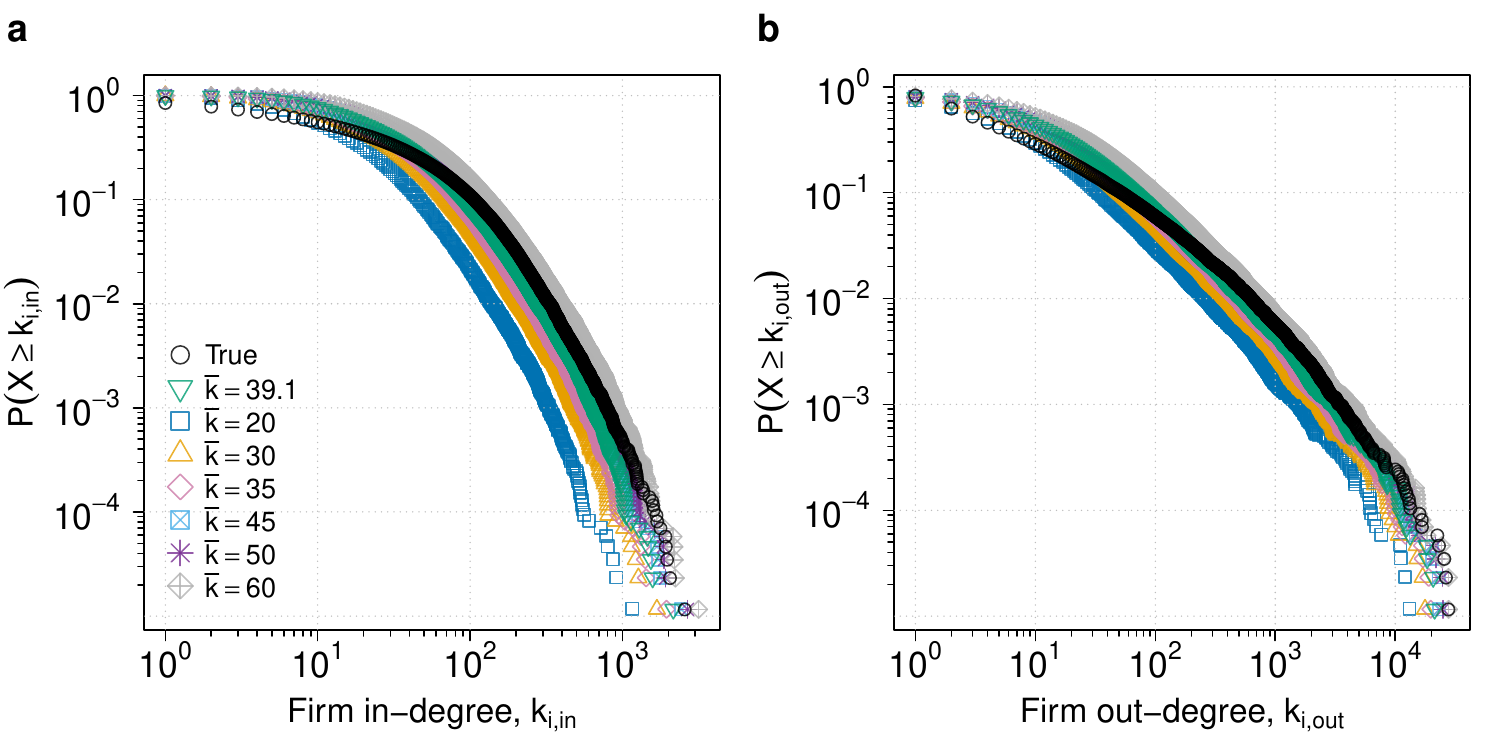}
    \caption{Complementary cumulative degree distributions (CCDFs) of in- and out-degrees for the empirical Ecuadorian production network (with mean degree $\bar{k}$=39.1) and reconstructions with target mean degrees of 20, 30, 35, 39.1, 45, 50 and 60. The reconstructed degree distributions are sensitive to deviations from the empirical mean degree, particularly when these deviations are relatively large.}
    \label{fig:ccdf_avg_d}
\end{figure}

In the validation experiments, we set $E_{\mathrm{target}}$ equal to the true number of links (Section~\ref{sec:target_edge_count}). In practical applications, the target count has to be estimated. This is why we test how the reconstruction responds when the target mean
degree is varied between 20, 30, 35, 45, 50 and 60, against a true value of 39.1 (Figure~\ref{fig:ccdf_avg_d}) using the Ecuador trunc to Ecuador full experiment. The reconstructed degree distributions are sensitive to deviations from the observed average degree. Deviations of about 10--15\% produce relatively small deviations from the original reconstruction, whereas larger misspecifications of around 23--53\% from the empirical target mean lead to noticeable deviations. This holds particularly for the upper tails of the in- and out-degree distributions.

\clearpage

\printbibliography[title={Supplementary references}]

\end{refsection}